\documentclass{egpubl}
\usepackage{eurovis2027}

\ConferenceSubmission   % uncomment for Conference submission
\SpecialIssuePaper         % uncomment for final version of Computer Graphics Forum, special issue
\CGFccby
\usepackage[T1]{fontenc}
\makeatletter\input{dfadobe.sty}\makeatother  
\usepackage{booktabs,tabularx,array}
\usepackage{latexsym}
\usepackage{amsmath}
\usepackage{amssymb}
\usepackage{subcaption}
\usepackage{cite}  % comment out for biblatex with backend=biber
\BibtexOrBiblatex
\electronicVersion
\PrintedOrElectronic
\ifpdf \usepackage[pdftex]{graphicx} \pdfcompresslevel=9
\else \usepackage[dvips]{graphicx} \fi

\usepackage{egweblnk}
\usepackage{xcolor}
\usepackage{soul}
\usepackage{todonotes}
\providecommand{\plan}[1]{}
\providecommand{\del}[1]{\textcolor{red}{}}

\soulregister{\cite}7
\soulregister{\ref}7
\soulregister{\cref}7
\soulregister{\Cref}7
\newif\ifrevmarks \revmarkstrue

\begingroup\catcode`\^^M=\active%
\endgroup%

\newcommand{\squeezeup}{\vspace{-2.5mm}}

\usepackage[nameinlink,capitalise]{cleveref}
\crefname{figure}{Fig.}{Figs.}
\Crefname{figure}{Figure}{Figures}
\crefname{table}{Table}{Tables}
\Crefname{table}{Table}{Tables}
\crefname{section}{Section}{Sections}
\Crefname{section}{Section}{Sections}
\crefname{subsection}{Section}{Sections}
\Crefname{subsection}{Section}{Sections}
\crefname{subsubsection}{Section}{Sections}
\Crefname{subsubsection}{Section}{Sections}
\newcommand{\iconheight}{1.0em}
\makeatletter
\@namedef{icon@compound}{\mbox{\raisebox{-0.15em}{\includegraphics[height=\iconheight]{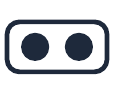}}}}
\@namedef{icon@episode}{\mbox{\raisebox{-0.15em}{\includegraphics[height=\iconheight]{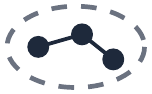}}}}
\@namedef{icon@link-active}{\mbox{\raisebox{-0.15em}{\includegraphics[height=\iconheight]{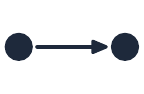}}}}
\@namedef{icon@link-context}{\mbox{\raisebox{-0.15em}{\includegraphics[height=\iconheight]{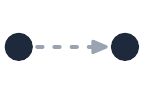}}}}
\@namedef{icon@motif-chain}{\mbox{\raisebox{-0.15em}{\includegraphics[height=\iconheight]{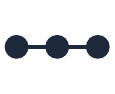}}}}
\@namedef{icon@motif-fan}{\mbox{\raisebox{-0.15em}{\includegraphics[height=\iconheight]{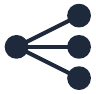}}}}
\@namedef{icon@motif-fork}{\mbox{\raisebox{-0.15em}{\includegraphics[height=\iconheight]{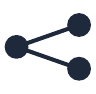}}}}
\@namedef{icon@motif-merge}{\mbox{\raisebox{-0.15em}{\includegraphics[height=\iconheight]{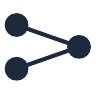}}}}
\@namedef{icon@root}{\mbox{\raisebox{-0.15em}{\includegraphics[height=\iconheight]{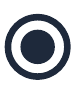}}}}
\@namedef{icon@tcascade}{\mbox{\raisebox{-0.15em}{\includegraphics[height=\iconheight]{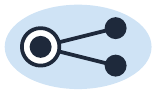}}}}
\DeclareRobustCommand{\icon}[1]{\csname icon@#1\endcsname}
\makeatother
\soulregister{\icon}{7}
\definecolor{layerData}{HTML}{E2F0E2}
\definecolor{layerCascade}{HTML}{E2EBF8}
\definecolor{layerReasoning}{HTML}{F8EAD0}

\newcommand{\datalayer}{\textit{data layer}}
\newcommand{\cascadelayer}{\textit{exploration layer}}
\newcommand{\reasoninglayer}{\textit{reasoning layer}}

\usepackage{tikz}
\usepackage[framemethod=tikz]{mdframed}
\usepackage{fontawesome5}
\colorlet{runexgrey}{black!55}

\newcommand{\runexstart}{{\scriptsize\color{runexgrey}\faTrain\,\faLongArrowAltRight}}
\newcommand{\runexend}{{\scriptsize\color{runexgrey}\faLongArrowAltLeft\,\faTrain}}

\newcommand{\runexrule}{\draw[overlay,runexgrey,line width=.6pt]
  ([xshift=-5pt]O|-P) -- ([xshift=-5pt]O);}
\newmdenv[hidealllines=true,leftmargin=0pt,innerleftmargin=0pt,
  rightmargin=0pt,innerrightmargin=0pt,innertopmargin=1pt,innerbottommargin=1pt,
  skipabove=\parskip,skipbelow=0pt,
  singleextra={\runexrule},firstextra={\runexrule},middleextra={\runexrule},
  secondextra={\runexrule}]{runexlinebox}
\newenvironment{runningexample}
  {\begin{runexlinebox}\noindent\runexstart\ \ignorespaces}
  {\unskip\nobreak\ \runexend\end{runexlinebox}}
\newmdenv[topline=false,bottomline=false,rightline=false,
  linewidth=1pt,linecolor=black!55,leftmargin=.45em,innerleftmargin=.7em,
  innerrightmargin=0pt,innertopmargin=1pt,innerbottommargin=1pt,
  skipabove=.45\baselineskip,skipbelow=.45\baselineskip]{runningexampleold1}

\usepackage{url}
\makeatletter
\g@addto@macro{\UrlBreaks}{%
  \do\a\do\b\do\c\do\d\do\e\do\f\do\g\do\h\do\i\do\j%
  \do\k\do\l\do\m\do\n\do\o\do\p\do\q\do\r\do\s\do\t%
  \do\u\do\v\do\w\do\x\do\y\do\z%
  \do\0\do\1\do\2\do\3\do\4\do\5\do\6\do\7\do\8\do\9%
  \do\-\do\_\do\.\do\/\do\?\do\&\do\=%
}
\makeatother

\usepackage{appendix}

\usepackage{eso-pic}
\AddToShipoutPictureFG{%
  \AtPageUpperLeft{%
    \put(0,-10mm){\makebox[\pdfpagewidth][c]{\footnotesize\textrm{\color{black}Submitted to the Eurographics Conference on Visualization (EuroVis 2027), 2 December 2026}}}%
  }%
}

\title[One Framework, Many Cascades]%
      {One Framework, Many Cascades: A General Framework for \\Visual Analytics of Cascades in Linked Event Data}

\author[N. Andrienko \& G. Andrienko \& T. Baumgartl \& T. von Landesberger]
{\parbox{\textwidth}{\centering N. Andrienko $^{1,2}$\orcid{0000-0003-3313-1560},
        G. Andrienko$^{1,2}$\orcid{0000-0002-8574-6295}, 
        T. Baumgartl$^{3}$\orcid{0000-0002-5495-1544},
        T. von Landesberger$^{3}$\orcid{0000-0002-5279-1444}
        }
        \\
{\parbox{\textwidth}{\centering $^1$Fraunhofer Institute IAIS, Germany 
         $^2$City St Georges, University of London, UK\\
         $^3$University of Cologne, Germany
       }
}
}
\begin{document}

% uncomment for using teaser
% \teaser{
%  \includegraphics[width=0.9\linewidth]{figures/caveat_overview.png}
%  \centering
%   \caption{A prototype Visual Interface of Our Framework showing one possible Workflow}
% \label{fig:teaser}
%}

\teaser{
\includegraphics[width=0.9\linewidth]{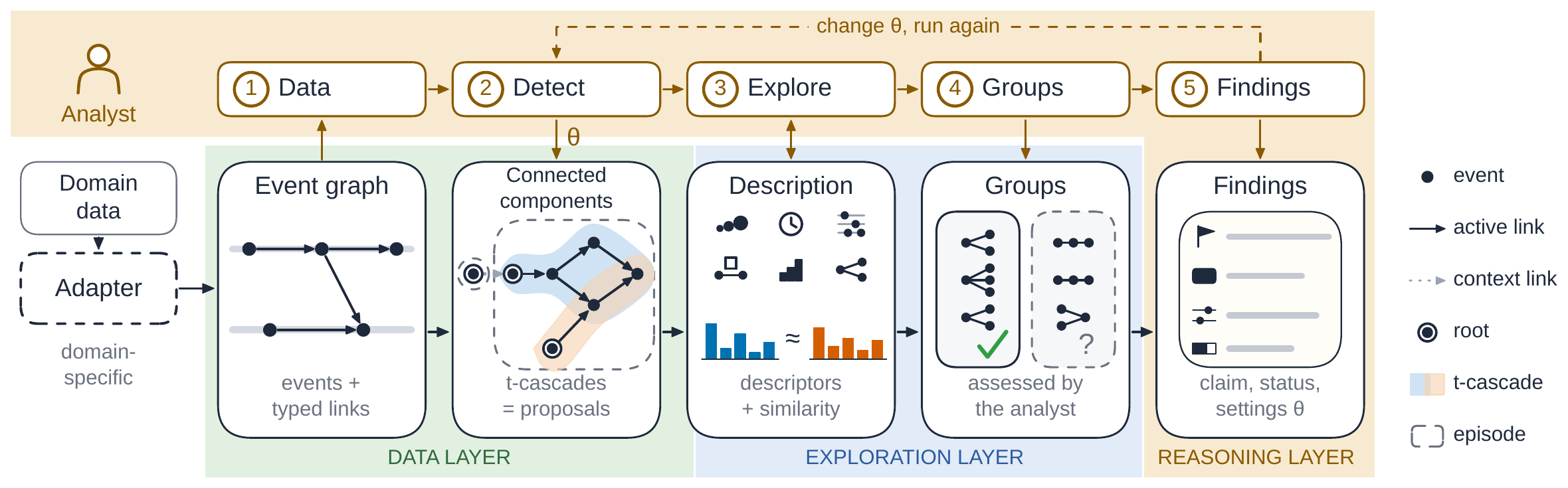}
\centering
\caption{Overview of the framework. An \textit{adapter} turns domain-specific data into events and typed links. The \datalayer, \cascadelayer{} and \reasoninglayer{} are domain independent: tentative cascades (\icon{tcascade}~\textit{t-cascades}) detection with settings~$\theta$, exploration with descriptors and similarity, assessment of cascade groups, and recording the findings and changing $\theta$ to rerun the detection.}
\label{fig:framework}
}

\maketitle
%-------------------------------------------------------------------------
\begin{abstract}
Cascades, chains of related events that spread through time, are studied in many fields, from delay propagation in rail traffic to the uptake of ideas in the scientific literature. Each domain defines cascades in its own way, leading to tailored solutions that cannot be generalized across datasets and domains. We propose a general visual analytics framework for detecting, describing and visually assessing cascades in linked event data across different domains.  Domain-specific adapters convert source data into two universal constructs, events and directed links between them, on which the domain-independent part of the framework operates. Thus, a cascade is a tentative structure: what can be reached from a root event through links under chosen lag windows. The framework includes motif- and descriptor-based means to explore large numbers of possibly large tentative cascades. The visual-interactive analysis is organized into detecting tentative cascades, characterizing their structure and magnitude, grouping similar cascades, and assessing groups and findings. We have implemented the framework in a web-based prototype that shows it can be realized and applied. To demonstrate framework versatility, we applied it to datasets from various domains: rail delays, software releases, trade-policy documents, citations of a research topic, and water discharge in the Danube basin.  

%-------------------------------------------------------------------------
%  ACM CCS 1998
%  (see https://www.acm.org/publications/computing-classification-system/1998)
% \begin{classification} % according to https://www.acm.org/publications/computing-classification-system/1998
% \CCScat{Computer Graphics}{I.3.3}{Picture/Image Generation}{Line and curve generation}
% \end{classification}
%-------------------------------------------------------------------------
%  ACM CCS 2012
%   (see https://www.acm.org/publications/class-2012)
%The tool at \url{http://dl.acm.org/ccs.cfm} can be used to generate
% CCS codes.
\begin{CCSXML}
<ccs2012>
  <concept>
   <concept_id>10003120.10003145.10003147.10010365</concept_id>
   <concept_desc>Human-centered computing~Visual analytics</concept_desc>
   <concept_significance>500</concept_significance>
  </concept>
  <concept>
   <concept>
       <concept_id>10003120.10003145</concept_id>
       <concept_desc>Human-centered computing~Visualization</concept_desc>
       <concept_significance>500</concept_significance>
       </concept>
   <concept_id>10003120.10003145.10003151</concept_id>
   <concept_desc>Human-centered computing~Visualization systems and tools</concept_desc>
   <concept_significance>300</concept_significance>
  </concept>
 </ccs2012>
\end{CCSXML}
\ccsdesc[500]{Human-centered computing~Visual analytics}
\ccsdesc[500]{Human-centered computing~Visualization}
%\ccsdesc[300]{Human-centered computing~Visualization systems and tools}

\printccsdesc   
\end{abstract}  
%-------------------------------------------------------------------------
\section{Introduction}
\label{sec:intro}

Many processes unfold as so-called \textit{cascades} (i.e., diffusion, propagation, transmission, spread, or contagion) \cite{diffusion_survey,baumgartl2025}: one event is followed by related events, which are followed by further ones.
For example, a delay of one train spreads to the delays of connecting trains; a new release of a software library is followed by releases of the packages that depend on it; a presidential order is followed by amendments or extensions; a scientific idea is developed and applied in later papers; or a flood wave travels down a river, raising the discharge at one gauge after another.
The word ``\textit{cascade}'' is used in all these fields as well as in other domains such as healthcare, environment, social media or finance. Each field defines the cascade in its own way, from its own data, types of diffusion and analysis methods~\cite{zhou2021cascade_survey,dekker2022,desmarais2015,norm_cascades,idea_impact,diffusion_survey,Usul2024PeekingAV}.

Analysts across fields ask related questions: what do cascades look like, how large do they become, how often do they occur, how do they differ from each other, where are their roots, which nodes do they affect, and how much do the answers depend on the choices made when cascades are detected?
Methods and tools to answer these questions are usually tailor-built for one domain, dataset and task and are hard to transfer to another domain or problem \cite{diffusion_survey}.

This contrast between shared questions and domain-specific definitions and tools motivated our research. We first address this \emph{domain-specificity challenge} through two research questions: What common ground can be laid under the different definitions and analysis approaches? What is inherently domain-specific, and how can it be separated from the common part? We answer them with a domain-independent conceptual and analytical framework for linked event data.

A second \textit{challenge is the domain-independent cascade reconstruction} from linked event data. Each domain and dataset has its own way of reconstructing or simulating cascades. Linked event data identify related events but cannot establish causal relations between them, as the data seldom contain the causes. A record of railway delays states that a train was late, not why. A citation states that one paper refers to another, not that the authors took over an idea. What all these data share are events and links between events, where a link holds on a stated basis: it is given in the data or derived by a rule. We introduce a reconstruction method that identifies all events reachable from a root event through links under chosen lag windows. A resulting \textit{tentative cascade} (t-cascade) may not be a causal chain. It is a proposal that the analyst explores and assesses.

A third \textit{challenge is the exploration of a large number of potentially complex t-cascades} and identification of insights, i.e., ``detect expected, discover unexpected'' \cite{thomas2006visual}. Tracing reachable events from each root can produce many complex and overlapping t-cascades. For example, analysis of 238,061 German train-delay events and 57,004 links yields 4,474 t-cascades of at least three events under one set of parameters. These t-cascades show nine combinations of chains, forks, fans and merges. To enable examination and comparative analysis, our approach combines motif-based, structural-similarity-based, and descriptor-based methods in a single workflow independent of the data domain.

The fourth challenge is the \textit{identification, explanation and communication of insights}. It requires domain knowledge and human steering of the whole analytical process.
We propose a flexible analytical workflow (\cref{fig:framework}) with views that explore cascades across the aspects of the framework. The views span the design space of cascade exploration (\cref{fig:cascadeindividualviews}) and adapt standard visualizations from information diffusion to domain-independent data~\cite{diffusion_survey,Usul2024PeekingAV}. Findings are recorded with the basis, the settings and the review coverage on which they rest.

We make the following \textit{contributions}:
\begin{itemize}
\item \textit{A conceptual framework for cascades in linked event data}: It separates the domain-specific meaning of events and links, which stays in an adapter, from generic notions: lag windows, roots, tentative cascades, and descriptors of their structure and size.
\item \textit{An approach for describing and summarizing a large set of complex cascades}: A comprehensive set of cascade descriptors and an approach to structure-based cascade similarity and grouping.
\item \textit{Prototype for applying and testing the framework}: We implement the workflow in a web-based prototype that adapts existing domain-specific visualizations to domain-independent data and records findings with their basis, settings and review coverage. The prototype is a means to test the framework on different use cases, not a tool for end users, so we do not evaluate it with users.
\item \textit{Generalizability across domains}: We applied the framework to five domains: rail delays, software releases, trade-policy documents, citations of a research topic, and water discharge in the Danube basin (\cref{sec:applications}, Appendix).
\end{itemize}

\squeezeup
\section{Related Work}
\label{sec:related}

\textbf{Diffusion visualization.}
Our work builds on the survey of information diffusion visualization by Baumgartl et al.~\cite{diffusion_survey} and on related surveys and frameworks~\cite{EventSeq_survey,Usul2024PeekingAV,baumgartl2025}.
We use the vocabulary of the survey and its distinction between the medium network, where propagation can occur, and the transmission network, which contains what actually propagated.
Our event graph corresponds to an event-based transmission network with an implicit medium network.
The survey distinguishes event-based, time-sliced, step-based and flattened representations of time.
We follow the event-based one, in which events keep their timestamps or intervals and the lag windows decide which links are followed.

The survey covers processes in which transmissions occur on a network, and the surveyed approaches show realized, simulated or inferred transmissions.
Its inclusion criteria exclude, for example, software dependency networks whose edges are deterministic dependencies rather than stochastic transmission events, and citation networks that only show the structure of the literature.
Linked event data in which a relation is stated in the data or derived by a rule, with no process model behind it, are therefore not covered. We address data of this kind. The basis of every link is shown, the sensitivity of the results to the lag windows can be examined, and one pipeline is applied to several domains.

\textbf{Notions of cascade.}
The meaning of the term depends on the field~\cite{diffusion_survey,Usul2024PeekingAV}: a tree of reshares in social media~\cite{zhou2021cascade_survey}, influence between states inferred from the timing of policy adoptions~\cite{desmarais2015}, secondary train delays along a timetable~\cite{dekker2022,wunderlich2017VisualizationDelayUncertainty}, change propagation through software dependencies~\cite{wang2014change,Zimmerman2019}, uptake of an idea along classified citations~\cite{idea_impact}, infection spread between patients~\cite{baumgartl2021SearchPatientZero,wunderlich2019visual}, and contagion between financial institutions~\cite{vonlandesberger2015VisualAnalysisContagion}.
These notions differ in what they require: an underlying network, a stochastic or modeled transmission, a known mechanism, or a tipping point.
Most analyses either presuppose the transmission, as a timetable model does for delays, or estimate it with a model, as policy diffusion studies do.
Each notion comes with its own data and methods, so a method developed in one field cannot be applied directly in another.
To our knowledge, there is no common representation under these notions.
We do not propose a replacement of these notions, but a common data layer under them.

\textbf{Visual analysis of cascades.}
Systems for tracing individual propagation paths use node-link, timeline, geographic, storyline or flow layouts~\cite{diffusion_survey}.
Examples are retweet paths in Whisper~\cite{cao2012WhisperTracingSpatiotemporal}, misinformation traces in DisTrack~\cite{villar-rodriguez2024DisTrackNewTool}, transmission pathways in hospitals~\cite{baumgartl2021SearchPatientZero}, and time-respecting paths in TPVis~\cite{oh2025TPVisTemporalPath}. Each of these systems is built for one kind of data and one notion of transmission, not generalized.

Related approaches include comparison of simulated contagion processes~\cite{vonlandesberger2015VisualAnalysisContagion}, mining and exploration of recurring patterns in collections of amino-acid mutation graphs~\cite{lenz2014visual}, exploration of network collections through statistics and distributions~\cite{freire2010manynets}, and comparison of diffusion processes for influence maximization~\cite{9829321}. Their comparison units and scales differ: Lenz et al. analyze 246 mutation graphs, while ManyNets presents several thousand network overviews. VisCas~\cite{deng2022VisualCascadeAnalytics} comes close to our work.
It infers cascades from large-scale spatiotemporal events, analyzes influences, and lets the user explore the spread visually. Its applications are traffic congestion and air pollution; the cascades result from a model for events at locations. The approach does not transfer directly to data in which the links are documented relations of several kinds, such as citations or amendments of documents.
These systems partly address the provenance and evidential basis of findings by exposing supporting graph instances or analysis settings. However, the papers do not clearly state whether each finding is systematically recorded with its supporting evidence, analysis settings, and the graphs reviewed.

Common approaches to dealing with large numbers of graphs include overview of descriptors~\cite{freire2010manynets}, clustering and topic modeling based on descriptor-based graph similarity~\cite{von2009visual,von2015mobilitygraphs,lekschas2017hipiler,koop2013visual,van2015reducing} and following detailed inspection of  groups of similar graphs. We build upon these ideas an extend them for graphs in the form of general cascades not restricted to trees~\cite{sondag2022visual,sondag2025cluster}.

\textbf{Event sequences and temporal networks.}
Event sequence systems~\cite{EventSeq_survey} aggregate the sequences of records into pathways, simplified sequences or frequent patterns~\cite{outflow,eventflow,frequence} and support iterative building of cohorts~\cite{COQUITO}.
These systems analyze collections of record-level sequences, such as patient histories or user activity sequences.
Links between events of different entities are not part of their data model.
We take over the ideas of summarizing by shape and of building groups iteratively and apply them to cascade structures that can involve multiple entities. Dynamic graph visualization shows how network structure changes over time~\cite{beck2014state,beck2017}.
It is the evolving graph, not cascades extracted from it.
MoNetExplorer suggests window sizes for slicing a dynamic network and supports outcome comparison~\cite{jung2024MoNetExplorerVisualAnalytics}. The sensitivity to window choice also applies us.

The structure underlying our framework is closest to the temporal event graph~\cite{EventGraph}, which takes events as vertices and connects events that follow each other within a time window. Temporal networks provide time-respecting paths, reachability~\cite{holme2012} and temporal motifs~\cite{kovanen2011}. In process mining, high-level event mining derives cascades of high-level events from a propagation relation with a proximity threshold~\cite{bakullari2022}.
Object-centric event data let one event refer to several objects~\cite{fahland2022}. The first formalism uses one propagation relation with one threshold. The second does not link events by time lags. Neither documents the basis of a link or supports its assessment by an analyst. We add both, and a lag window for each link kind.

\textbf{Summary of gaps.}
The related work leaves three gaps: (1) a common data layer and a domain-independent detection of cascades in event data with documented links; (2) cascade descriptors and a structural similarity measure that support grouping and comparison of large collections of cascades by their structure; and (3) a systematic record of the basis, the settings and the review coverage on which a statement about cascades rests.
We address them in \cref{sec:framework}, \cref{sec:approach-large} and \cref{sec:tool}, respectively.

\squeezeup
\section{Conceptual and Analytical Framework}
\label{sec:framework}

The framework follows the data science process in three layers (\cref{fig:framework}). The \datalayer{} represents events, their entities and typed directed links, and derives an event graph and tentative cascades (\icon{tcascade}~t-cascades) under analysis parameters~$\theta$ (\cref{sec:fw-data,sec:fw-cascades}). Domain-specific decisions (what an event is and what relations connect events) stay with adapters that extract events and links from raw data.

The \cascadelayer{} describes, compares and groups t-cascades using descriptors and structural similarity (\cref{sec:approach-large}). The \reasoninglayer{} supports the analyst in assessing these proposals and reporting findings. \Cref{sec:tool} describes this process through the prototype, from data exploration and parameter setting to cascade exploration, group assessment and findings.

\begin{runningexample}
We use train delays on the German passenger rail network (one of the largest and busiest in Europe, with 5,400 stations and thousands of trains daily) from July 2024 through September 2026 as a running example. The data come from \url{https://huggingface.co/datasets/piebro/deutsche-bahn-data}.
\end{runningexample}

\subsection{Design Rationale}
\label{sec:fw-rationale}

Domains differ in what they consider an event and which relations between events are meaningful. Separate tools would duplicate analytical methods, while a single tool interpreting all source data would require extensive domain-specific knowledge. We therefore separate data handling from representation and analysis. Domain adapters convert source data into events, entities and links. The framework applies the same methods to detect, visualize and analyze t-cascades.

Establishing causation requires domain-specific knowledge and methods beyond the framework. Results depend on the events and links supplied by the adapter and on the analysis parameters, so completeness is not claimed. The analyst decides whether a proposal constitutes a cascade in the domain's sense.
\begin{runningexample}
The rail adapter determines what is a delay event and which events could be linked. The same reachability calculation then applies within a station and across the network.
\end{runningexample}

\subsection{Data Abstraction}
\label{sec:fw-data}

\begin{figure}[htb]
  \centering
  \includegraphics[width=\linewidth]{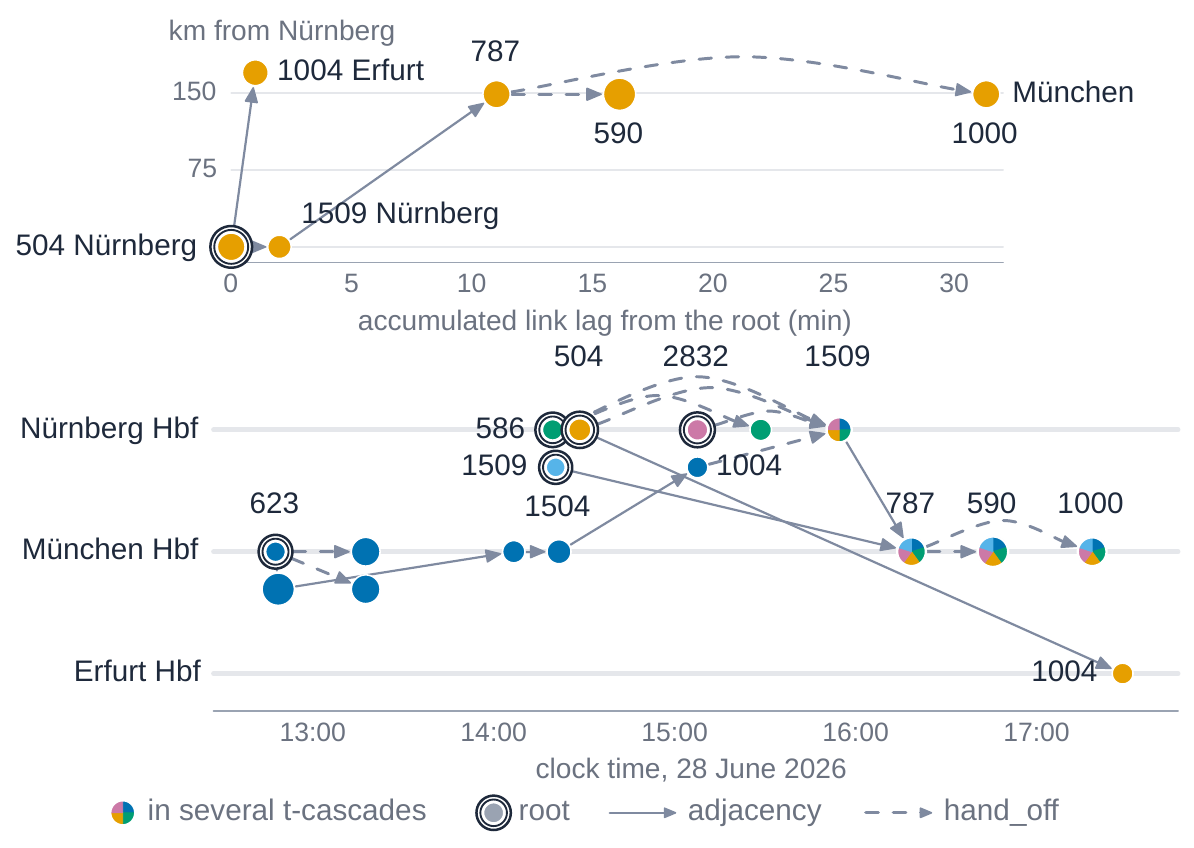}
    \caption{
    Top: The t-cascade rooted at a delay event of train 504 at N{\"u}rnberg Hbf represented in a place-time diagram. Bottom: All t-cascades of its episode, one color per t-cascade; orange marks the one shown above.
    }
  \label{fig:rail_cascade504}
\end{figure}

An adapter provides entities $N$, events $E$ and directed links $L$ between events. An optional \textit{entity structure} $S=(N,R_N)$ records relations between entities, such as track connections between stations or dependencies between software packages. As in object-centric event data~\cite{fahland2022}, each event refers to one or more entities with specified roles. Exactly one is its \textit{anchor}: the entity at which the event happens or is observed.
\begin{runningexample}
For railways, the anchor entities are train stations; in~\cref{fig:rail_cascade504}, bottom, cascade-affected stations are mapped to horizontal lanes.
\end{runningexample}

An event $e\in E$ has an identifier, a kind, provenance and a time represented as an instant or interval with stated precision. It may also have a label, such as the policy being adopted, and a weight, such as delay minutes. The adapter documents the meaning, coverage and limitations of these data.
\begin{runningexample}
By 14:28 on 28 June 2026, a delay of a transit train 504 at N{\"u}rnberg Hbf grew by 27 minutes, exceeding the adapter's 15-minute threshold (\cref{fig:rail_cascade504}). %, possibly caused by extreme heat waves reported by DWD.de~\cite{dwd}. 
The event kind is \textit{origin}, and its weight is 27 minutes. The adapter records delay growth between and during stops and reconstructs event intervals from timetables, typical running times and accumulated delays.
\end{runningexample}

A link $\ell=(e,e',k,g,\lambda)$ records a directed relation from event $e$ to event $e'$, with kind $k$, gap $g$ and lag $\lambda$. Kinds describe relations such as a train waiting for a connecting train or one paper citing another. The adapter documents link evidence, for example, given in the data, derived by a rule, judged by an expert, or inferred by a model \cite{desmarais2015}. These are documented relations, not necessarily causal ones.

\begin{runningexample}
An \textit{adjacency} link connects the delay of train 1509 at N{\"u}rnberg to that of train 787 at M{\"u}nchen (\cref{fig:rail_cascade504}, top). The trains followed one another on a shared track segment within the adapter's 90-minute limit. The adapter also derives \textit{hand-off} links for connecting trains waiting for delayed arrivals (trains 504 and 1509 at N{\"u}rnberg) and \textit{explains} links relating late arrivals to extra dwell at the same stop, both within 1--30 minutes. These links are rule-based propagation proxies derived from timetable and delay records.
\end{runningexample}

The \textit{gap} $g$ is the time between event starts. The \textit{lag} $\lambda$ is the interval relevant to the link kind and defaults to the gap if no separate interval is supplied. Event starts determine temporal order. For each link kind, the analyst sets a \textit{lag window}: the admissible range of lags (\cref{sec:fw-cascades}).

\begin{runningexample}
For trains 1509 and 787, the lag is their headway on the shared segment, about 9 minutes. The horizontal axis in~\cref{fig:rail_cascade504}, top, accumulates link \textit{lags} from the root. The \textit{gap} instead uses the reconstructed starts of delay growth, which may precede the shared segment by several stops.
\end{runningexample}

\squeezeup
\subsection{Event Graph and Detecting t-Cascades}
\label{sec:fw-cascades}

The adapter's events and links form an event graph, from which the analysis graph is derived under a parameter set $\theta$. A link is \textit{admissible} if it respects temporal order and its lag falls within the lag window for its kind. Temporal ordering uses event start times. If two events are simultaneous at their stated precision, a link between them is admissible only if its direction is supplied by the data or an adapter rule, rather than inferred from timing alone.

An admissible link is \emph{active} if its kind is selected for propagation. Only active links are followed during cascade extraction; other recorded links are retained as \emph{context links}. Selecting a link as active does not imply that it is causal.

\begin{runningexample}
In the rail example, the analyst selects adjacency and hand-off links for propagation, leaving explains links as context. The upper lag bounds are 30 minutes for adjacency and 20 minutes for hand-offs. The adjacency link from train 1509 at N{\"u}rnberg to train 787 at M{\"u}nchen lies within its lag window, so extraction can follow it. For hand-offs, the 20-minute upper bound excludes links with lags exceeding 20 minutes within the adapter's 1--30-minute range.
\end{runningexample}

To resolve cycles among simultaneous events, we contract each cyclic strongly connected component of active links into a \emph{compound event}, retaining its constituent events. The resulting \textit{graph of active links}, $G_\theta=(V_\theta,A_\theta)$, is a directed acyclic graph. Its vertices represent events or compound events, and its edges represent active links between these vertices. The parameters governing graph construction include the lag windows, the rule for simultaneous events and the active link kinds.

The weakly connected components of $G_\theta$ are \textit{episodes}~\cite{EventGraph} and partition its vertices. A \emph{root} is a vertex with no incoming active link. It marks a starting point in the analysis graph, not necessarily the beginning of the phenomenon, because predecessors may lie outside the observed data. An event is \emph{externally fed} if it has an incoming context link, for example, one whose lag falls outside its window or whose kind is excluded from propagation. This $G_\theta$-dependent label does not imply an external cause. Analysts may exclude these roots; by default, they are included and marked.

\begin{figure}
  \centering
  \includegraphics[width=\linewidth]{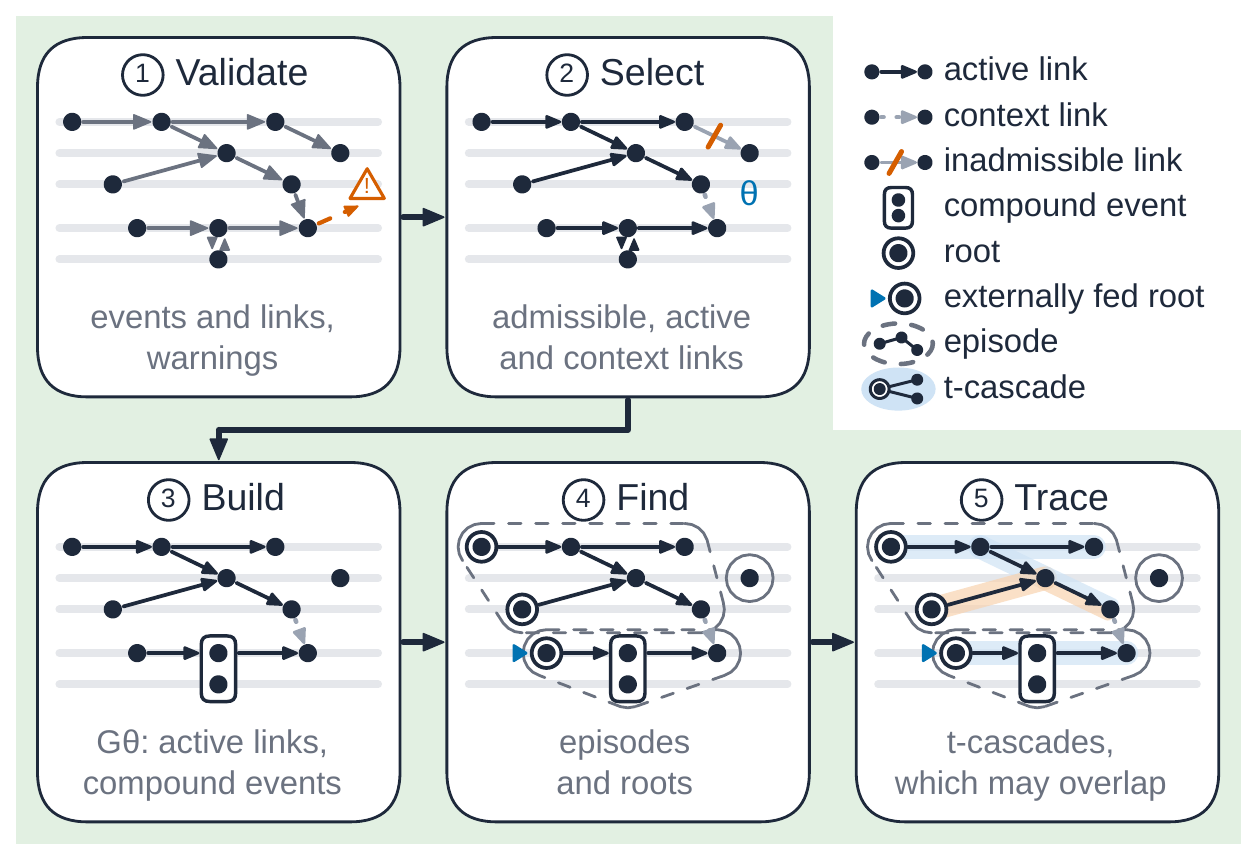}
  \caption{Detection of \icon{tcascade}~t-cascades in five steps, illustrated with the same example graph. Lanes represent entities and time runs to the right. (1)~Validate the adapter output; a missing link target raises a warning. (2)~Select admissible links and mark \icon{link-active}~active links; other recorded links remain \icon{link-context}~context links. (3)~Build $G_\theta$, contracting cycles among simultaneous events into \icon{compound}~compound events. (4)~Identify \icon{episode}~episodes and \icon{root}~roots. (5)~Trace and extract t-cascades; multicolored glyphs indicate shared events.}
  \label{fig:detect-grid}
\end{figure}

For each root $r$ used for extraction, a \textit{tentative cascade} (t-cascade) consists of $r$ and every vertex reachable along active links:
\begin{equation}
  V_r=\{r\}\cup\{v\in V_\theta:r\leadsto v\},
  \qquad
  C_\theta(r)=G_\theta[V_r],
\end{equation}
where $r\leadsto v$ denotes reachability along active links. The induced subgraph $G_\theta[V_r]$ contains these vertices and all edges of $G_\theta$ whose endpoints lie in $V_r$. T-cascades can overlap when vertices are reachable from several roots, whereas episodes do not overlap. An isolated event forms a singleton episode and, if used as a root for extraction, a singleton t-cascade. Given the adapter output and $\theta$, detection proceeds in five steps (\cref{fig:detect-grid}):
\begin{enumerate}
  \item \textbf{Validate} event identifiers, times, references and link endpoints, and record warnings.
  \item \textbf{Select} admissible links according to temporal order and lag windows, and mark active links.
  \item \textbf{Build} $G_\theta$ from the active links, contracting cycles among simultaneous events into compound events.
  \item \textbf{Find} episodes and roots, and apply the setting for externally fed roots.
  \item \textbf{Trace} t-cascades from the roots used for extraction and compute their descriptors.
\end{enumerate}

\begin{runningexample}
Following active links from the root event of train 504 reaches five further events: train 1509 at N{\"u}rnberg, train 1004 at Erfurt, and trains 787, 590 and 1000 at M{\"u}nchen. The same episode contains four other t-cascades (\cref{fig:rail_cascade504}, bottom). Relative to train 504's root event, one starts at M{\"u}nchen about 100 minutes earlier (train 623, whose t-cascade contains 11 events), two start at N{\"u}rnberg 8 and 9 minutes earlier (trains 1509 and 586, respectively), and one starts 39 minutes later (train 2832). The later event of train 1509 at N{\"u}rnberg is shared by four t-cascades, and the events of trains 787, 590 and 1000 at M{\"u}nchen are shared by all five. Shared events are drawn as glyphs combining the colors of their t-cascades.
\end{runningexample}

The graph is stored once, and individual t-cascade subgraphs are constructed on demand rather than stored as separate graph copies, as overlapping t-cascades may share many vertices and links. If a size cap interrupts traversal, the resulting t-cascade is marked as truncated and its descriptors as incomplete. The output records parameters, adapter version and input data identity for reproducibility.

A t-cascade is a proposal, not a finding. An analyst may accept, edit or reject it, individually or, more often, through a verdict on a group of t-cascades~(\cref{sec:tool}). An \emph{accepted cascade} is a proposal approved by the analyst, together with any edits and the assessment rationale. It may therefore differ from the original t-cascade.

\textbf{Parameter sensitivity.}
Lag windows affect which links are active and hence the resulting episodes and t-cascades. To assess this effect, the analyst can perform a \textit{lag-window sweep}, varying the window for one link kind while keeping the other settings fixed. For each setting, the sweep reports the number of non-singleton episodes, the share of events in the largest episode and the median t-cascade size. When a window is widened, rapid growth of the largest episode indicates that previously separate episodes are merging. The sweep only changes the selection of links supplied by the adapter; it cannot create new links.

\begin{runningexample}
We compared upper adjacency lag bounds of 20 and 30 minutes while keeping the upper hand-off lag bound fixed at 20 minutes. These settings yield 3,663 and 4,474 \icon{tcascade}~t-cascades of at least three events, respectively. We use the 30-minute upper bound in the subsequent analysis to include candidate relations between following trains at longer headways.
\end{runningexample}

\section{Describing and Comparing Cascades}
\label{sec:approach-large}
Detection returns one t-cascade for each selected root~(\cref{sec:fw-cascades}).
The resulting collection may contain thousands of overlapping t-cascades. We use descriptors to summarize them (\cref{sec:fw-describe}), structural profiles to compare them (\cref{sec:fw-summary}), and groups to support inspection (\cref{sec:fw-groups}).

\subsection{Cascade Descriptors}
\label{sec:fw-describe}

%We propose a set of descriptors that are independent of the domain and of the data type. They serve to explore and compare t-cascades, to give an abstract overview of a single t-cascade, and to summarize and group many t-cascades. The choice of a set of descriptors should enable a comprehensible description from various perspectives, should cover a broad range of aspects of cascades as well as it should enable further data summarization such as similarity-based grouping or filtering. In the area of information diffusion, many descriptors exist, but a standardized set of domain-independent descriptors for cascades is still missing~\cite{diffusion_survey,Usul2024PeekingAV}.

%Based on a survey of existing cascade descriptors and focusing on general (non-specific) descriptors~\cite{diffusion_survey,Usul2024PeekingAV,lenz2014visual,wunderlich2019visual,gove2022gragnostics,vonlandesberger2015VisualAnalysisContagion}, we propose the following unified and widely-applicable set of descriptors for cascades. Note, we do not claim their robustness and efficiency, rather focus on comprehensibility and complementarity:

Many cascade descriptors exist, but we are not aware of a standard domain-independent set~\cite{diffusion_survey,Usul2024PeekingAV}. We propose a set based on existing work~\cite{lenz2014visual,wunderlich2019visual,gove2022gragnostics,vonlandesberger2015VisualAnalysisContagion} selected for comprehensibility and complementarity; we have not assessed their robustness or efficiency. The descriptors support the exploration of individual t-cascades and the filtering, grouping and comparison of collections. The applicability of a descriptor depends on the available data.

\begin{figure}
  \centering
  \includegraphics[width=.9\linewidth]{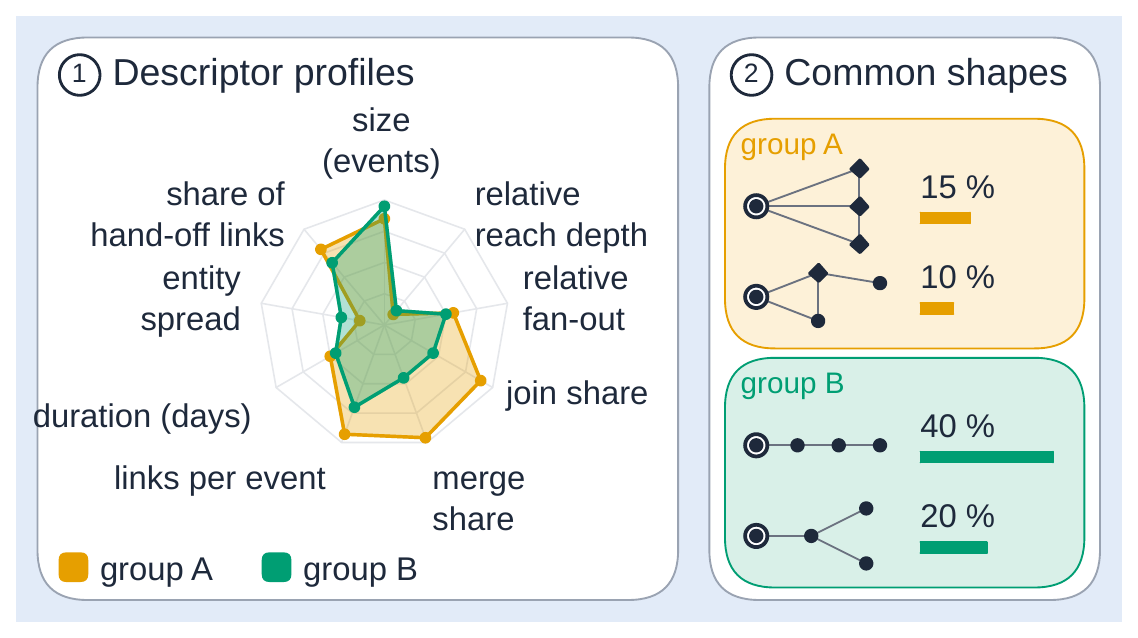}
  \caption{Comparison of two groups of train delay t-cascades: (1)~descriptor profiles and (2)~the two most common shapes of each group and their shares.}
  \label{fig:features}
\end{figure}

We describe cascades along six complementary dimensions (i.e., aspects) (\cref{fig:features,fig:elements}):
\begin{itemize}
  \item \textbf{Size:} extent to which the cascade spreads on the data (without time)~\cite{vonlandesberger2015VisualAnalysisContagion,wunderlich2019visual}. Size descriptors include~\cite{diffusion_survey}  number of events (i.e., nodes), numbers of links, reach depth, and longest chain.
  \item \textbf{Time:} How fast and how long a cascade spreads~\cite{vonlandesberger2015VisualAnalysisContagion,wunderlich2019visual}. The descriptors are the duration, the link-lag distribution and the temporal profile of events.
  \item \textbf{Entity space:} which entities the cascade affects. One cascade can contain one entity several times, for example several train delays at the same station. The descriptors are the frequency across anchor entities and types, locality, boundary crossing, and the function of an entity (e.g., root or end of the cascade).
  \item \textbf{Links:} the mix of link kinds, such as a train waiting for another or a document amending another, and the number of boundary links, i.e., context links with exactly one end in the cascade. These links are not followed during cascade extraction. They may suggest that a cascade extends beyond what is shown.
  \item \textbf{Content and impact:} the diversity of event kinds, measured by their entropy, and, where meaningful weights exist, the magnitudes of individual events and how they add up in the cascade.
  \item \textbf{Structure:} the arrangement of linked events, described using motifs~(\cref{sec:fw-summary}). T-cascades of the same size can have different structures, such as a chain or a fan.
\end{itemize}

\begin{runningexample}
Group~A in~\cref{fig:features} has t-cascades with relatively many events, short durations and low entity spread. Its share of hand-off links and number of links per event are relatively high. Fans and combinations of fans and chains are the most common shapes.
\end{runningexample}

\subsection{Structure and Similarity}
\label{sec:fw-summary}
The t-cascades are directed acyclic graphs after the contraction of cycles~(\cref{sec:fw-cascades}). They can branch and merge and need not be trees. Motifs have been used to describe graph structure in network analysis and visualization~\cite{lenz2014visual,milo2002network,dunne2013motif,liu2018graph,kwon2017would,cakmak2022motif}. We use motifs to describe t-cascades and compare sequences of local structural roles. The method has four steps: motifs name typical shapes, a symbol records the local role of each vertex, sequences of symbols ($n$-grams) record how these roles connect, and their normalized counts form a profile that is compared by cosine similarity.

\textbf{Motifs.}
We distinguish four motifs. A \emph{chain}~\icon{motif-chain} contains one or more consecutive relay vertices, each with one predecessor and one successor. The shortest chain run spans three vertices and two links. A \emph{fork}~\icon{motif-fork} is a vertex with exactly two successors, a \emph{fan}~\icon{motif-fan} has three or more successors, and a \emph{merge}~\icon{motif-merge} has two or more predecessors. A vertex can have several roles, and a t-cascade can contain several motifs.

\begin{runningexample}
At M{\"u}nchen Hbf, the delay events of trains 535, 704, 1222 and 1502 form a chain~(\cref{fig:rail_shapes_single_station}). At D{\"u}sseldorf Hbf, the event of train 109 links to those of trains 1033, 1803 and 721, forming a fan. The event of train 1803 also links to those of trains 1033 and 721, forming two merges. The cascade continues from train 1033 to train 1011.
\end{runningexample}

\begin{figure}[htb]
  \centering
  \includegraphics[width=.9\linewidth]{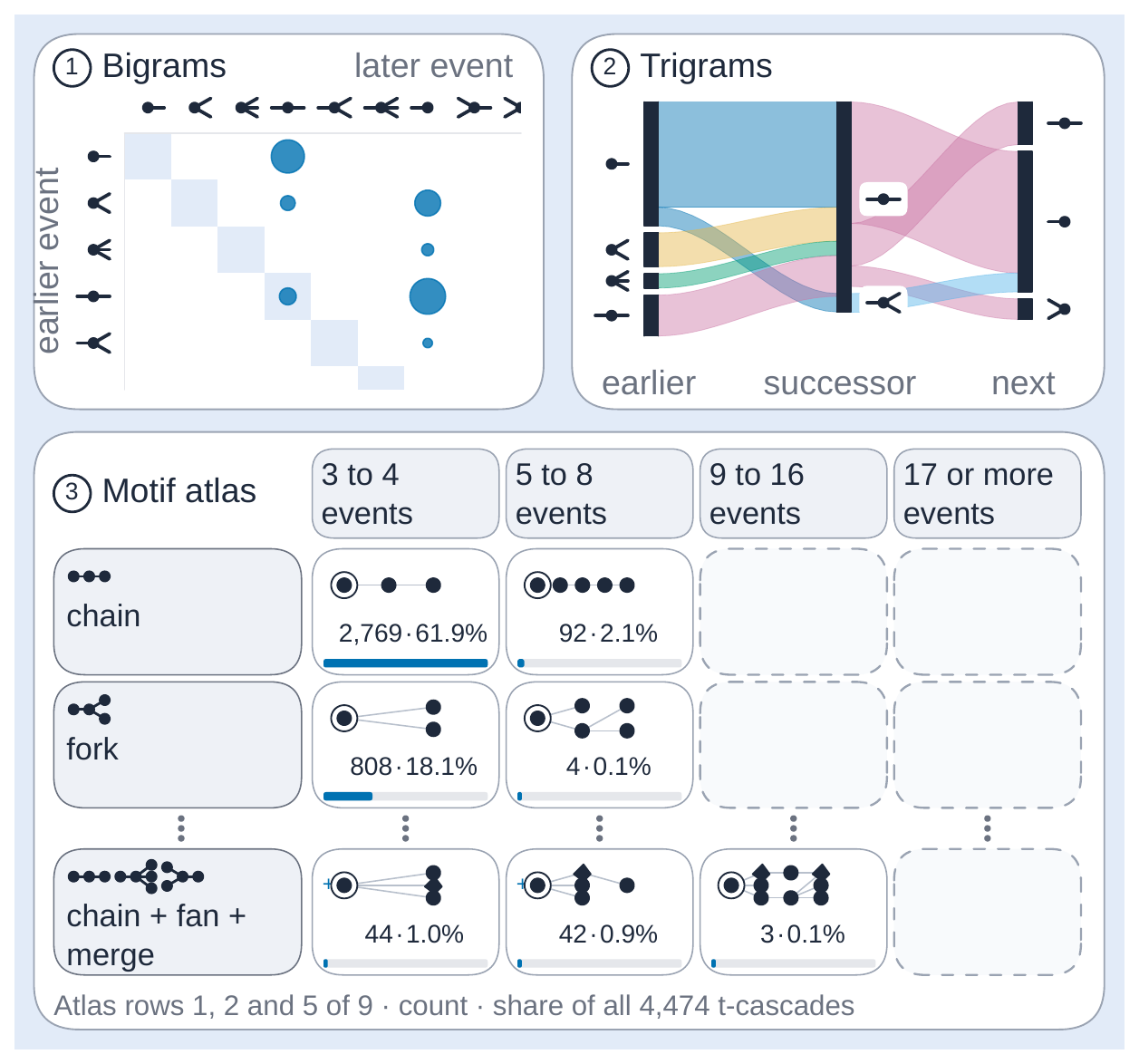}
  \caption{Structural summaries of train-delay t-cascades: (1)~a bigram matrix, (2)~a trigram flow diagram, and (3)~a motif atlas counting t-cascades by motif combination and size. \icon{motif-fan}: a vertex with three or more successors; \icon{motif-merge}: a vertex with two or more predecessors.}
  \label{fig:elements}
\end{figure}

\textbf{Structural symbols.}
We represent the local structure of each vertex $v$ by
\[
  s(v)=\bigl(\min(\mathrm{in}(v),2),\,
                 \min(\mathrm{out}(v),3)\bigr),
\]
where $\mathrm{in}$ and $\mathrm{out}$ count predecessors and successors. The 12 possible symbols distinguish no, one or at least two predecessors, and no, one, two or at least three successors. They describe local structure independently of event kinds, entities and times. The symbols label the rows and columns of the bigram matrix in~\cref{fig:elements}.

\textbf{Profiles and similarity.}
We count unigrams at vertices, bigrams along directed links, and trigrams along directed paths of two links~(\cref{fig:elements}). For a t-cascade $C$ and order $n$, we normalize the count vector $\mathbf{c}^{(n)}_C$ by the sum of its entries to obtain the profile $\mathbf{p}^{(n)}_C$.

For a group, we can average the profiles, giving each t-cascade equal weight, or pool the counts before normalization, giving more weight to t-cascades with more $n$-grams. T-cascades without an $n$-gram of the chosen order are excluded from that order's group profile and similarity comparisons.

For two nonzero profiles $\mathbf{x}$ and $\mathbf{y}$ of the same order, we use cosine similarity:
\[
  \operatorname{sim}(\mathbf{x},\mathbf{y})=
  \frac{\mathbf{x}\cdot\mathbf{y}}
       {\lVert\mathbf{x}\rVert_2\,\lVert\mathbf{y}\rVert_2}.
\]
It ranges from 0 when the profiles share no $n$-gram type to 1 when they contain the same types in the same proportions. For clustering, we also use inverse document frequency (IDF) weights, which give more weight to rare patterns~(\cref{fig:rail_similarity_clusters}).

Higher-order profiles capture more local context, but they do not uniquely determine graph structure~\cite{kwon2017would}. For small t-cascades, we also record the \emph{level sequence}, the number of vertices at each shortest-path distance from the root. We can compare profiles within size bands, since profiles may vary with cascade size.

\begin{runningexample}
Chains, forks and their combinations are common in the rail data~(\cref{fig:elements}). A three-event chain at one station has one root-to-relay and one relay-to-end bigram, and one root--relay--end trigram. The four-event chain at M{\"u}nchen Hbf has an additional relay-to-relay bigram. The unweighted cosine similarity of their bigram profiles is $\approx 0.82$.
\end{runningexample}

\squeezeup
\subsection{Grouping Cascades}
\label{sec:fw-groups}

\begin{figure}[htb]
  \centering
  \includegraphics[width=0.9\linewidth]{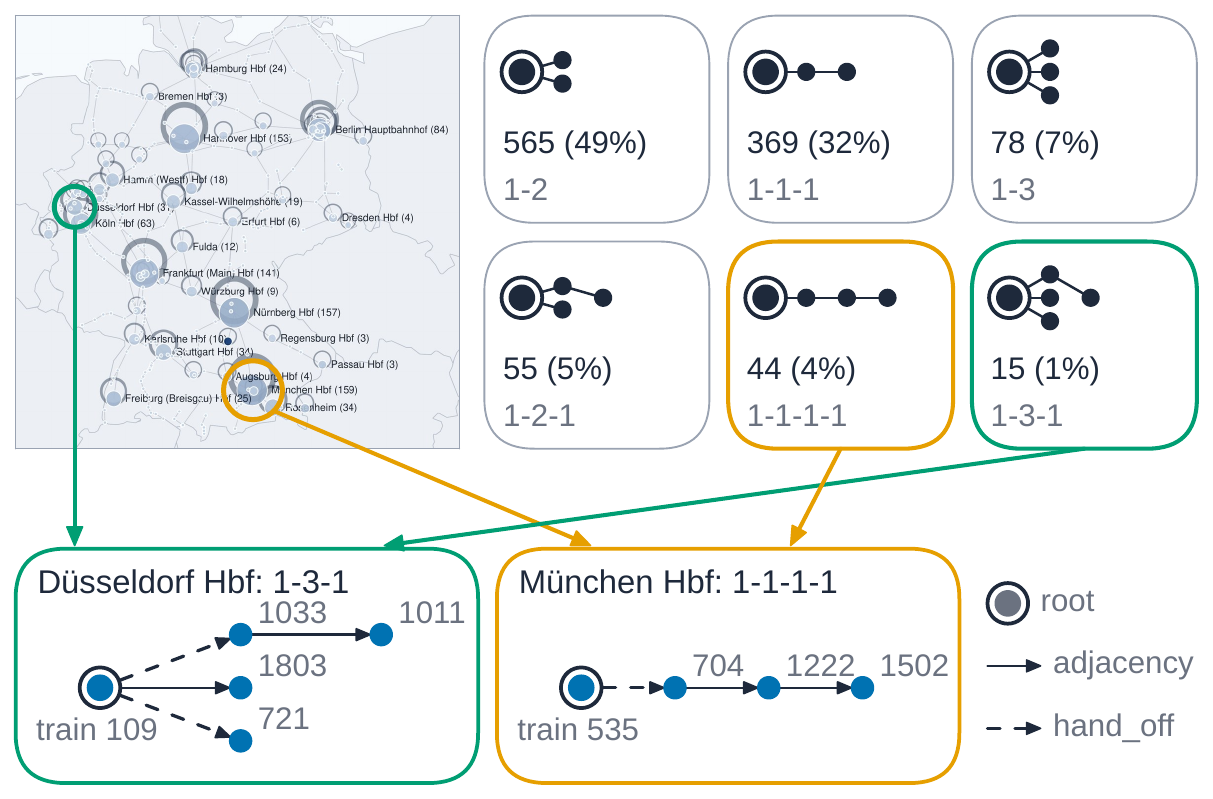}
  \caption{The 1,151 single-station t-cascades: stations (left), the six most common shapes (right), and examples from D{\"u}sseldorf and M{\"u}nchen. Labels (1-2, 1-1-1, etc.): events per level}
  \label{fig:rail_shapes_single_station}
\end{figure}

\begin{figure}[htb]
  \centering
  \includegraphics[width=\linewidth]{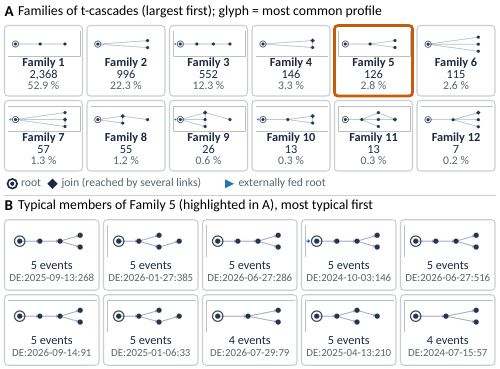}
  \caption{Grouping t-cascades by structural similarity. \textbf{A.}~Twelve families obtained by hierarchical clustering. Each card shows the most common profile as a glyph, the family size, and its share of the t-cascades in view. \textbf{B.}~A sample of members of Family~5, ordered by closeness to the center of the cluster.}
  \label{fig:rail_similarity_clusters}
\end{figure}

A \emph{selection} is defined by a rule, such as the root station, a time period~(\cref{fig:rail_shapes_single_station}), or an episode, and its members need not have similar structures. An episode that contains several t-cascades yields a group of all of them. Some applications require such groups. In river networks, t-cascades from different roots merge at confluences, and all later events belong to each of the merged t-cascades. Analyzing a single root then misses the shared downstream events, so the analyst needs to examine the episode. The t-cascades remain distinct, and the episode only sets the scope of the analysis. A \emph{type group} represents a candidate cascade category based on structural similarity~(\cref{fig:rail_similarity_clusters}). It may contain t-cascades with the same motif combination and size band, or t-cascades similar to a reference. Groups can overlap and can be split, merged or reduced during assessment.

\begin{runningexample}
Of the 4,474 \icon{tcascade}~t-cascades with at least three events, 1,151 are confined to one station. Their roots are most frequent in M{\"u}nchen, N{\"u}rnberg, Hannover and Frankfurt (159, 157, 153 and 141, respectively; \cref{fig:rail_shapes_single_station}). Among the single-station t-cascades, 565 (49\%) have three events with the root linked to the other two, and 369 (32\%) form a three-event chain. Such patterns may occur when trains wait for a free track or a delayed connection. Both situations can occur at the same station.
\end{runningexample}

\begin{runningexample}
We cluster t-cascades using average-linkage hierarchical clustering and IDF-weighted cosine similarity. The analyst cuts the dendrogram to choose the number of families, here 12~(\cref{fig:rail_similarity_clusters}A). Selecting a family shows its members ordered by typicality. The shown members of Family~5 combine a short chain and a fork, with variations in branching position and branch length~(\cref{fig:rail_similarity_clusters}B). The analyst can adopt a family as a group for further analysis.
\end{runningexample}

\squeezeup
\section{Workflow and Prototype Implementation}
\label{sec:tool}

The framework supports the analyst in selecting and assessing data, setting detection parameters, exploring t-cascades, assessing groups and reporting findings. Following the knowledge generation model~\cite{sacha2014} and visual analytics as model building~\cite{andrienko2018}, the algorithm proposes structures, while the analyst develops and assesses their interpretation.

We implemented the workflow in a browser-based prototype to test and refine the framework. The prototype provides views for each analytical step~(\cref{fig:framework}). The analyst can explore t-cascades using their descriptors, structural types and profiles, and select individual proposals or groups for review. For large collections, assessment can be made at the group level. The analyst can split, merge or reduce groups and edit individual proposals. The \reasoninglayer{} records findings and their supporting evidence~(\cref{sec:toolFindings}).

We follow the German rail example through the workflow, from the initial exploration of delay events to the assessment of a candidate finding.

\squeezeup
\subsection{Initial Data Exploration and Cascade Detection}
\label{sec:toolData}

The prototype loads data prepared by domain adapters and supports their preprocessing for analysis. The analyst reviews what the events, entities and links represent, as well as the data's coverage, censoring and limitations~(\cref{sec:fw-data}). Other considerations include the observation period, time precision, available entity structure and positions.
Views of event counts over time, link-lag distributions and entity locations help the analyst examine the data and select periods of interest. For the rail data, the prototype shows event counts over time and on station maps~(\cref{fig:june2026}).

\begin{runningexample}
The weekly event count has an unusually high peak in late June 2026~(\cref{fig:june2026}). We return to this week after examining the t-cascades detected across the full period~(\cref{sec:toolFindings}).
\end{runningexample}

The analyst selects active link kinds and their lag windows and can vary these settings before choosing a detection run for inspection. A sweep over a lag bound supports the assessment of how the detected episodes and t-cascades depend on that bound~(\cref{sec:fw-cascades}).

\squeezeup
\subsection{Exploration of Large Collections of Cascades}
\label{sec:toolExplore}

The prototype supports several ways to select and group t-cascades using the descriptors and structural profiles in~\cref{sec:approach-large}:
\begin{itemize}
  \item Grouping by structure shows which shapes recur within a selection, as in the single-station gallery in~\cref{fig:rail_shapes_single_station}.
  \item Filtering by descriptor values supports the selection of t-cascades with properties of interest and the formation of groups for comparison~(\cref{fig:features}).
  \item Similarity to a reference t-cascade supports the identification and exploration of structurally similar proposals.
  \item Hierarchical clustering groups t-cascades into \emph{families} by their motif frequencies, independently of size (\cref{sec:fw-summary}). The analyst chooses the number of families, inspects their common profiles and typical members, and can adopt a family as a group~(\cref{fig:rail_similarity_clusters}).
\end{itemize}

\begin{runningexample}
To examine delays extending beyond a single hub, we select t-cascades whose events have at least five distinct station anchors. This leaves 13 \icon{tcascade}~t-cascades for inspection. Six are \icon{motif-chain}~chains of five to seven events including the root~\icon{root}, four are \icon{motif-fork}~forks, two are \icon{motif-fan}~fans, and one is a \icon{motif-merge}~merge.
\end{runningexample}

\squeezeup
\subsection{Exploration of Groups of Cascades}
\label{sec:toolGroup}

The analyst can explore and assess groups through summaries of their descriptors and views of individual members.

\paragraph*{Group Overview.}
The prototype summarizes the descriptors from~\cref{sec:fw-describe} for each group and supports comparison between groups. For example, the radar chart in~\cref{fig:features} shows differences in structural and link descriptors.

\begin{runningexample}
The analyst groups all 4,474 \icon{tcascade}~t-cascades by the number of stations they reach: one (1,151), two (2,178), three (1,021), four (111), and five or more (13). \\ The single-station and two-station groups both have a median size of three events. In the single-station group, 44\% of the t-cascades are classified as \icon{motif-fork}~forks and 37\% as \icon{motif-chain}~chains. Hand-off links account for 63\% of their links. A t-cascade with any merge is classified as a merge, which explains why fewer are classified as forks than the 49\% with a root followed by two events in~\cref{fig:rail_shapes_single_station}. In the two-station group, 70\% are classified as chains and 57\% of the links are adjacency links.
\end{runningexample}

\begin{figure}[htb]
  \centering
  \includegraphics[width=.9\linewidth]{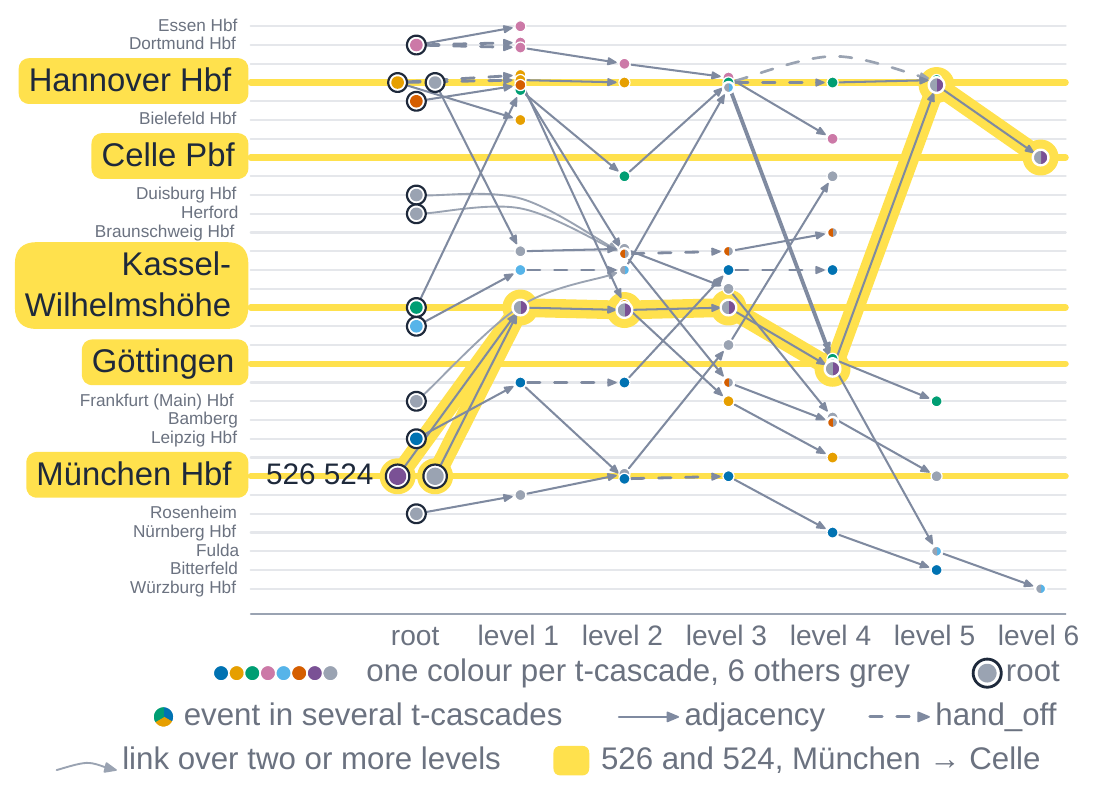}
  \caption{Layered representation of 13 t-cascades reaching five or more stations. Events reached by several t-cascades are split into colored slices. Yellow highlights the route of trains 526 and 524 from M{\"u}nchen to Celle.}
  \label{fig:rail_5+_layers}
\end{figure}

\paragraph*{Individual Cascade Inspection.}
The analyst can inspect and compare group members in a union node-link diagram inspired by visual graph summaries~\cite{koop2013visual}~(\cref{fig:rail_5+_layers}). Each t-cascade has a color, and events shared by several t-cascades are split into colored slices.

\begin{runningexample}
Two of the 13 t-cascades start in M{\"u}nchen within two hours of one another. In the layered view, we can follow their shared events north along the long-distance line toward Hamburg, through Kassel-Wilhelmsh{\"o}he, G{\"o}ttingen and Hannover to Celle~(\cref{fig:rail_5+_layers}). The t-cascade of train 526 has three successive delay events at Kassel-Wilhelmsh{\"o}he, at levels 1 to 3.
\end{runningexample}

\begin{figure}
  \centering
  \includegraphics[width=.9\linewidth]{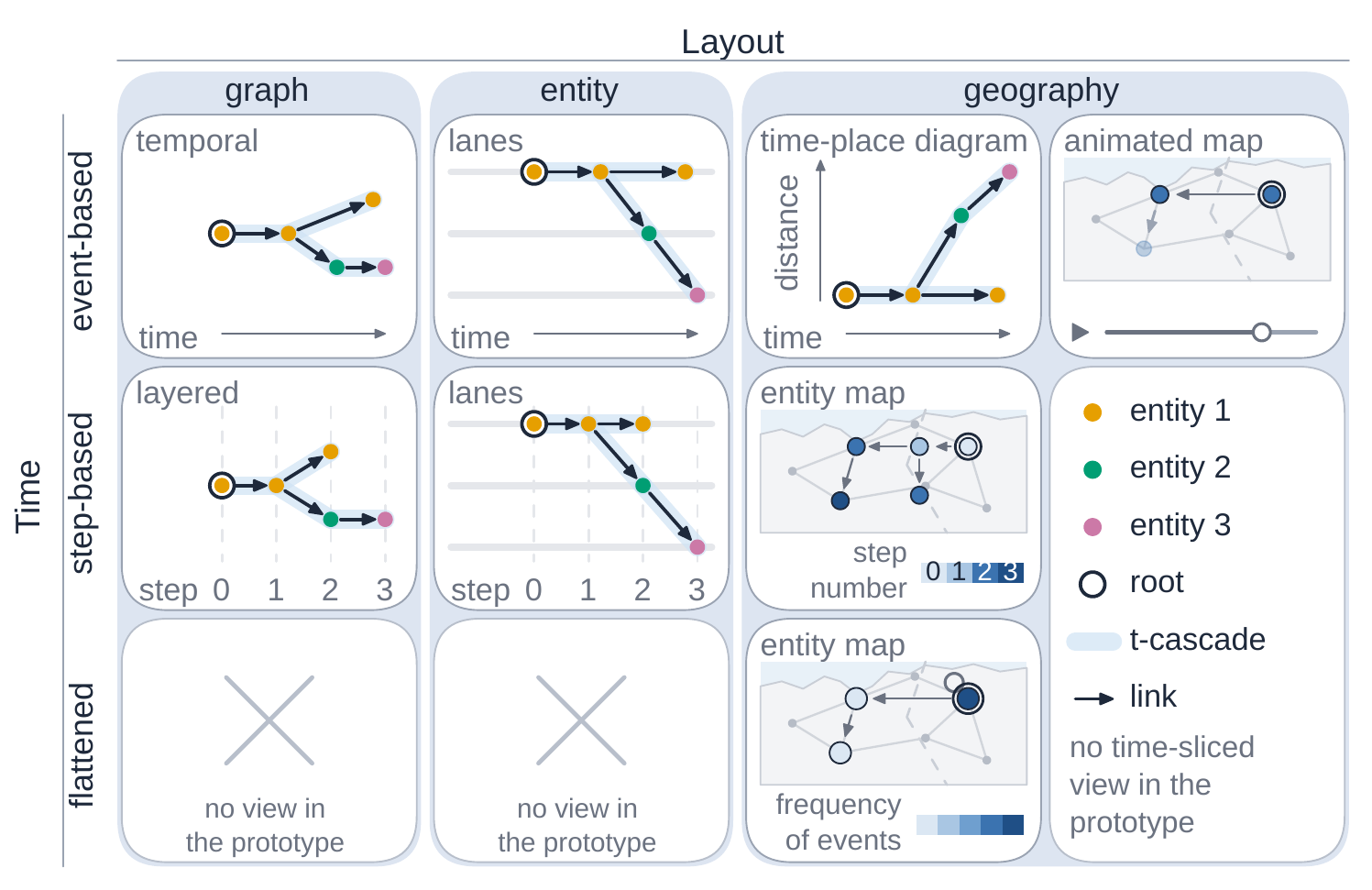}
  \caption{Design space and implemented cascade views by time representation and layout.}
  \label{fig:cascadeindividualviews}
\end{figure}

Selected t-cascades can also be inspected from different perspectives. The design space in~\cref{fig:cascadeindividualviews} combines representations of time~\cite{diffusion_survey} with layouts based on graph structure, entities or geographic location~\cite{filipov2023we}. The prototype implements views for several combinations of these dimensions.

\squeezeup
\subsection{Reasoning: Findings and Verification}
\label{sec:toolFindings}

The analyst records a finding as a claim linked to groups or individual t-cascades and supporting views. The record includes the detection settings, evidence, assessment status, rationale, edits and members reviewed.

Accepting a group means that it is a meaningful category under the recorded interpretation. It does not imply that every member was checked. Rejecting a group does not reject its members individually. Edits and assessments are recorded separately and do not modify the source data or detection output.

The records distinguish the scope of a claim from the extent of its review. Findings can describe structure, magnitude, frequency and associations. Causal interpretations require evidence beyond the event graph.

\begin{figure}[htb]
  \centering
  \includegraphics[width=.9\linewidth]{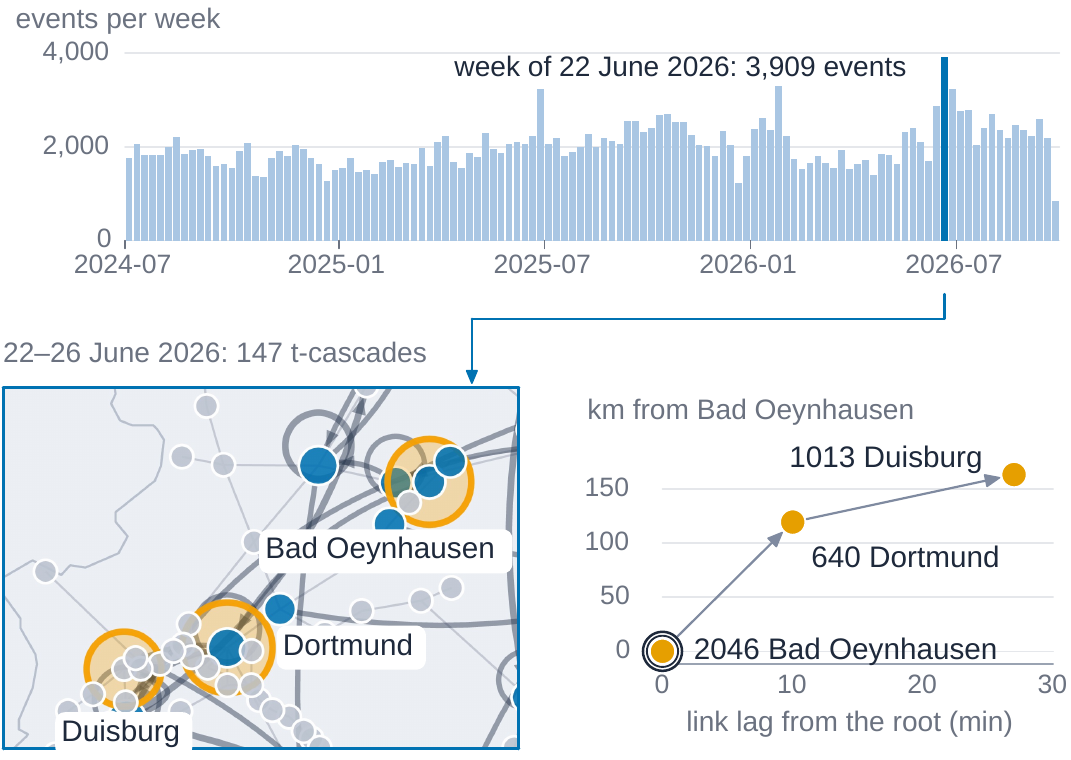}
  \caption{A t-cascade rooted in Bad Oeynhausen during a week with an exceptionally high number of delay events. Top: events per week. Bottom left: station map for 22--26 June 2026, with the t-cascade shown in orange. Bottom right: the t-cascade by link lag and distance from Bad Oeynhausen.}
  \label{fig:june2026}
\end{figure}

\begin{runningexample}
During the late-June 2026 peak~(\cref{fig:june2026}, top), the analyst notices Bad Oeynhausen, a small station among several large hubs~(\cref{fig:june2026}, lower left). A t-cascade rooted there links a 29-minute delay increase on train 2046 to delay events on trains 640 at Dortmund and 1013 at Duisburg~(\cref{fig:june2026}, lower right). According to local news~\cite{drehscheibe,wbahn}, track construction and a hazardous material leak in this area caused cancellations, rerouting, and delays during this period. These reports provide context for the finding and a possible cause of the delays. The analyst records the t-cascade with its detection settings, supporting views and reviewed events.
\end{runningexample}

\squeezeup
\section{Framework Application across Domains}
\label{sec:applications}

We applied the framework to five domains: rail delays (\cref{sec:framework}--\cref{sec:tool}), citations of a research topic (\cref{sec:uc_scagnostics}), software releases, trade-policy documents, and water discharge in the Danube basin. These applications test whether the same framework can represent and analyze different kinds of linked events. Among the detected t-cascades are cascades known in their domains, such as the 2013 Central European floods, the documents following the Section 232 aluminum proclamation of February 2025, and the release trains of npm projects such as Nuxt and Vitest. For each domain, an adapter converts the source data into events, entities and links, and a validator checks the resulting data. A separately submitted appendix describes the five use cases, their adapters, settings and findings. The supplementary material at \url{https://geoanalytics.net/cascades/} provides additional data, parameters and analysis scenarios.

\squeezeup
\subsection{Data Acquisition and Processing}
\label{sec:processing}

Each adapter produces a cascade package containing a manifest, events, entities, links and omitted candidates. The validator checks the schema, references, cycles and lags.

\noindent
\textbf{Rail} and \textbf{Bibliometrics.} The German rail data and adapter are described in \cref{sec:fw-data}--\cref{sec:toolFindings} and Appendix \ref{app:rail}. The citation data and processing are described in \cref{sec:uc_scagnostics} and Appendix \ref{sec:uc_scagnostics_app}.

\noindent
\textbf{Software} (Appendix \ref{sec:uc_npm}). A breadth-first crawl of the npm registry from 50 packages collected 2,544 packages. An event is a stable release. A link connects an upstream release to a downstream release that raises the minimum version of its dependency to that upstream release within 30 days.

\noindent
\textbf{Trade policy} (Appendix \ref{sec:uc_us_trade}). We collected presidential documents and notices of two agencies from the Federal Register API. We retained 599 documents whose title or text matches a trade pattern. A later document is linked to an earlier document from the same presidential term if it cites the earlier document by order number, proclamation number or page. A modifying verb within 220 characters identifies an amendment link. Documents are dated by publication day.

\noindent
\textbf{Water discharge in the Danube basin} (Appendix \ref{sec:uc_floods}). We took hourly discharge data from the LamaH-CE data set for 608 gauges in the Danube network upstream of Thebnerstrassl for the hydrological year 2012/13. An event is a discharge rise of at least 20\% over at least 12 hours. A link connects a rise to the first rise at the next downstream gauge whose peak follows within the estimated travel time of a flood wave, using speeds of 0.5 to 4~m/s and a margin of three hours.

\squeezeup
\subsection{Use Case: Cascades of Citations about Scagnostics}
\label{sec:uc_scagnostics}

We examine how ideas related to scagnostics~\cite{scagnostics2005} appear in subsequent publications and how the detected structures depend on which citation relations are followed. The data set contains 918 papers from 2004--2026 and 2,214 citation links. It comprises 23 analyst-selected seed papers and 895 papers collected by two-generation snowball sampling in Semantic Scholar. Papers are dated by year. For papers published in the same year, the citation provides the link direction rather than the publication time. A language-model reader classified 891 links from 478 citing papers, using the citing sentence or the title and abstract. It classified 51 links as \textit{develops}, 100 as \textit{applies}, and 740 as background. The remaining 1,323 links were not assessed and were retained as context links. 

The reader also checked 70 links against the full text of 12 papers. Analysts checked the classifications using their knowledge of the area and familiarity with many of the papers, including those extending the approaches. The classifications remain interpretations of citation relations and do not establish every path by which an idea was taken up.

We compare two detection runs: one follows only \textit{develops} links, and the other follows both \textit{develops} and \textit{applies} links. The lag window is unbounded. Externally fed roots are included, and we inspect t-cascades with at least three papers.

With \textit{develops} links only, the analysis yields seven t-cascades. The largest starts from \textit{Graph-theoretic scagnostics}~\cite{scagnostics2005} and contains 25 papers, including the root. Its members include works on visual quality metrics for scatterplots and other displays, such as Pixnostics~\cite{Pixgnostics2006}, Pargnostics~\cite{Pargnostics2010}, Magnostics~\cite{Magnostics2017} and Gragnostics~\cite{Gragnostics2019}. The second largest t-cascade starts from another paper by the same authors~\cite{HD_VA_2006} and contains 12 papers. The two t-cascades share seven papers.

\begin{figure}[tb]
  \centering
  \includegraphics[width=.9\linewidth]{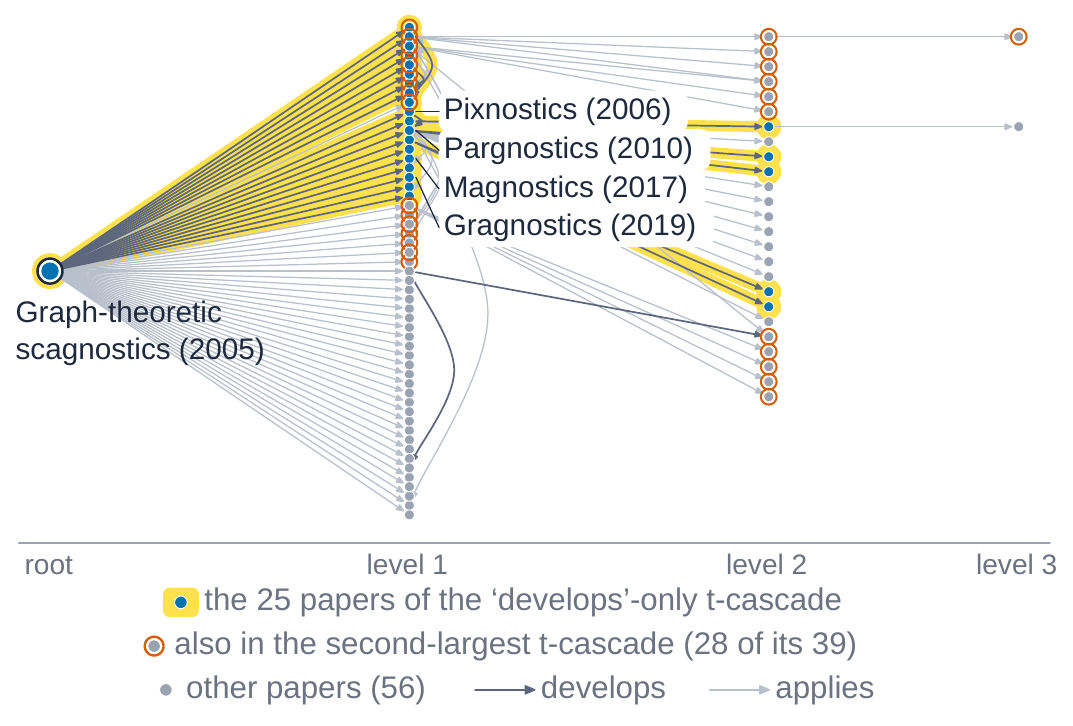}
  \caption{The largest t-cascade, rooted in
  \textit{Graph-theoretic scagnostics}~\cite{scagnostics2005}, when   \textit{develops} and \textit{applies} links are active. It contains   81 papers. Yellow marks the 25 papers reached using \textit{develops} links only and the links between them. Orange rings   mark the 28 papers also reached from the root of the second largest   t-cascade~\cite{HD_VA_2006}.}
  \label{fig:scagnostics}
\end{figure}

The seven-paper t-cascade rooted in the 2004 ``Rank-by-Feature'' conference paper illustrates a property of the data. Its direct successors include the 2005 journal version~\cite{RbF2005}, which has one successor~\cite{RbF2007}. The extension of a paper by its own authors is thus represented as a \textit{develops} relation. Another t-cascade, rooted in SepMe~\cite{SepMe2016}, contains five papers arranged in two branches.

When both \textit{develops} and \textit{applies} links are active, the analysis again yields seven t-cascades with at least three papers. Five roots remain the same. SepMe~\cite{SepMe2016} and ClustMe~\cite{ClustMe2019} have incoming \textit{applies} links and are no longer roots. Two other papers become roots of t-cascades of at least three papers~\cite{CluSepTaxonomy2012,Tatu_HD2009}.

The t-cascade rooted in \textit{Graph-theoretic scagnostics} grows from 25 to 81 papers and spans 2005--2026. It contains all 25 papers of the \textit{develops}-only t-cascade~(\cref{fig:scagnostics}). The second largest t-cascade grows from 12 to 39 papers, 28 of which are shared with the largest. The remaining five t-cascades contain three groups of eight papers, one of five and one of four.

The comparison shows how the detected structures depend on the relations selected as evidence of uptake. Adding \textit{applies} links leaves most roots unchanged but more than triples the sizes of the two largest t-cascades. Inspection also reveals overlaps between t-cascades and properties of the data, such as the conference and journal versions of the same work.
\squeezeup
\section{Discussion}
\label{sec:discussion}

\textbf{Relation to the base survey.}
The framework builds on the survey of information diffusion visualization~\cite{diffusion_survey}, but differs from it in three ways. Links represent documented relations rather than realized or simulated transmissions. Roots are derived from the selected links and parameters rather than given. Cascades are proposals for assessment rather than assumed diffusion processes. We use event-based time and support step-based and flattened views. We address transferability, a gap identified in the survey, through one pipeline applied to five domains.

\textbf{Evaluation.}
By analogy with Kerracher and Kennedy's methodology for constructing and evaluating typologies~\cite{kerracher2017constructing}, we assessed the aspects for descriptive power, syncretism and real-world basis (Appendix~\ref{app:aspects}). Five of the six aspects were used in all five domains, content and impact in two, and they cover the descriptors of the work they draw on, some in part. The applications show that events, directed links with a stated basis, lag windows and roots can serve as common ground for different notions of cascade: the same detection, descriptors and review apply across domains.

The prototype shows that the framework can be implemented and applied, but not that it yields better designs or results, nor that the framework is complete. It was built to check the framework, not for end users, so user evaluation is out of scope.

\textbf{Limitations.}
Results depend on the events and links supplied by the adapter. The framework validates identifiers, times and references but cannot verify their meaning. A t-cascade describes reachability, not necessarily propagation. The evidence-level model for inferred links~\cite{desmarais2015} is not yet used by any adapter.

A size cap may truncate t-cascades and leave their descriptors incomplete; however, this did not happen in our analyses. The descriptors and structural similarity measure, which captures local structure, have not been tested for robustness. A language model classified the citation links, and analysts checked the classifications using their knowledge of the area. We did not measure agreement between them. Coarse time precision limits statements about order and tempo in the policy and bibliometric data.

\squeezeup
\section{Conclusion and Future Work}
\label{sec:conclusion}

We asked what common ground can be laid under different notions of cascade and how to separate it from what is domain-specific. Our answer is a visual analytics framework for linked event data that divides the work three ways: domain adapters decide what counts as an event and a link; the framework detects tentative cascades as structures reachable from roots under selected link kinds and lag windows; the analyst decides whether a proposal is a cascade in the domain's sense, rather than assuming causal links.

To support analysis of large collections, we use descriptors, motif-based summaries, and structural similarity. A reasoning layer records findings with their settings, evidence and review coverage. We implemented the framework in a web-based prototype and applied it to five domains.

Future work includes studies with analysts and extensions for uncertainty, time-sliced views, and workflow guidance.

\section*{Acknowledgments}
Generative AI (Claude Sonnet 5.5) was used for data preparation, as a coding assistant and for improving the text. This work was done within the Lamarr Institute for Machine Learning and Artificial Intelligence and was partially supported by the German Research Foundation [DFG 527250730] --  project ``SANE'' and by BMFTR Project RiskPrincipe [01ZZ2323J] and WarmWorld.

%\subsection{Conclusions}

%-------------------------------------------------------------------------
% bibtex
\newpage
\bibliographystyle{eg-alpha-doi} 
\bibliography{ref_v1}       

\newpage
\renewcommand{\thesection}{\Alph{section}}
\renewcommand{\thesubsection}{\thesection.\arabic{subsection}}
\counterwithin{figure}{section}
\counterwithin{table}{section}

\begin{appendices}
\section{APPENDIX}

This appendix presents the five use cases summarized in Section~6, one for each domain: delay cascades in German rail traffic (\ref{app:rail}), citations of work on scagnostics (\ref{sec:uc_scagnostics_app}), software release propagation in npm (\ref{sec:uc_npm}), federal documents on tariffs and trade (\ref{sec:uc_us_trade}), and river flood waves in the Danube basin (\ref{sec:uc_floods}). Each use case describes the data and the adapter that turns them into events, entities and links, the link kinds and lag windows chosen for detection, the views used to explore the resulting t-cascades, and the groups and findings that the analyst records. They follow the workflow of Section~5 through the data, exploration and reasoning layers, and name the views of the prototype as they appear in the tool (e.g., Detect, Explore, Groups, Findings).
\Cref{app:aspects} concludes by assessing the six descriptor aspects across all five use cases.

The use cases differ in what they stress. The rail data show how groups are formed and compared, by time period and by structural similarity. The citation data show how the detected structures depend on which relations are treated as uptake. The npm data show how the choice of anchor entities changes what the views can show. The trade documents show how t-cascades defined by their roots can overlap so strongly that they are better read as views of one body of linked documents. The Danube data show how the structure of the entity network, here a river tree, decides the level of analysis: episodes of converging t-cascades instead of single t-cascades. In all domains the links state a documented or rule-derived relation and do not establish causes, and the t-cascades are tentative until the analyst accepts a group as a candidate category. Full step-by-step sessions, data and parameters are available in the web supplement (\url{https://geoanalytics.net/cascades/}).

% Cross-references to adapt: Sections 3.2, 4.3, 5.4 and Figs. 7 and 10 of the main text.

\subsection{Use Case: Delay Cascades in German Rail Traffic}
\label{app:rail}

The German rail data (package \texttt{rail-de-0.3}, \cref{sec:fw-data}) are the running example of the main text. This use case adds two analyses of the full set of t-cascades: a comparison of two periods with extreme weather, extended by a comparison of the impact of the events in three selected weeks, and a grouping of all t-cascades by structure. Both use the same detection run on 238,061 delay events and 57,004 links: lag windows of 30 minutes for \texttt{adjacency} and 20 minutes for \texttt{hand\_off} links (\texttt{explains} links stay as context), externally fed events as roots, no size cap, and a display filter of at least 3 events. The run yields 4,474 t-cascades, which contain 5.4\% of all delay events (95.0 roots per 1,000 events).

\paragraph*{Cascades in extreme weather.}

\begin{figure*}[t]
  \centering
  \includegraphics[width=\textwidth]{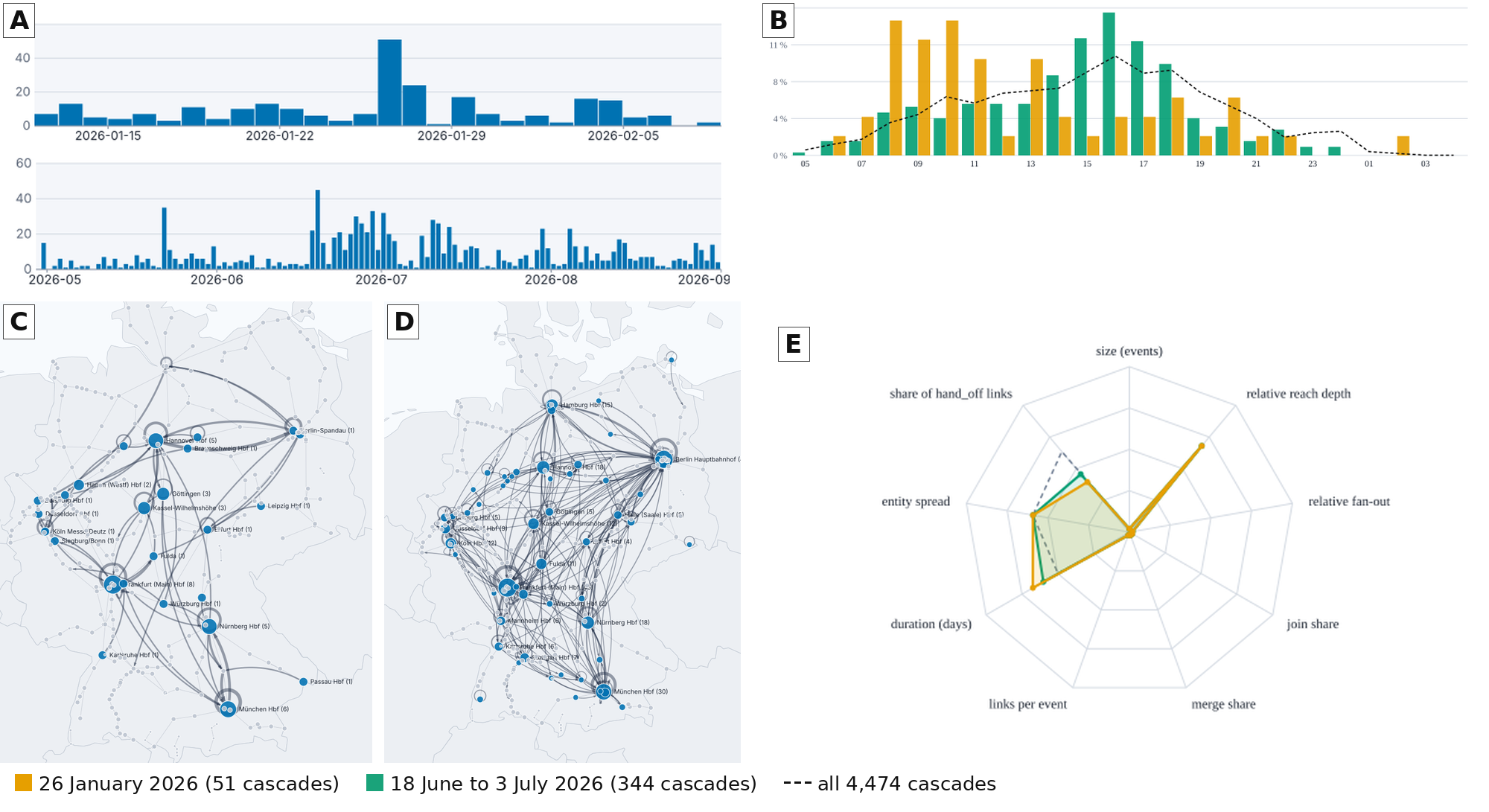}
  \caption{Two groups of t-cascades from periods of extreme weather. A: t-cascade starts per day, 10 January to 6 February 2026 (top, peak of 51 on 26 January) and May to September 2026 (bottom, high values almost daily from 18 June to 3 July). B: share of the t-cascade roots per hour of the day for the two groups and the whole run (dashed). C, D: entity maps of the 51 t-cascades of 26 January and the 344 t-cascades of 18 June to 3 July, numbers: t-cascade starts at the station. E: median percentile radar profile of the two groups relative to the whole run (dashed). In B and E, orange is the group of 26 January 2026 and green the group of 18 June to 3 July 2026.}
  \label{fig:A-weather}
\end{figure*}

\begin{figure*}[t]
  \centering
  \includegraphics[width=\textwidth]{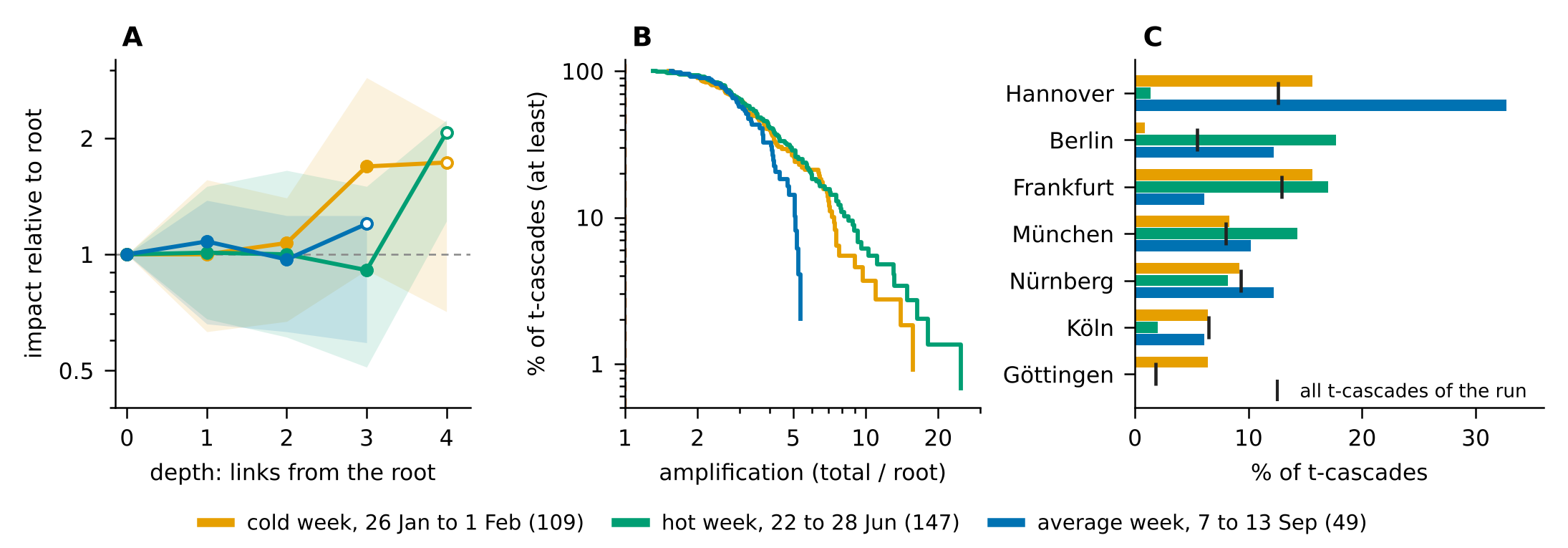}
  \caption{Impact in three selected weeks. A: for every depth, the median over the t-cascades of the mean impact of the events at that depth relative to the impact of the root, with the quartiles as bands; hollow markers: depths reached by fewer than 20 t-cascades. B: share of the t-cascades whose amplification (total impact over the impact of the root) is at least the value on the horizontal axis, both axes logarithmic. C: stations of the first follow-on events as the share of the t-cascades of each week; black ticks: all t-cascades of the run. Orange: cold week (109 t-cascades), green: hot week (147), blue: average week (49).}
  \label{fig:A-impact}
\end{figure*}

Working through the initial data layer (\cref{sec:framework}): in Data (Activity), the weekly delay counts are regular, mostly 1,500 to 2,500 events, with a few busier weeks: early July 2025, the end of January 2026 and the end of June 2026, the highest of all with almost 4,000 events. Counting t-cascade starts in Explore, with the Time filter set to 2026, shows the same two stretches. The analyst knows from the news that both had extreme weather: freezing conditions across Germany at the end of January and a heat wave in June and July. The data contain no weather variable, so this link is a hypothesis, which the analyst records as a hypothesis with medium confidence.

Moving to the exploration layer (\cref{sec:approach-large}): one day stands out in January. On 26 January 2026, 51 t-cascades started, and no other day of the period shown reaches 25 (\cref{fig:A-weather}A, top). With the Time filter set to that day, the entity map shows that they start at hubs, led by Frankfurt (8 starts), M\"unchen (6), Hannover (5) and N\"urnberg (5) (\cref{fig:A-weather}C). Clicking \emph{Make group of the view} saves the 51 t-cascades as a rule-based selection (\cref{sec:fw-groups}), accepted on its definition. In summer, daily starts rise in June and stay high almost every day from 18 June to 3 July (\cref{fig:A-weather}A, bottom): 344 t-cascades in 16 days, about 21 a day. They connect many more stations (\cref{fig:A-weather}D) and become the second group. The two groups look alike in the Motif atlas: short chains of three or four events make up 60\% of the summer group, against 62\% in the whole run.

Moving to group comparison (\cref{sec:toolGroup}), the analyst compares the two groups with the whole run in Groups (\cref{fig:A-weather}E). The radar chart places the median t-cascade of each group among all 4,474; the two shapes lie close together. The summer group stays within effects of $-0.19$ to $+0.28$ on all 14 descriptors. The January group departs somewhat more, with lower source concentration ($-0.66$), larger spatial reach ($+0.50$) and faster spread ($+0.45$), but it has only 51 t-cascades, so its medians move easily. Delay lengths are alike: the root event has a median delay of 26 minutes in January and 28 minutes in summer (27 in the run), and the delay summed over a t-cascade is 117 and 112 minutes (97 in the run). The mechanisms differ a little: 55.4\% of the events are transit delays in January, against 47.9\% in summer and 47.2\% in the run.

The differences lie in places and times. Berlin Hauptbahnhof starts 42 t-cascades in summer (12.2\%) and none on the January day; Hamburg shows the same pattern with 15 starts against none; Frankfurt, M\"unchen, Hannover and N\"urnberg appear in both groups. Berlin Hauptbahnhof is also the first follow-on station in 13.7\% of the summer t-cascades, 2.5 times its share in the run, and in 2.0\% of the January ones. The hour of the root events separates the groups clearly (\cref{fig:A-weather}B): in January the roots peak early, between 08:00 and 10:00, in summer in the middle of the day, from 13:00 to 18:00 with a maximum at 16:00. Within the summer group, one root station is out of place: Bad Oeynhausen, a small station that started only one t-cascade in the whole period, on 26 June 2026 (\cref{fig:june2026}).

Moving to the impact of the events, the analyst adds a second comparison, of three selected weeks, to see how the delay behaves along the t-cascades. The cold week (26 January to 1 February, 109 t-cascades) and the hot week (22 to 28 June, 147) lie inside the two stretches above, and an average week (7 to 13 September, 49) serves as a control; each is saved as a group with the Time filter. The impact of an event is the growth of the delay in minutes. The impact profile takes, for every depth (the number of links from the root), the mean impact of the events at that depth divided by the impact of the root, and shows the median over the t-cascades that reach the depth: 1 means that the events carry as much delay growth as the root (\cref{fig:A-impact}A). In all three weeks the median stays close to 1 for the first two levels (1.00 and 1.07 in the cold week, 1.01 and 1.00 in the hot week, 1.08 and 0.97 in the average week). It rises at depth 3 and 4 in the cold week (1.69 and 1.73) and at depth 4 in the hot week (2.07), but these depths are reached by only 22, 6 and 5 t-cascades, so the rise rests on too few t-cascades to be a finding. The amplification of a t-cascade is its total impact, root included, divided by the impact of its root (\cref{fig:A-impact}B). Its median is about 3.4 in the cold week, 3.6 in the hot week and 3.3 in the average week, which is close to the three events of a typical t-cascade: the typical event carries about as much delay growth as the root. The amplification therefore follows the size of the t-cascade. The hot week has the largest t-cascades (up to 11 events) and reaches amplifications of about 25, the cold week about 16, and the average week, with at most five events, 5.4.

The weeks differ less in how the delay grows than in what kind of delay it is and where it continues. The median delay of a transit event is 24 to 25 minutes in all three weeks, but unexplained dwell delays last 38 and 39 minutes in the cold and the hot week, against 29 in the average week and in the run, and the origin delays of the hot week are the longest (37 minutes, against 24 to 28). The stations of the first follow-on events differ by week (\cref{fig:A-impact}C): Hannover Hbf is the first follow-on station of 32.7\% of the t-cascades of the average week and of 1.4\% in the hot week, Berlin Hauptbahnhof of 17.7\% in the hot week (3.2 times its share in the run) and of 0.9\% in the cold week, which agrees with the first comparison, and G\"ottingen of 6.4\% in the cold week and in none of the others.

Moving to the reasoning layer (\cref{sec:toolFindings}), the analyst records five findings: the peaks of t-cascade numbers at the end of January and in June and July; the 51 t-cascades of 26 January; the high daily numbers from 18 June to 3 July; the comparison of the two groups; and the unusual origin at Bad Oeynhausen. The comparison finding states that the groups have similar structure, delays and mechanisms, and that they differ in the appearance of Berlin Hauptbahnhof as an origin in summer, possibly due to construction works reported in public sources, and in the time of day, early morning in winter and midday in summer. Freezing weather, the heat wave and the construction works come from outside the data and stay hypotheses.

To summarize, the weather use case shows that a group can be a time period: filtering the view to a day or a stretch of days and saving it gives a named set that every later view can compare. The two groups were alike in structure, delay lengths and mechanisms, and differed in origin stations and in the time of day; a single radar chart would have hidden both differences. The comparison of three selected weeks adds that the typical event carries about as much delay growth as the root, so that the amplification of a t-cascade mainly follows its size, and that the weeks differ in the kind of delay and in the stations where it continues. The t-cascades are related delay events, not causes. 

\paragraph*{Grouping all t-cascades by structure.}
The second analysis covers the whole set. Following \cref{sec:fw-groups}, the analyst clusters the 4,474 t-cascades by their motif profiles (average linkage, IDF-weighted cosine similarity) and cuts the dendrogram at 12 families (\cref{fig:rail_similarity_clusters}A). The sizes are very uneven: Family~1 holds 2,368 t-cascades (52.9\%) and Family~2 another 996 (22.3\%); Families~3 to 5 hold 552, 146 and 126, and the seven smallest families together only 286. The analyst takes Families 1 to 5 up one by one and accepts each only after checking its descriptors, its most frequent routes and root stations, and a random sample of members.

\begin{figure*}[t]
  \centering
  \includegraphics[width=\textwidth]{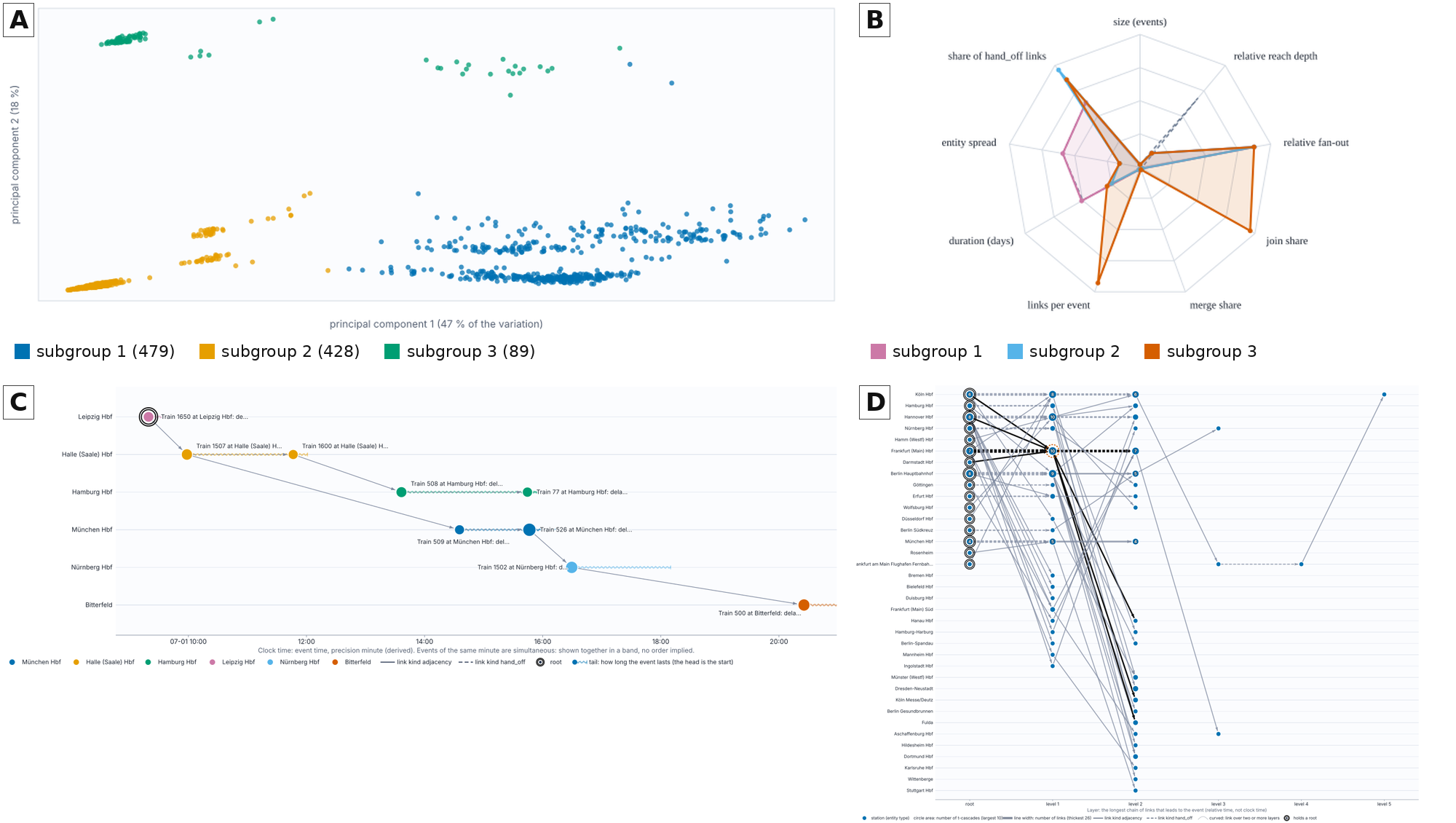}
  \caption{Splitting and checking families. A: PCA projection of the 996 t-cascades of Family~2, colored by the three k-means clusters of the descriptors (blue 479, orange 428, green 89). B: median percentile radar profile of the three subgroups relative to the whole run (dashed): spreading forks (pink), local forks with mostly \texttt{hand\_off} links (light blue) and forks with a merge, high in join share and links per event (vermillion). C: the largest t-cascade of Family~5 (nine events), started by train 1650 at Leipzig Hbf, on station lanes against clock time. D: the 46 remaining t-cascades with a fan in layers; Frankfurt (Main) Hbf is highlighted in black.}
  \label{fig:A-structure}
\end{figure*}

Family~1 is the simplest: all its 2,368 members are chains of three events, most of them with \texttt{adjacency} links (75\%). It is accepted as it is. Family~2 holds 996 t-cascades with a fork at the root, and shape alone does not tell them apart. Clustering them by descriptors (k-means with three clusters, shown on a PCA projection) gives three separate clouds (\cref{fig:A-structure}A). The analyst splits the family into three subgroups, and the radar chart and descriptor table (\cref{fig:A-structure}B) show their characters: forks that spread (479; half \texttt{adjacency}, half \texttt{hand\_off}, median reach 152 km), forks that stay in place (428; 92\% \texttt{hand\_off} links, the shortest duration, reach of about 1 km at most) and forks with a merge (89; join and merge share 0.33 where the run has 0.00). Family~3 (552) is mostly chains from an externally fed root. Selecting by motif splits it into 493 chains, longer than those of Family~1 (median 4 events against 3, reach 183 km against 152 km), and 59 more complex t-cascades. Family~4 (146) consists of small forks that merge again. In Family~5 (126) the fork starts not at the root but at a later event. Its largest member, opened in Cascades in time, starts on 1 July 2026 with train 1650 at Leipzig Hbf (a delay increase of 18 minutes after a late connection), runs to Halle (Saale), forks to Hamburg on one branch and to M\"unchen and N\"urnberg on the other, and reaches Bitterfeld about eleven hours after the root, with nine events in all (\cref{fig:A-structure}C).

With Families 1 to 5 accepted, 4,188 t-cascades are covered and 286 remain. Instead of adopting seven tiny families, the analyst hides the accepted t-cascades and groups the rest by motif type: 123 fan t-cascades (containing a fan; 74\% \texttt{hand\_off} links; median reach 235 km), 117 t-cascades of type merge, and 46 other t-cascades with a fan (40 a chain followed by a fan, 5 a fan alone, 1 with a fork). The last group in layers (\cref{fig:A-structure}D) shows that these 46 t-cascades start at 16 stations and reach more than 30; Frankfurt (Main) Hbf is involved in 10 of them and is the root of 7. Table~\ref{tab:A-rail-groups} summarizes the result: 12 accepted groups, 11 of them without overlap, so that every t-cascade of the run belongs to exactly one group.

\begin{table*}[t]
  \centering
  \small
  \caption{The 12 accepted groups of the German rail run (4,474 t-cascades). Shares refer to all t-cascades; the three subgroups together make up Family~2, so the 11 groups without overlap sum to 100\%. Duration is the median in days; \texttt{hand\_off} is the share of links of that kind.}
  \label{tab:A-rail-groups}
  \begin{tabular}{llrrlrrl}
    \hline
    Group & Shape & t-cascades & Share & Events (median) & \texttt{hand\_off} & Duration & Most roots at \\
    \hline
    Family 1 & chain of 3 & 2,368 & 52.9\% & 3 & 25\% & 0.11 & Hannover (199) \\
    Family 2 & fork at the root & 996 & 22.3\% & 3 to 6 (3) & 67\% & 0.08 & Hannover (187) \\
    \quad Subgroup 1 & forks that spread & 479 & 10.7\% & 3 to 6 (3) & 49\% & 0.10 & Hannover (91) \\
    \quad Subgroup 2 & forks that stay in place & 428 & 9.6\% & 3 to 5 (3) & 92\% & 0.06 & Hannover (90) \\
    \quad Subgroup 3 & forks with a merge & 89 & 2.0\% & 3 to 5 (3) & 62\% & 0.07 & Frankfurt (29) \\
    Chains of Family 3 & longer chains & 493 & 11.0\% & 4 to 8 (4) & 22\% & 0.17 & M\"unchen (46) \\
    More complex of Family 3 & chain, fork, fan & 59 & 1.3\% & 5 to 11 (6) & 47\% & 0.17 & Hannover (9) \\
    Family 4 & fork and merge & 146 & 3.3\% & 3 to 4 (3) & 57\% & 0.06 & Hannover (24) \\
    Family 5 & fork after the root & 126 & 2.8\% & 4 to 9 (4) & 43\% & 0.17 & N\"urnberg (11) \\
    Fan & fan & 123 & 2.7\% & 4 to 5 (4) & 74\% & 0.08 & N\"urnberg (22) \\
    Type merge & merge & 117 & 2.6\% & 4 to 9 (5) & 48\% & 0.11 & M\"unchen (21) \\
    With fan & chain and fan & 46 & 1.0\% & 5 to 8 (5) & 62\% & 0.11 & Berlin Hbf (8) \\
    \hline
  \end{tabular}
\end{table*}

Read group by group, the table shows four things. Most t-cascades are simple: chains hold 64\% (Family~1 and the chains of Family~3, 2,861 of 4,474), and chains with simple forks together 82\%. Shape and link kind go together: chains are mostly \texttt{adjacency} (75 to 78\%), whereas the local forks of Subgroup~2 and the fan t-cascades are mostly \texttt{hand\_off} (92\% and 74\%). Reach differs by group: the median is 152 km for the three-event chains, 183 km for the longer chains, 214 km for Family~5 and 235 km for fan t-cascades, while Subgroup~2 stays at one station. And the groups share the hubs: Hannover, Frankfurt, N\"urnberg and M\"unchen head the root lists of nearly every group, and what changes from group to group is the order and the share.

To summarize, the structure use case shows how the analyst gets from a collection of 4,474 t-cascades to a small set of named groups. The shapes propose the groups: cutting the dendrogram gave five usable groups at once and showed that the other seven families were too small to matter alone. Descriptors split a family where its shape is not enough, here the 996 forks into three kinds that the fork shape hides. Grouping the remainder by motif type completes the partition, so that every later view can compare group against group. The groups are accepted by their definition, coherence and domain fit, with a sample review of members as support; they are candidate categories under this interpretation, not verified classes. The full step-by-step sessions of both analyses are available in the web supplement.

%\clearpage
\subsection{Use Case: Cascades of Citations about Scagnostics}
\label{sec:uc_scagnostics_app}

This use case expands on the bibliometrics study in~\cref{sec:uc_scagnostics} with the full set of views comparing how ideas around scagnostics~\cite{scagnostics2005} spread when only \textit{develops} links are active versus when both \textit{develops} and \textit{applies} links are active.
The dataset (package \textit{scagnostics-0.3}, \textit{bibliometric\_scagnostics\_adapter 0.3}) contains 918 papers published between 2004 and 2026 (23 analyst-selected seed papers plus 895 papers gathered by two-generation snowball sampling in Semantic Scholar) and 2,214 citation links.
Because papers are dated by publication year, papers from the same year are simultaneous, and the citation itself supplies the link direction (marked by a short tick across the arrow in the views).
A language-model reader classified 891 citation links from 478 citing papers using the citing sentence or the title and abstract: 51 links as \textit{develops}, 100 as \textit{applies}, and 740 as background; the remaining 1,323 unassessed citations remain context links.
To anchor papers in an interpretable entity space, the adapter groups papers into derived topic clusters (such as \textit{pattern $\cdot$ scagnostics $\cdot$ dimensionality}, \textit{visualizing $\cdot$ large $\cdot$ scatter}, \textit{projections $\cdot$ projection $\cdot$ dimensionality}, and \textit{parallel $\cdot$ coordinates $\cdot$ axes}).

Working through the initial \datalayer{} (\cref{sec:framework}): we run detection twice without a lag window, with externally fed roots included, no size cap, and the display filter at $\ge 3$ papers.
The first run sets only \textit{develops} links as active (\textit{applies} off); the second sets both \textit{develops} and \textit{applies} as active.

\begin{figure}[!b]
  \centering
  \includegraphics[width=\linewidth, trim=0 82 0 0, clip]{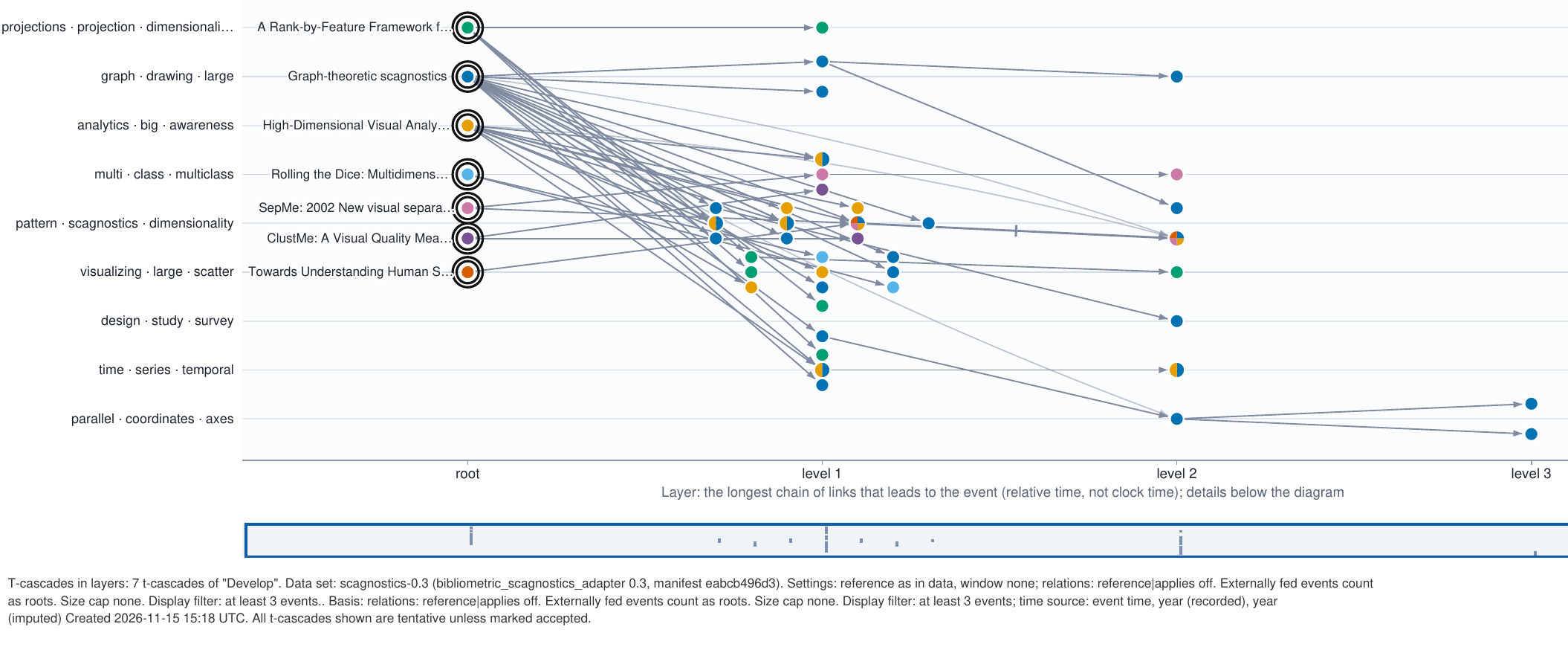}
  \caption{All seven t-cascades detected when only \textit{develops} links are active, shown in \textit{Explore}'s \textit{Layers view} with derived topic clusters as horizontal lanes. Each color marks one t-cascade, and pie-sliced glyphs mark papers shared by multiple t-cascades (for example, seven papers shared between \textit{Graph-theoretic scagnostics} and \textit{High-Dimensional Visual Analytics}).}
  \label{fig:scag_dev_7}
\end{figure}

\begin{figure}[!t]
  \centering
  \includegraphics[width=\linewidth]{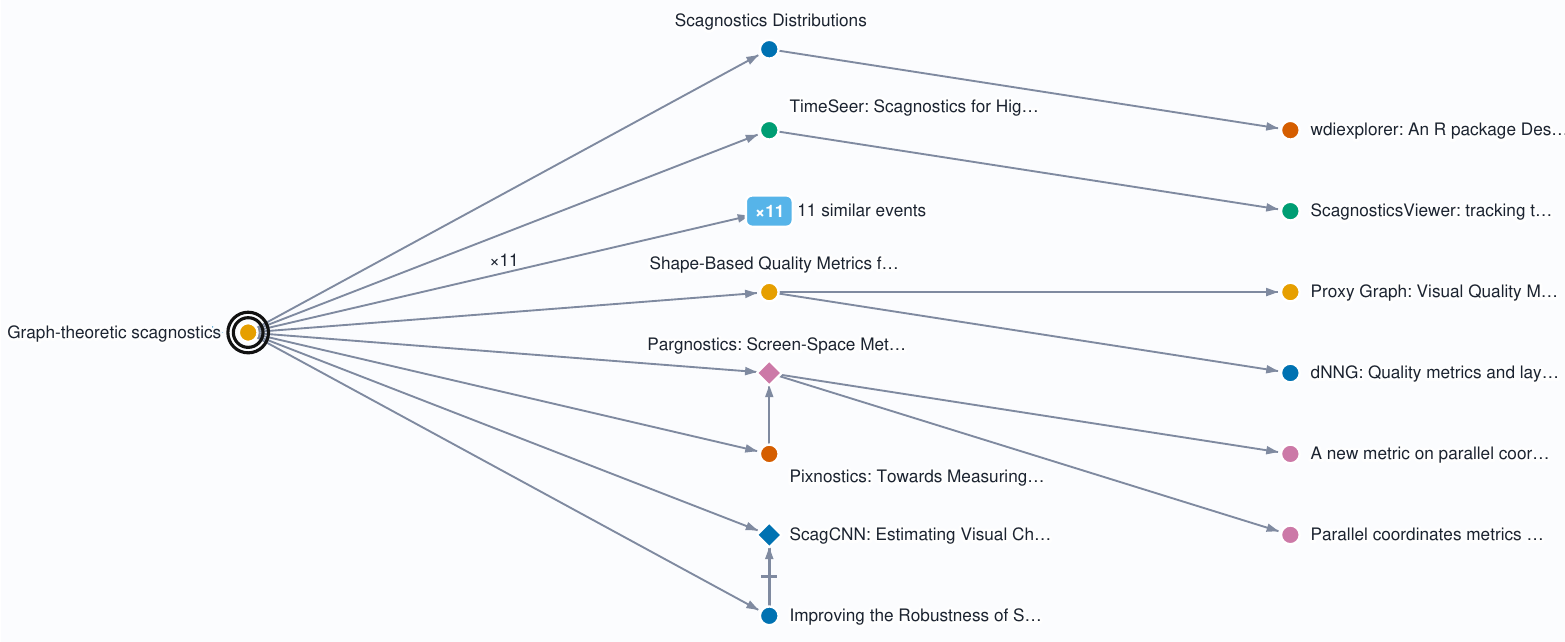}
  \caption{The largest \textit{develops}-only t-cascade, rooted in \textit{Graph-theoretic scagnostics}~\cite{scagnostics2005} (25 papers, level layout with 11 similar leaf papers stacked for readability). Diamonds mark merges where a paper develops two upstream works (e.g., \textit{Pargnostics} developing both \textit{Graph-theoretic scagnostics} and \textit{Pixnostics}, and \textit{ScagCNN} building on same-year robustness work).}
  \label{fig:scag_dev_largest}
\end{figure}

Moving forward to the \cascadelayer{} (\cref{sec:approach-large}):
with \textit{develops} links only, detection yields seven t-cascades (\cref{fig:scag_dev_7}), reaching up to level~3 across nine topic lanes.
The largest t-cascade starts from \textit{Graph-theoretic scagnostics}~\cite{scagnostics2005} and contains 25 papers (\cref{fig:scag_dev_largest}).
Inspecting this single t-cascade in the level layout (with 11 similar direct-follower leaves stacked together) shows how the scagnostics concept was extended across visualization domains:
\textit{Scagnostics Distributions} leads to \textit{wdiexplorer}, \textit{TimeSeer} leads to \textit{ScagnosticsViewer}, \textit{Shape-Based Quality Metrics} leads to \textit{Proxy Graph} and \textit{dNNG}, and \textit{Pixnostics}~\cite{Pixgnostics2006} merges with \textit{Graph-theoretic scagnostics} into \textit{Pargnostics}~\cite{Pargnostics2010} (marked as a diamond), which in turn spawns two parallel-coordinates metric papers at level~2.
A second merge occurs at \textit{ScagCNN}, which builds on both \textit{Graph-theoretic scagnostics} and a same-year paper on improving scagnostics robustness (indicated by the cross-tick on the vertical link).
The second largest t-cascade starts from \textit{High-Dimensional Visual Analytics}~\cite{HD_VA_2006} (12 papers) and shares seven papers with the largest t-cascade, visible as blue-and-yellow pie glyphs in \cref{fig:scag_dev_7}.
The third t-cascade (7 papers), rooted in the 2004 ``Rank-by-Feature'' conference paper, includes its 2005 journal version~\cite{RbF2005} and a 2007 successor~\cite{RbF2007}, showing that an author's own journal extension appears as a \textit{develops} link.
The remaining four t-cascades are rooted in \textit{SepMe}~\cite{SepMe2016} (5 papers in two branches), \textit{Rolling the Dice}~\cite{RollDice2008}, \textit{ClustMe}~\cite{ClustMe2019}, and \textit{Towards Understanding Human Similarity Perception}~\cite{HumanSimPerc2016}.

\begin{figure}[!b]
  \centering
  \includegraphics[width=.9\linewidth, trim=0 48 0 0, clip]{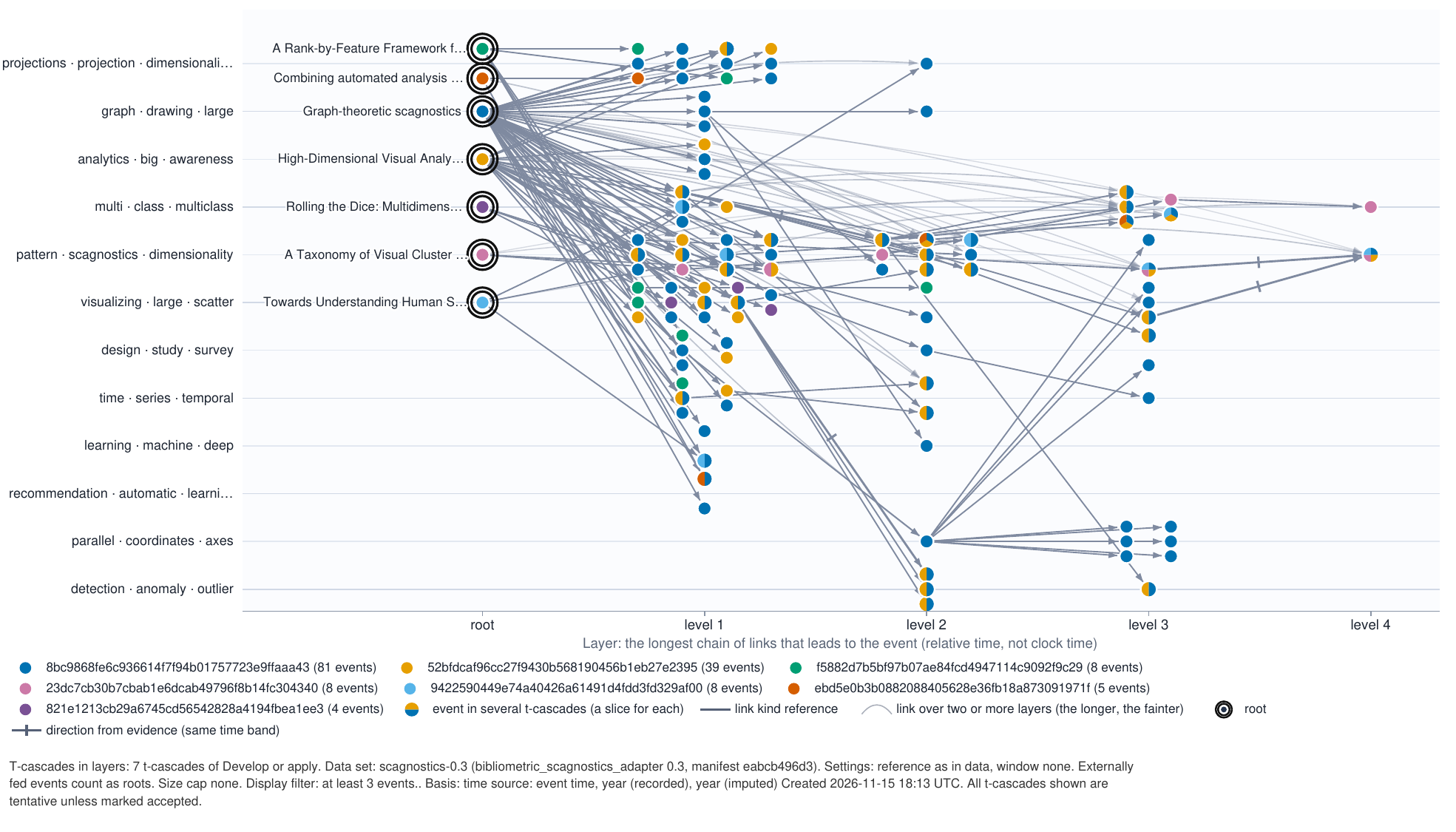}
  \caption{All seven t-cascades detected when both \textit{develops} and \textit{applies} links are active, shown in \textit{Layers view}. Five roots remain unchanged, \textit{SepMe} and \textit{ClustMe} are absorbed into upstream cascades via incoming \textit{applies} links, and two new roots appear (\textit{A Taxonomy of Visual Cluster Separation Factors}~\cite{CluSepTaxonomy2012} and \textit{Combining Automated Analysis and Visualization Techniques}~\cite{Tatu_HD2009}). Depth grows to level~4 and topic coverage expands to machine learning, recommendation, and anomaly detection.}
  \label{fig:scag_apply_7}
\end{figure}

\begin{figure}[!t]
  \centering
  \includegraphics[width=.9\linewidth, trim=0 44 0 0, clip]{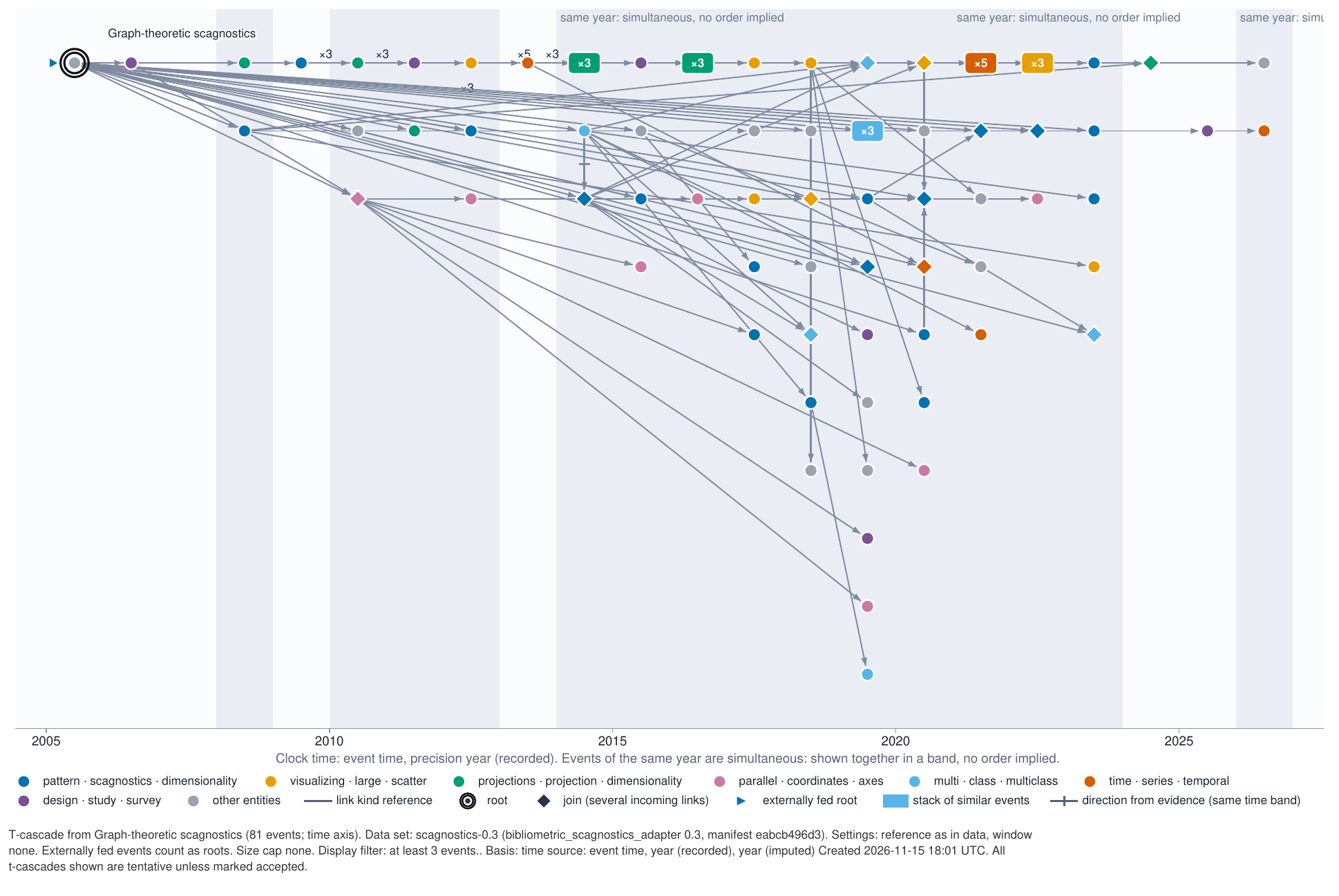}
  \caption{The largest t-cascade when both \textit{develops} and \textit{applies} links are active, rooted in \textit{Graph-theoretic scagnostics}~\cite{scagnostics2005} (81 papers, 2005--2026), plotted over \textit{clock time} (publication year). Shaded vertical bands mark simultaneous same-year publications; diamonds mark papers with multiple incoming links; stacked boxes (\texttt{x3}, \texttt{x5}) collapse structurally equivalent leaves; and node color encodes topic cluster.}
  \label{fig:scag_apply_time}
\end{figure}

When both \textit{develops} and \textit{applies} links are active, detection again yields seven t-cascades of at least three papers (\cref{fig:scag_apply_7}), but their composition changes markedly.
Five roots stay the same, whereas \textit{SepMe}~\cite{SepMe2016} and \textit{ClustMe}~\cite{ClustMe2019} now receive incoming \textit{applies} links and cease to be roots; in their place, \textit{A Taxonomy of Visual Cluster Separation Factors}~\cite{CluSepTaxonomy2012} (8 papers) and \textit{Combining Automated Analysis and Visualization Techniques}~\cite{Tatu_HD2009} (5 papers) become roots.
The \textit{Graph-theoretic scagnostics} t-cascade more than triples from 25 to 81 papers, and the \textit{High-Dimensional Visual Analytics} t-cascade grows from 12 to 39 papers, with 28 papers now shared between the two (multi-colored pie glyphs in \cref{fig:scag_apply_7}).
The remaining five t-cascades consist of three 8-paper cascades, one 5-paper cascade, and one 4-paper cascade.
Depth increases from level~3 to level~4, and three additional topic lanes appear (\textit{learning $\cdot$ machine $\cdot$ deep}, \textit{recommendation $\cdot$ automatic $\cdot$ learning}, and \textit{detection $\cdot$ anomaly $\cdot$ outlier}).

Plotting the 81-paper \textit{Graph-theoretic scagnostics} t-cascade over publication year (\cref{fig:scag_apply_time}) shows how uptake unfolds across two decades (2005--2026).
Early followers from 2006--2012 establish core visual quality metrics across scatterplots, projections, and parallel coordinates, while the densest wave of adoption and multi-parent merges (diamonds) occurs between 2014 and 2023 across multiple topic clusters, continuing into 2026.

Moving to the \reasoninglayer{} (\cref{sec:toolFindings}), comparing both runs side by side illustrates sensitivity to relation definitions:
adding \textit{applies} links leaves five of the seven roots unchanged, yet more than triples the size of the two largest t-cascades, deepens overlap from 7 to 28 shared papers, and reveals how ideas cross into adjacent topics such as machine learning and anomaly detection.
As in the other domains, the classified citation links remain documented interpretations of uptake rather than proof of direct intellectual causation.

To summarize, the scagnostics use case demonstrates how varying which link kinds are active (holding the dataset and lag settings fixed) changes cascade size, overlap, and topic reach, while individual level and time-axis views expose domain-specific data properties such as conference-to-journal self-extensions and multi-parent synthesis papers.

%\clearpage
\subsection{Use Case: Software Release Propagation in npm}
\label{sec:uc_npm}

This use case focuses on JavaScript dependency updates in npm~(https://www.npmjs.com/), showing how the adapter's choice of anchor entities changes what the views can show.
The dataset is described in~\cref{sec:processing}:
55,102 regular (non-prerelease) releases across 2,544 packages, published between January 2025 and September 2026.
In this domain, packages that import a dependency are called \textit{downstream}, whereas the imported dependency is called \textit{upstream}.
If an upstream package is updated, and a downstream package raises its minimum required version within 30~days, it is directly linked.
As in other domains and use cases, these links record documented version adoption rather than proven causation.
There, the adapter separates two link kinds:
\textit{hand\_off} for updates between packages in the same repository (41,918 links)
and \textit{dependency} for adoptions across different repositories (7,643 links).

\begin{figure}[!htb]
  \centering
  \begin{minipage}[b]{0.49\linewidth}
    \centering
    \includegraphics[width=\linewidth, trim=8 88 8 0, clip]{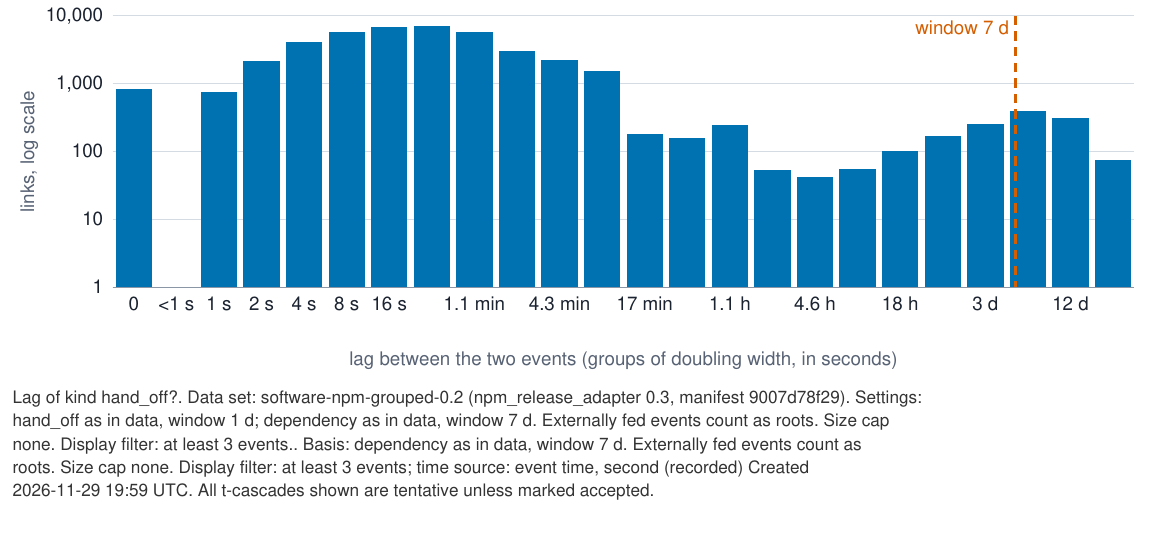}
  \end{minipage}\hfill
  \begin{minipage}[b]{0.49\linewidth}
    \centering
    \includegraphics[width=\linewidth, trim=8 88 8 0, clip]{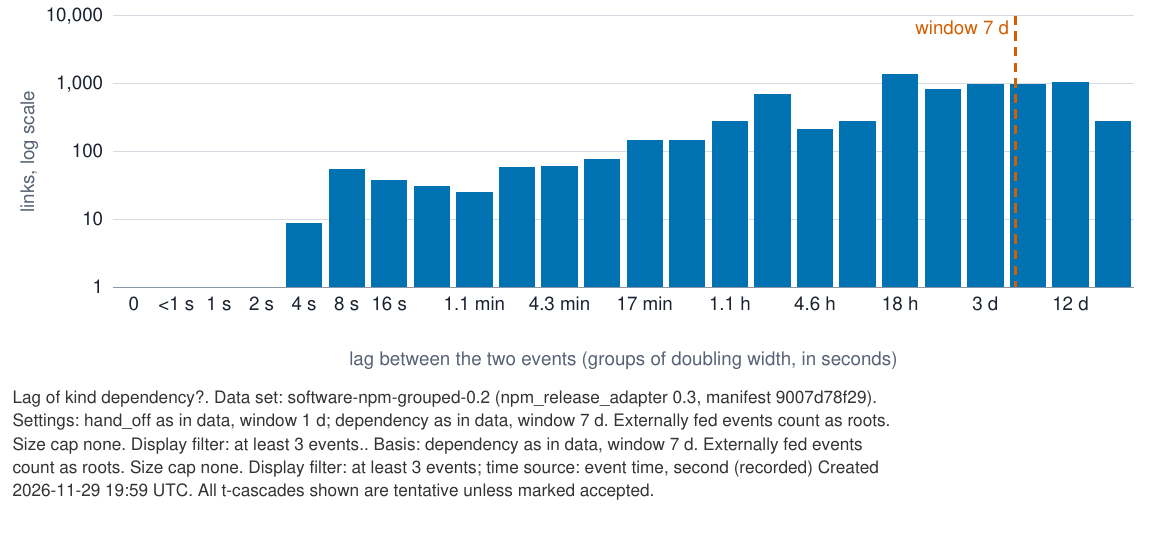}
  \end{minipage}\par\smallskip
  \includegraphics[width=0.88\linewidth, trim=8 59 8 0, clip]{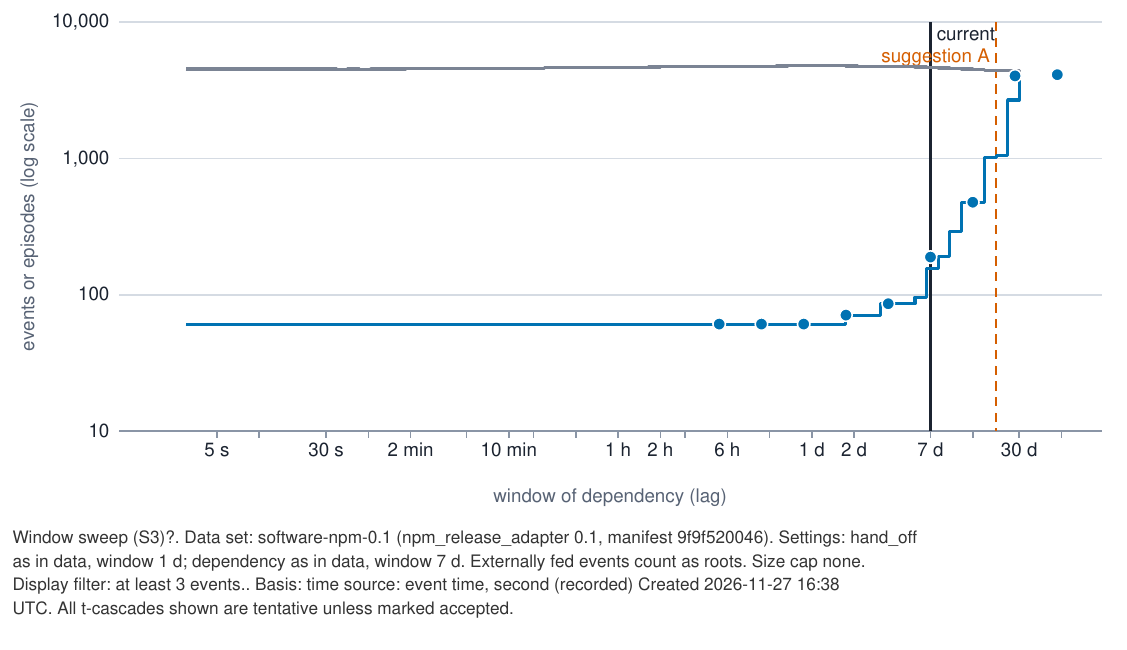}
  \caption{Choosing per-kind lag windows in \textit{Data} and \textit{Detect}. Top: log-scale lag distributions for intra-repository \textit{hand\_off} links (left, peaking at 1~second to 4~minutes) and cross-repository \textit{dependency} links (right, spread over hours to days). Bottom: sweep over the \textit{dependency} window (\textit{hand\_off} fixed at 1~day), showing a sharp jump between 7 and 28~days as episodes merge (onset suggestion: 21~days).}
  \label{fig:npm_sweep}
\end{figure}

% \textbf{Lag window:}
% \textbf{\datalayer.}
Working through the initial \datalayer{} (\cref{sec:framework}): Inspecting the histograms from \textit{software-npm-0.1} reveals that the two link kinds (\textit{hand\_off} and \textit{dependency}) operate on different timescales (\cref{sec:fw-cascades}).
Between 1 second and 4 minutes, the \textit{hand\_off} links peak (\cref{fig:npm_sweep}, top left),
whereas at hours and days the \textit{dependency} links accumulate (\cref{fig:npm_sweep}, top right).
Therefore, in \textit{Detect} we change the default settings $\theta$ of \textit{hand\_off} to 1 day.
% \begin{itemize}
%     \item \textit{hand\_off}: 1 day
%     \item \textit{dependency}:  7 days
%     \item we keep \textit{Externally fed event count as roots}
%     \item
% \end{itemize}
The sweep over the \textit{dependency} lag window supports the default 7 day choice (\cref{fig:npm_sweep}, bottom):
The largest episode stays below 100 releases up to 3.5 days.
Thereafter it reaches 189 releases at 7 days and 477 at 14 days.
At 28 days, it jumps to 4,000 releases.
By contrast, setting both the \textit{hand\_off} and \textit{dependency} lag windows to 1 day would drop about 2,500 cascades.
Running the detection with the lag windows \textit{hand\_off} 1 day / \textit{dependency} 7 days results in 6,653 t-cascades covering 36\% of all releases.

\begin{figure}[!t]
  \centering
  \includegraphics[width=\linewidth]{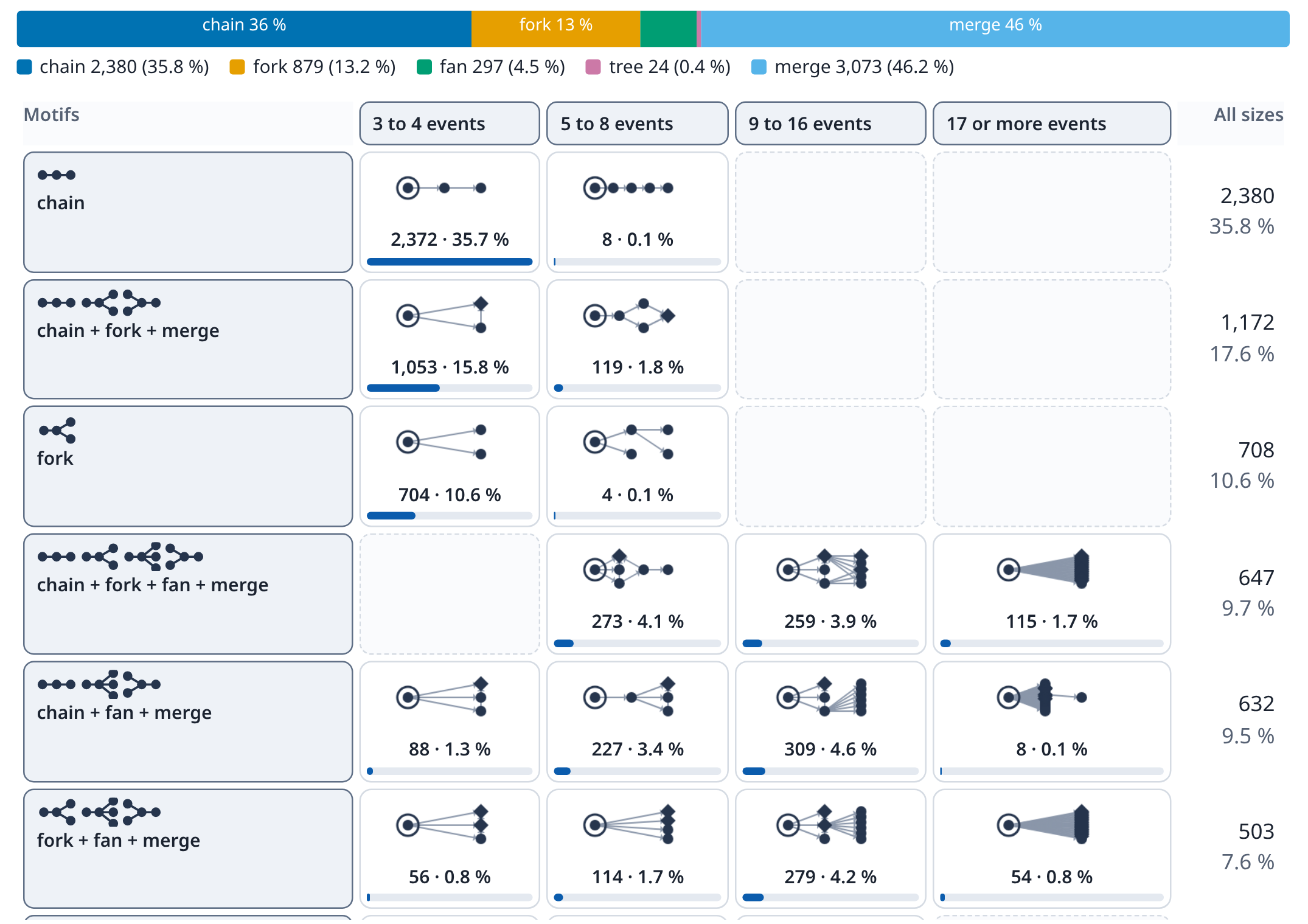}
  \caption{The \textit{Motif atlas} in \textit{Explore} for all 6,653 t-cascades. Merges account for 46.2\% of the run (top bar). The matrix below splits motif combinations by size and shows that cascades of five or more events almost always include merges.}
  \label{fig:npmg_motifs}
\end{figure}

% \textbf{\cascadelayer}
Moving forward to the \cascadelayer{} (\cref{sec:approach-large}):
The \textit{Motif atlas} (\cref{fig:npmg_motifs}) breaks down the structure of these 6,653 cascades.
Merges occur most often with 3,073 cascades (46.2\%), because a single package release often bumps several upstream dependencies at once.
Two-thirds of all cascades (4,431, 66.6\%) contain only 3 or 4 releases (2,372 pure chains, 1,053 chain-fork-merges, and 704 pure forks), whereas cascades of 5 to 17 or more releases almost always combine branching with merges.

\begin{figure}[!t]
  \centering
  \includegraphics[width=\linewidth, height=0.82\textheight, keepaspectratio, trim=0 48 0 0, clip]{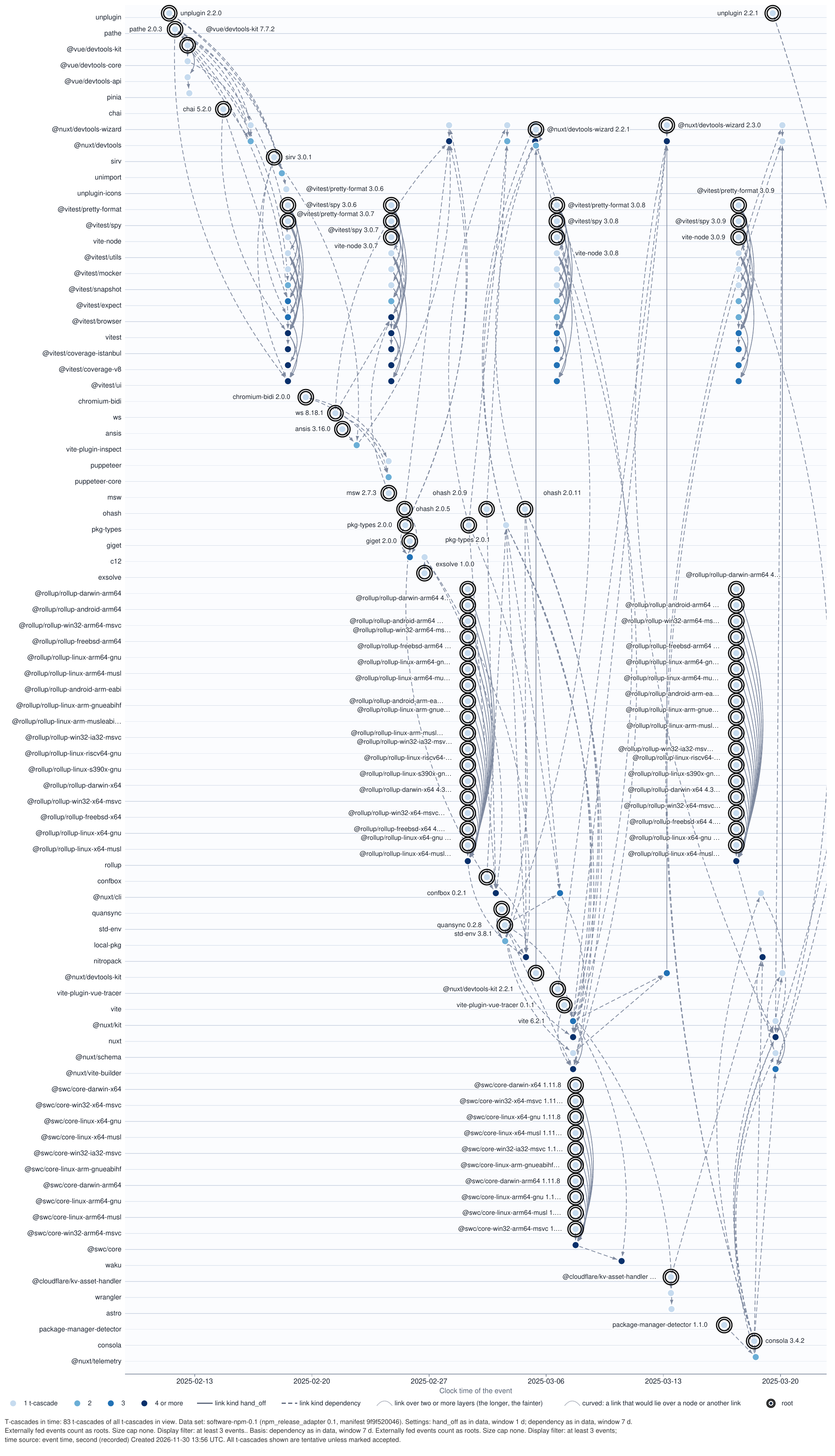}
  \caption{The largest episode (83 overlapping t-cascades, 189 releases, 10 February--20 March 2025) with all 85 individual packages as horizontal lanes. Vertical columns mark intra-project release trains (four Vitest patches near the top, two Rollup binary releases in the middle, and SWC near the bottom) linked across projects by shared utility packages such as \textit{pathe}, \textit{ohash}, \textit{pkg-types}, and \textit{consola} (dashed \textit{dependency} lines). Node color encodes how many t-cascades share a release. Per-package lanes make the clutter from platform binaries obvious.}
  \label{fig:npm_episode}
\end{figure}

Filtering to the largest episode (189) via the \textit{Episode} filter and opening \textit{Layers view} shows in total 83 overlapping t-cascades and 189 releases between 10 February and 20 March 2025 (\cref{fig:npm_episode}).
To inspect the full episode over time, we display all 83 t-cascades, change the horizontal axis to \textit{clock time}, and color events by the number of t-cascades they belong to.
Most of its 106 roots belong to \textit{release trains} (coordinated batches published together by one project) and appear as vertical columns in the view:
platform binaries of two \textit{Rollup} releases (18 packages each, within one minute), \textit{SWC} (10 binaries), four \textit{Vitest} patch releases (12 packages each, within 48 seconds), and \textit{Nuxt}.
Shared utility packages (\textit{pathe}, \textit{pkg-types}, \textit{ohash}, \textit{consola}) connect these otherwise separate projects:
for example, \textit{pathe} 2.0.3 is adopted by \textit{@nuxt/devtools} 2.1.0 after 4.5~days and by \textit{vitest} 3.0.6 after 6.7~days, pulling both families into one episode even though neither depends on the other (inspecting the episode as a group in \textit{Groups} shows 43\% \textit{dependency} links versus 12\% in the full run).
At the same time, \cref{fig:npm_episode} shows the visual limit of per-package anchors: out of 85 package lanes, 18 are occupied by \textit{@rollup/rollup-*} binaries, 10 by \textit{@swc/core-*} binaries, and 18 by \textit{@vitest/*} and \textit{@nuxt/*} subpackages, dominating the view with repetitive intra-project rows.

% \textbf{Package Groups:}
Next we switch to the dataset \textit{software-npm-grouped-0.2} with the same lag windows (\textit{hand\_off} 1~day, \textit{dependency} 7~days).
Here the adapter anchors each release at a \textit{package group}:
all packages sharing an \textit{npm scope} prefix (such as \textit{@cloudflare/...}) form one group (so the five platform binaries \textit{@cloudflare/workerd-darwin-64} through \textit{@cloudflare/workerd-windows-64} all belong to \textit{cloudflare}), while each unscoped package stays its own group.
Because events and links are unchanged, the detection finds the same number of t-cascades (6,653).
The 2,544 packages collapse into 1,574 groups (1,453 single packages) and 3,932 inter-group relations (\cref{sec:fw-data}).
Checking the \textit{Entities} filter in \textit{Explore} shows that most cascades remain local at group granularity: 2,246 stay within a single group, 2,630 span two groups, and only 210 span five or more.

\begin{figure*}[!t]
  \centering
  \begin{minipage}[b]{0.31\linewidth}
    \centering
    \includegraphics[width=\linewidth, trim=490 155 310 95, clip]{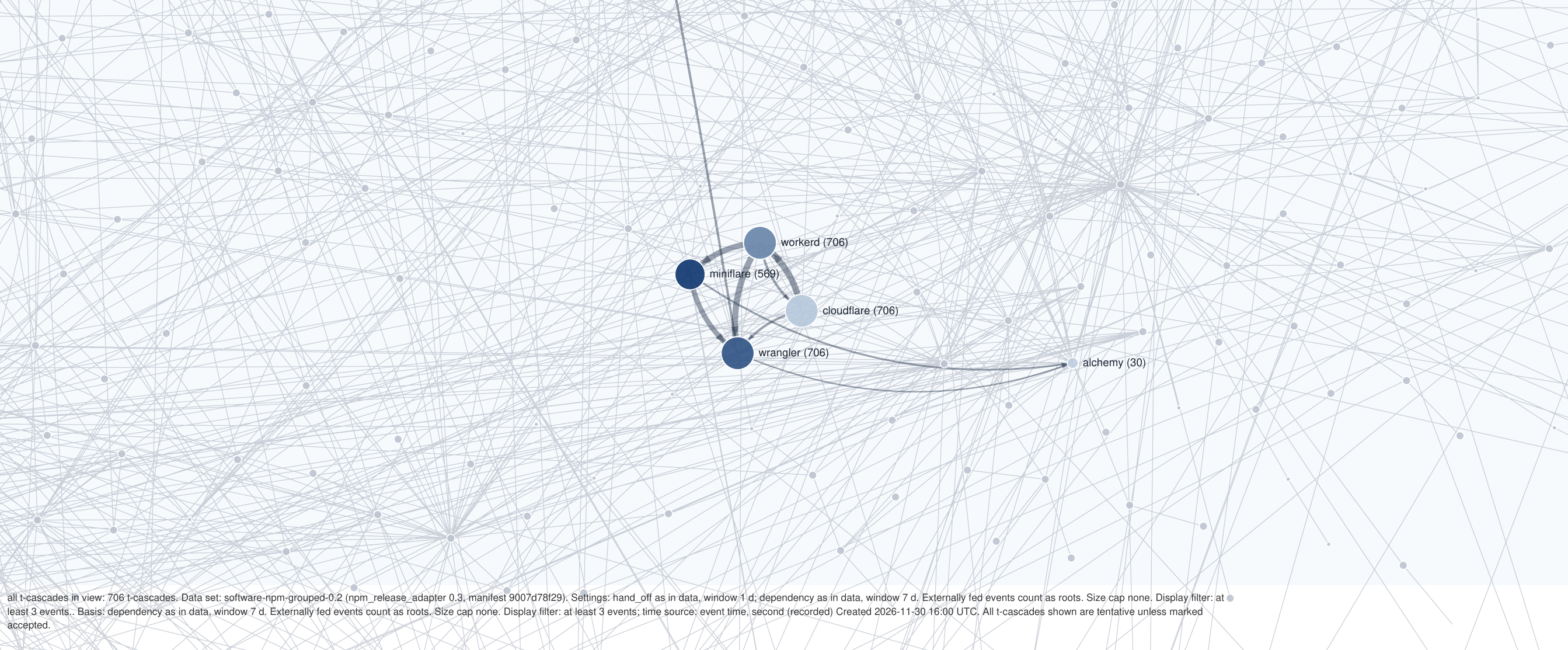}
  \end{minipage}\hfill
  \begin{minipage}[b]{0.66\linewidth}
    \centering
    \begin{minipage}[b]{0.34\linewidth}
      \centering
      \includegraphics[width=\linewidth]{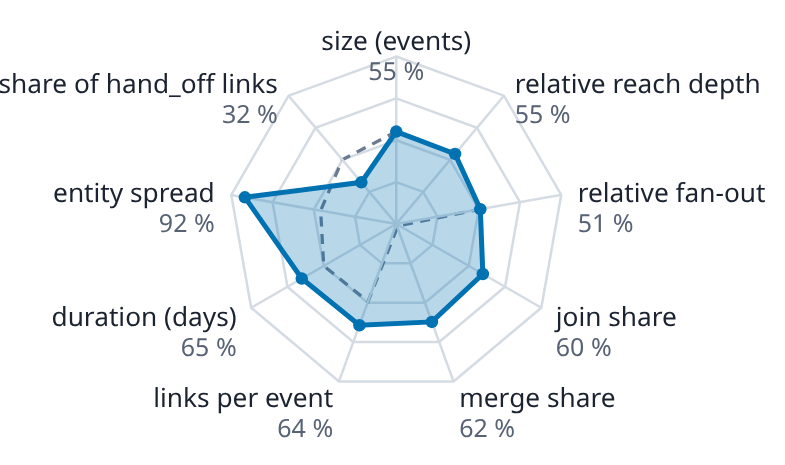}
    \end{minipage}\hfill
    \begin{minipage}[b]{0.64\linewidth}
      \centering
      \includegraphics[width=\linewidth]{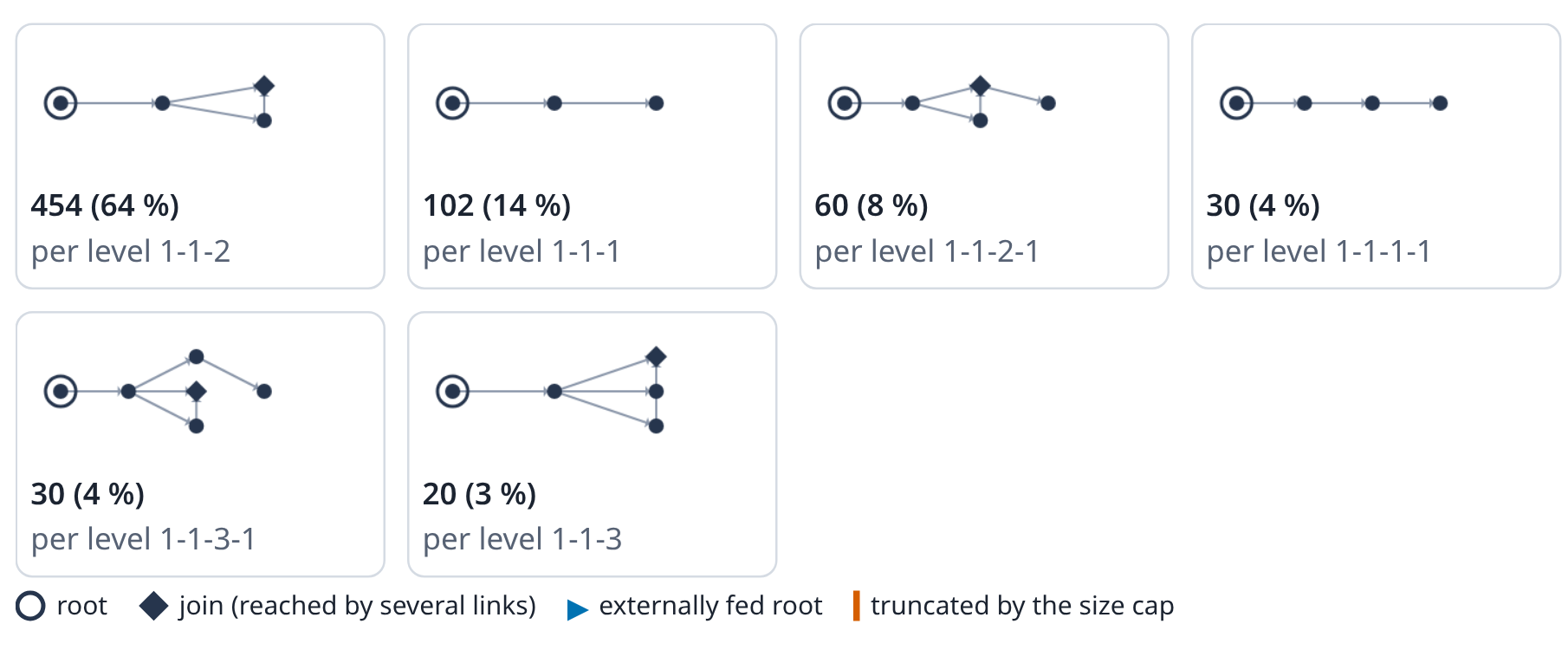}
    \end{minipage}
  \end{minipage}\par\vspace{-2mm}
  \begin{minipage}[t]{0.31\linewidth}
    \caption{Zoomed entity map of package groups (2D layout from declared dependencies), filtered to the 706 t-cascades involving \textit{workerd}; circle size encodes how many of these cascades involve each group. \textit{cloudflare}, \textit{workerd}, \textit{miniflare}, and \textit{wrangler} cluster tightly with \textit{alchemy} nearby, while a single long arc extends upward toward \textit{opennextjs} (outside the crop, beside the AWS packages).}
    \label{fig:npmg_map}
  \end{minipage}\hfill
  \begin{minipage}[t]{0.66\linewidth}
    \caption{Summary of all 706 accepted \textit{workerd} t-cascades in \textit{Groups}. Left: median percentile radar profile relative to the full run, with high entity spread (92nd percentile), high merge share (62nd), and low \textit{hand\_off} share (32nd). Right: the six most common cascade shapes, led by the 4-event diamond merge \texttt{1-1-2} (454 cascades, 64\%), the 3-event chain \texttt{1-1-1} (102, 14\%), and longer variants (\texttt{1-1-2-1}, \texttt{1-1-1-1}, \texttt{1-1-3-1}) reaching external adopters.}
    \label{fig:npmg_group_profile}
  \end{minipage}
\end{figure*}

Because software has no physical geography, the adapter computes an artificial 2D layout from the inter-group dependency graph (\cref{fig:npmg_map}).
In \textit{Explore}'s \textit{Entity map},
setting the \textit{Symbol size} dependent on root counts (``start here'') highlights \textit{Cloudflare} with 731 t-cascades, whereas switching \textit{Symbol size} to ``pass through here'' makes \textit{workerd} (the Cloudflare Workers runtime) stand out prominently as a relay hub.
Filtering via the \textit{Entity} filter to cascades involving \textit{workerd} isolates 706 t-cascades (excluding 25 unrelated \textit{@cloudflare/*} cascades), and setting map symbol size to ``involve this entity at all'' highlights the four major contributors on the map (\cref{fig:npmg_map}).
In \textit{Explore}'s \textit{Members} panel, each \textit{workerd} version appears as up to five identical cards sharing the same version number and event count.
The only difference between them is the OS suffix of the root package (\textit{@cloudflare/workerd-darwin-64}, \textit{darwin-arm64}, \textit{linux-64}, \textit{linux-arm64}, and \textit{windows-64}).
This happens because each OS binary is published shortly before \textit{workerd} and acts as its own root.
We click \textit{Make group of the view} in the filter bar to save these 706 t-cascades as a rule-based selection (\cref{sec:fw-groups}), then switch to the \textit{Groups} stage and accept the group based on its definition.

\begin{figure*}[!t]
  \centering
  \includegraphics[width=0.8\linewidth, trim=8 60 35 40, clip]{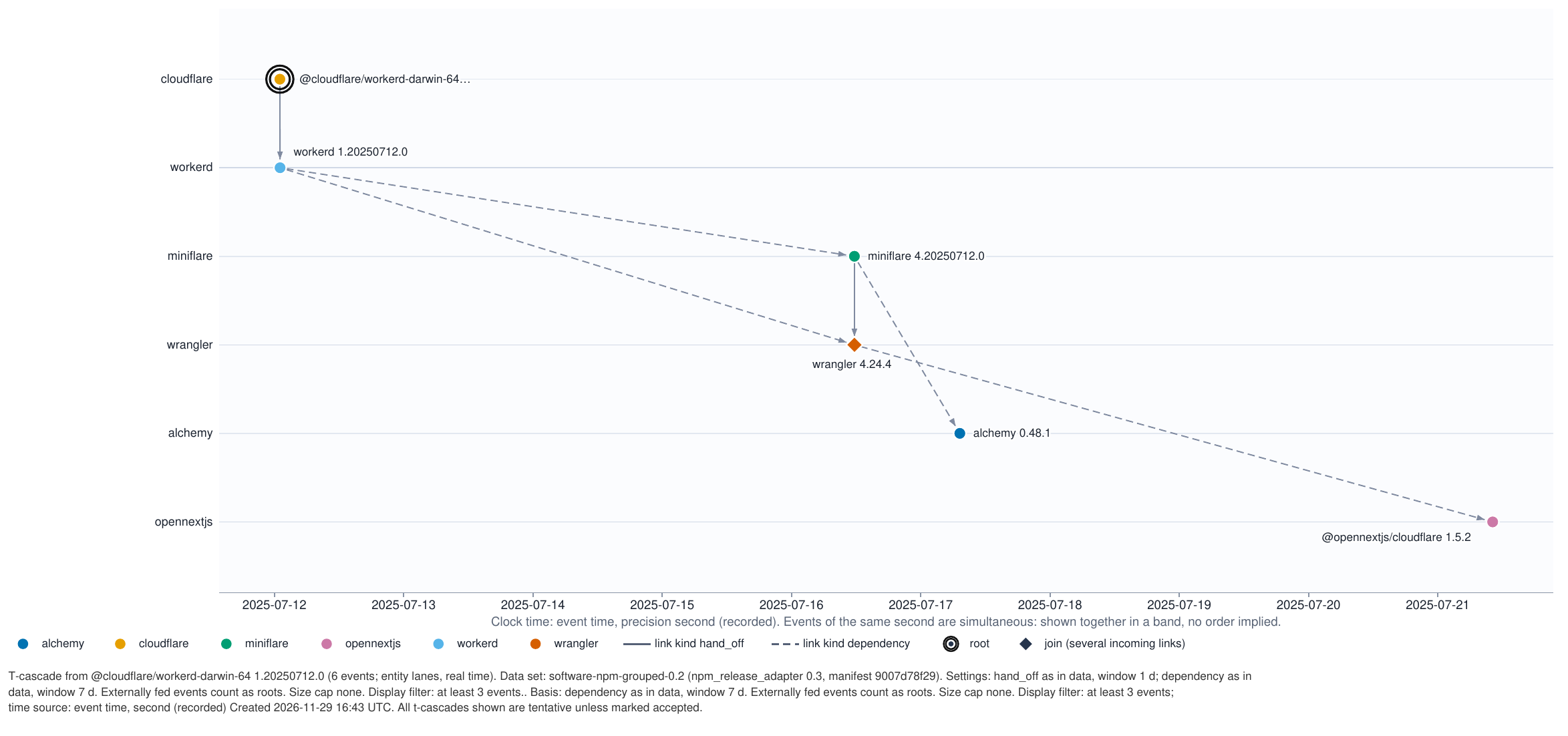}\vspace{-2mm}
  \caption{One t-cascade from the 706-member \textit{workerd} group, rooted at \textit{@cloudflare/workerd-darwin-64} 1.20250712.0 (12--21 July 2025), plotted over clock time with one lane per package group. Grouping collapses the intra-scope binaries so cross-project links stand out. Solid arrows show \textit{hand\_off} links, dashed arrows show \textit{dependency} links, and the diamond marks the merge at \textit{wrangler}.}
  \label{fig:npmg_train}
  \medskip
  \includegraphics[width=0.95\linewidth]{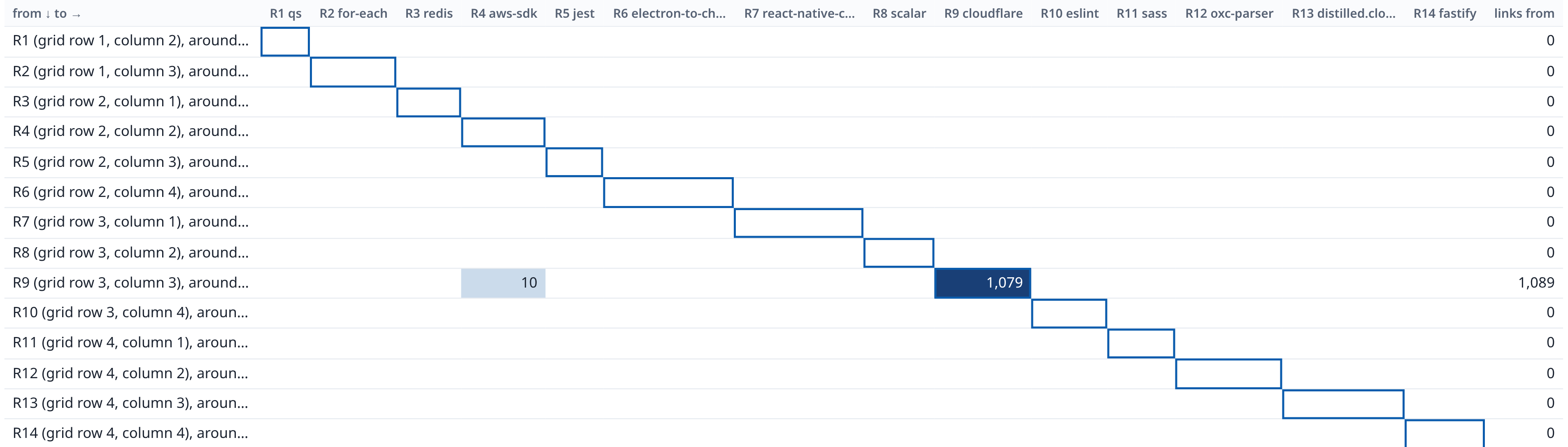}\vspace{-2mm}
  \caption{Region hand-over matrix in \textit{Findings} (\textit{Characterise} tab) over a $4 \times 4$ grid of the 2D dependency layout for the 706 accepted \textit{workerd} cascades. Outlined cells lie on the diagonal (links staying within one region): 1,079 of 1,089 links stay in \textit{R9 cloudflare}, and only 10 cross into \textit{R4 aws-sdk} (where \textit{opennextjs} sits).}
  \label{fig:npmg_handover}
\end{figure*}

In \textit{Groups}, the radar profile and descriptor summary (\cref{sec:fw-describe}, \cref{fig:npmg_group_profile}) rank the 706 members against all 6,653 t-cascades and show how this group differs from typical npm cascades:
unlike most cascades, which stay within 1--2 groups and rely on fast intra-repository \textit{hand\_off} links,
this group reaches the 92nd percentile in entity spread (crossing 4--6 groups),
drops to the 32nd percentile in \textit{hand\_off} share (reflecting cross-repository \textit{dependency} links),
runs slower at a median duration of 1.68~days (65th percentile),
and contains even more merges (62\% vs.\ 46.2\% across the run).
The shapes list (\cref{fig:npmg_group_profile}, right) shows six recurring topologies:
454 cascades (64\%) form a \texttt{1-1-2} diamond merge ending at \textit{miniflare} and \textit{wrangler},
102 (14\%) form a \texttt{1-1-1} chain reaching \textit{wrangler} directly without \textit{miniflare},
and smaller subsets such as
\texttt{1-1-2-1} (60, 8\%)
and \texttt{1-1-3-1} (30, 4\%)
extend one step further to external adopters.
Opening a \texttt{1-1-3-1} member rooted at \textit{@cloudflare/workerd-darwin-64@1.20250712.0} in entity lanes over clock time (\cref{fig:npmg_train}) shows one full run:
two minutes after the binary, \textit{workerd} follows via \textit{hand\_off}.
4.5~days later, \textit{miniflare} and \textit{wrangler} both update \textit{workerd} (\textit{dependency}).
Because they share a monorepo, \textit{wrangler} also adopts \textit{miniflare} two seconds later (\textit{hand\_off}), forming the diamond merge.
Two external packages follow: \textit{alchemy} adopts \textit{miniflare} after 20~hours,
and \textit{@opennextjs/cloudflare} adopts \textit{wrangler} after 4.9~days.

% \textbf{\reasoninglayer}
Moving to the \reasoninglayer{} (\cref{sec:toolFindings}),
the \textit{Entities} table under \textit{Findings} (\textit{Characterise} tab, scoped to the accepted group)
shows that 569 of the 706 cascades involve \textit{miniflare} (439 passing through and 130 ending there, 66.3\% of its 172 releases),
whereas only 55 end at \textit{opennextjs} (5.3\% of its 187 releases)
and 30 end at \textit{alchemy} (2.2\% of its 278 releases).
The \textit{workerd} row in that table also shows that not every runtime release triggers a cascade:
\textit{workerd} published 419 regular releases over the observation period.
But only 34.1\% (about 143) are picked up by downstream tools within the 7-day lag window,
because \textit{miniflare} (172 releases) and \textit{wrangler} (259 releases) publish less frequently and skip intermediate \textit{workerd} versions.
In the \textit{Hand-overs and locality} view for the same group, 99.4\% of links (1,082 of 1,089) connect direct neighbors in the entity structure,
and the $4 \times 4$ region hand-over matrix (\cref{fig:npmg_handover}) shows a single active row (\textit{R9 cloudflare}):
1,079 links stay on the diagonal inside \textit{R9},
and only 10 cross into \textit{R4 aws-sdk} (where \textit{opennextjs} is located).
Because layout coordinates reflect dependency coupling rather than physical space, distances on the map should be read qualitatively as \textit{close} or \textit{far}.

To summarize, this use case shows two practical lessons for cascade analysis in software registries.
First, lag windows must be chosen per link kind:
same-repository \textit{hand\_off} releases happen within minutes,
whereas cross-repository \textit{dependency} adoptions take hours to days.
Second, the adapter's choice of anchor entities directly affects both what is readable in the views and how cascades are counted:
using individual packages shows every single release,
but lane views fill up quickly with platform binaries.
Grouping packages by npm scope keeps the entity map and lane views much easier to read.
However, grouping does not remove every effect of how packages are published:
because each \textit{workerd} release comes with up to five separate platform binaries, one release still starts up to five cascades in \textit{cloudflare}.
Entity spread and root counts must therefore always be read together with the adapter's anchor definition,
which the framework records alongside every result (\cref{sec:fw-rationale}).
All parameter settings, accepted groups, confirmed findings,
and supporting views for both \textit{software-npm-0.1} and \textit{software-npm-grouped-0.2}
are stored in exportable session files (\cref{sec:toolFindings}).

%\clearpage
\subsection{Use Case: Federal documents on tariffs and trade}
\label{sec:uc_us_trade}

This use case uses the US trade policy dataset from \cref{sec:processing}: 599 US Federal Register documents on tariffs and trade (presidential documents and notices of the Bureau of Industry and Security and the US Trade Representative), published between 20 January 2017 and 18 October 2026. The 2,589 links between these documents are explicit citations: a later document names an earlier executive order or proclamation by number or Federal Register page. A link is classified as an amendment reference if it occurs alongside an amending verb (amend, extend, suspend and similar terms). Only these links (1,668) are active; the other citations stay as context links. Documents are dated by day, so documents of the same day are simultaneous. We ran detection without a lag window, since the intervals between an original proclamation and its amendments vary widely, from two weeks to 2.5 years. We then restricted the analysis to the second Trump administration (from January 2025), which yields 21 t-cascades of at least three documents, nine of them with 17 or more documents.

\begin{figure}[htb]
  \centering
  \includegraphics[width=\linewidth]{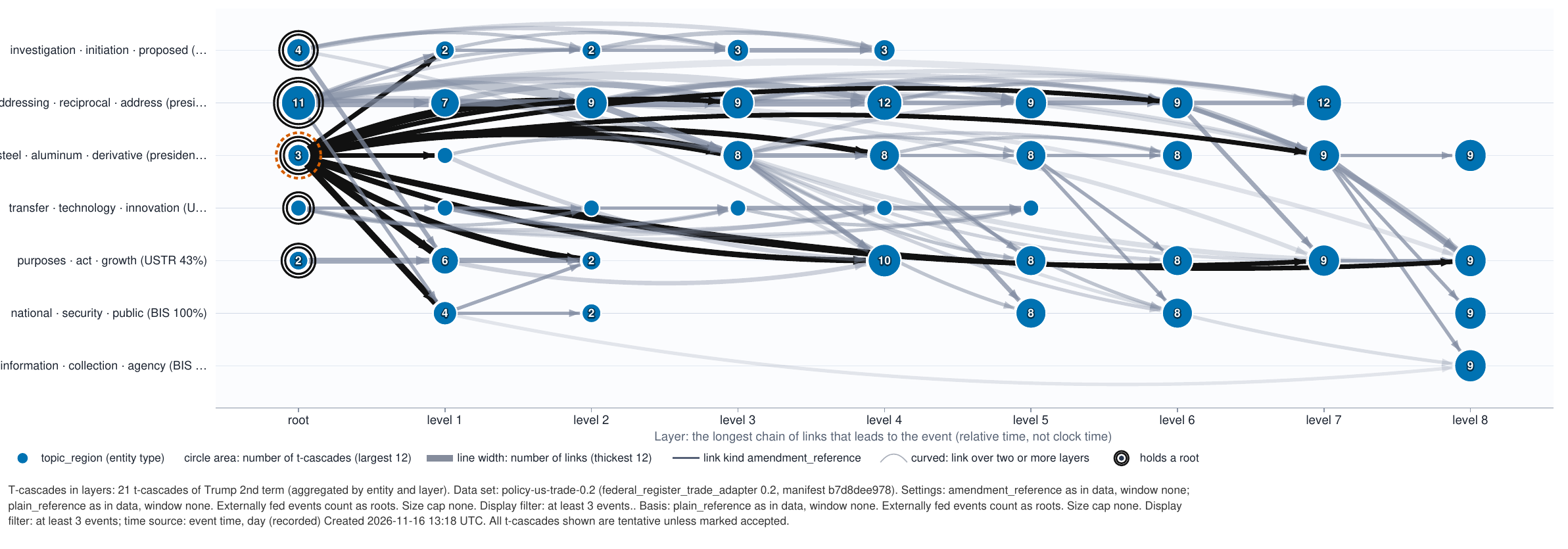}\\
  \includegraphics[width=\linewidth]{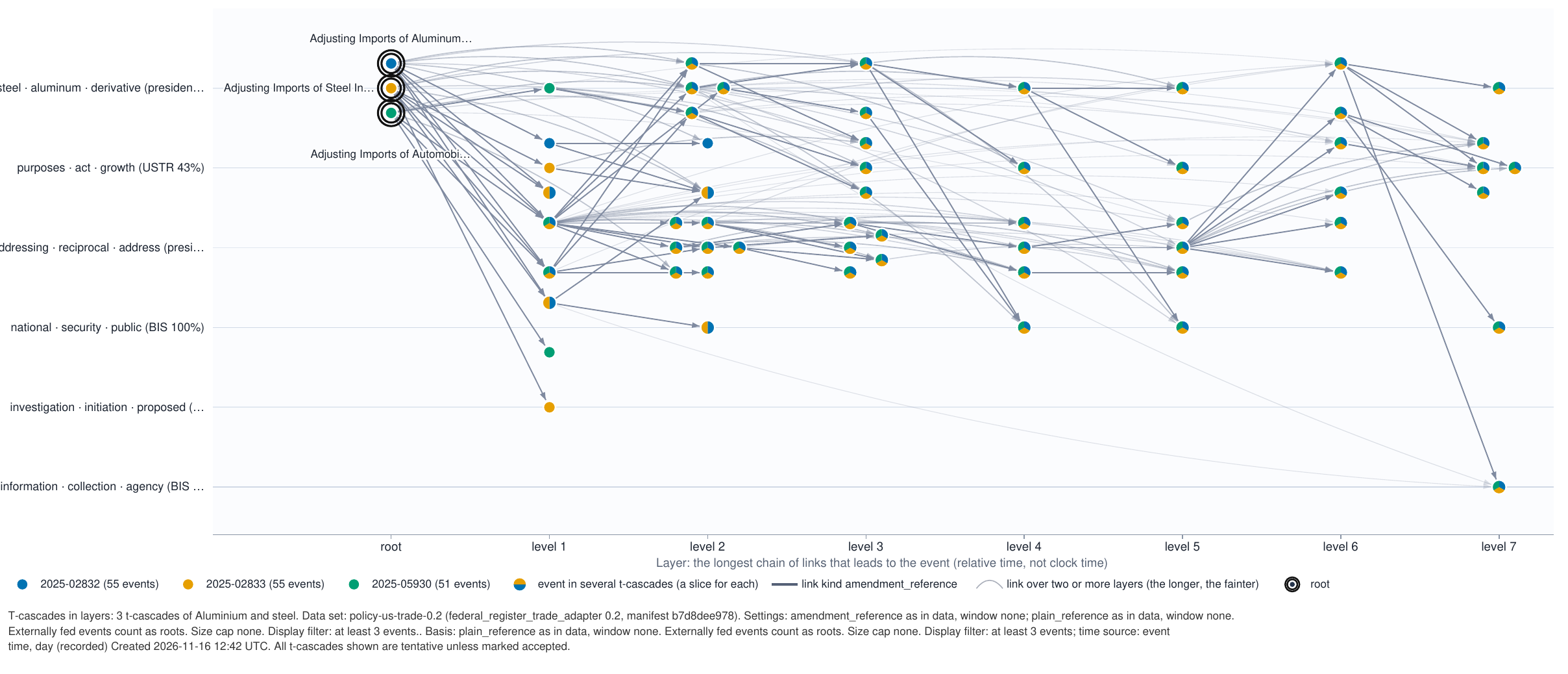} \\
  \includegraphics[width=\linewidth]{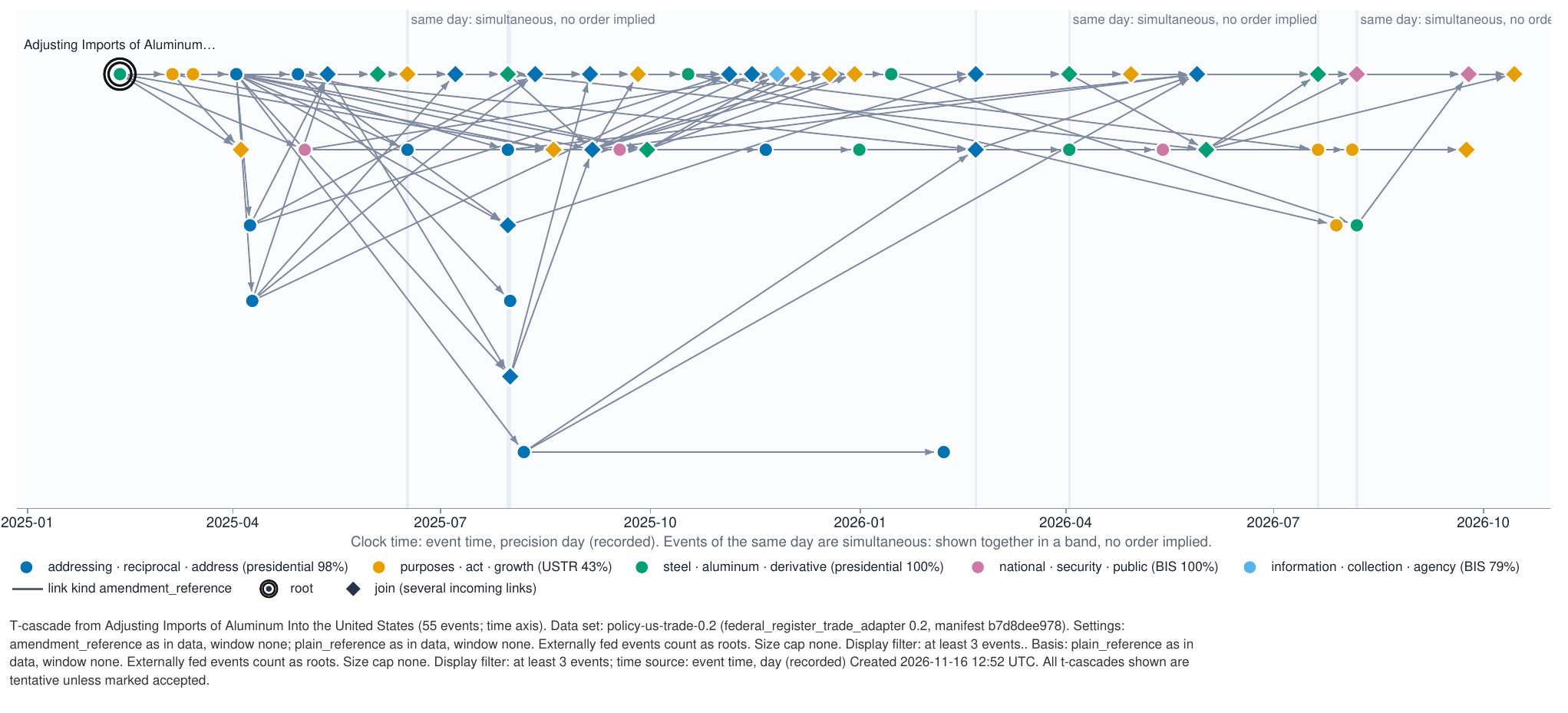} \\
  \caption{Top: the 21 t-cascades of the second term of Trump's presidency, aggregated by topic region and layer; the region ``steel $\cdot$ aluminum $\cdot$ derivative'' with the roots of three t-cascades is highlighted. Middle: these three t-cascades in layers; the pie glyphs show in which of the three t-cascades a document occurs, and most documents occur in all three. Bottom: the t-cascade that starts from the proclamation ``Adjusting Imports of Aluminum Into the United States'' on a time axis; diamonds mark documents with several incoming links, and colors show topic regions.}
  \label{fig:trump2_aluminium}
\end{figure}

\Cref{fig:trump2_aluminium} (top) shows the 21 t-cascades aggregated by topic region and layer, where a layer is the longest chain of links that leads to a document. The topic regions are derived by clustering documents with similar words in their titles and texts. The t-cascades start in five regions, 11 of them in the region of reciprocal tariffs. Nine t-cascades reach layer 8. The flows between regions suggest that the t-cascades are not independent.

We selected the region ``steel $\cdot$ aluminum $\cdot$ derivative'', which holds the roots of three t-cascades. Two begin on the same day, 10 February 2025, with the proclamations ``Adjusting Imports of Aluminum Into the United States'' and ``Adjusting Imports of Steel Into the United States''. The third begins on 26 March 2025 with the proclamation on automobiles and automobile parts. The three t-cascades overlap almost completely~(\cref{fig:trump2_aluminium}, middle). The aluminum and steel t-cascades share 52 of their 55 documents, and the automobile t-cascade (51 documents) shares 48 documents with each of them. The overlap is not limited to metals: the aluminum t-cascade also shares 24 to 48 documents with six further t-cascades, which start from orders imposing duties to address illicit drugs and the situation at the borders and from the orders on the synthetic opioid supply chain. In all, ten of the other 20 t-cascades share documents with the aluminum t-cascade. So, multiple t-cascades join into one body of linked documents and should be treated as views of it from different starting points. Counting them as separate t-cascades would overstate the number of independent bursts. We therefore examine the aluminum t-cascade as representative of this episode.

The t-cascade originates with Proclamation 10895, ``Adjusting Imports of Aluminum Into the United States'', signed on 10 February 2025, which imposed Section 232 tariffs on aluminum. Over the following 20 months, 54 further Federal Register documents became connected to it through chains of amendment references: 21 executive orders, 12 proclamations, and 21 notices of the Bureau of Industry and Security and the US Trade Representative. Eleven documents cite the root directly. These include implementing notices from the two agencies issued within weeks of the proclamation (5 and 14 March 2025), subsequent metals proclamations (June 2025 and April 2026), the copper proclamation (July 2025), and Executive Order 14257 on reciprocal tariffs (2 April 2025). Executive Order 14257 is the main hub of the t-cascade. It refers to Proclamation 10895 among the earlier tariff measures and is itself cited by 25 later documents. This connects the metals measures to the broader tariff regime.

The aluminum t-cascade does not form a simple chain. Most documents lie within two links of the root along the shortest route (33 of 54, compared with 11 at one link, 8 at three, and 2 at four), while the longest chains are considerably longer (up to seven layers in \cref{fig:trump2_aluminium}, middle). 31 documents have more than one incoming link, as new documents often cite several earlier orders; they appear as diamonds in the time-axis view~(\cref{fig:trump2_aluminium}, bottom). Linked documents are a median of 119 days apart (with intervals ranging from 6 days to 1.2 years), and the t-cascade spans 1.7 years, with no quiet phase longer than a few months. The documents fall into five derived topic regions, dominated by reciprocal tariffs (22 documents), a region of notices and acts with a mixed issuer (15), and metals-related proclamations, including the root (12). The links indicate the continuation or modification of regulatory instruments but do not establish causal relationships between documents.

\textbf{Summary.} The example shows that t-cascades defined from their roots can overlap so strongly that they are better read as views of one body of linked documents: the nine large t-cascades of the second term lie in one episode, and the three t-cascades of the steel and aluminum region share almost all their documents, because later documents cite several earlier orders. An analyst who looks only at t-cascade counts would overstate the number of independent bursts, whereas the overlap view lets one representative t-cascade stand for the episode. The links -- explicit citations with an amending verb -- show the follow-up of regulatory instruments, not their causes.

%\clearpage
\subsection{Use Case: River Flood Waves in the Danube Basin}
\label{sec:uc_floods}

This use case focuses on river flood waves in the Danube basin, where individual single-root t-cascades cannot branch or merge.
As noted in~\cref{sec:fw-groups}, the analysis therefore works on \textit{episodes} of converging t-cascades rather than singular t-cascades.
The dataset is described in~\cref{sec:processing} (package \textit{hydro-lamah-ce-danube-basin-2013-d12-0.1}): hourly discharge measurements from 608 river gauges upstream of Thebnerstrassl for the hydrological year 2012/13 (October 2012 to September 2013).
The gauges form a directed river tree with 607 downstream channel segments, where each gauge connects to its next downstream gauge.
An event is a discharge rise of at least 20\% lasting at least 12~hours (23,820 events in total).
The adapter extracts 17,952 directed links: 9,239 propagating \textit{downstream\_propagation} links between consecutive gauges within estimated flood-wave travel time, and 8,713 \textit{co\_occurrence\_sibling} links that stay as context.

\begin{figure*}[!]
  \centering
  \includegraphics[width=\textwidth, trim=140 85 120 20, clip]{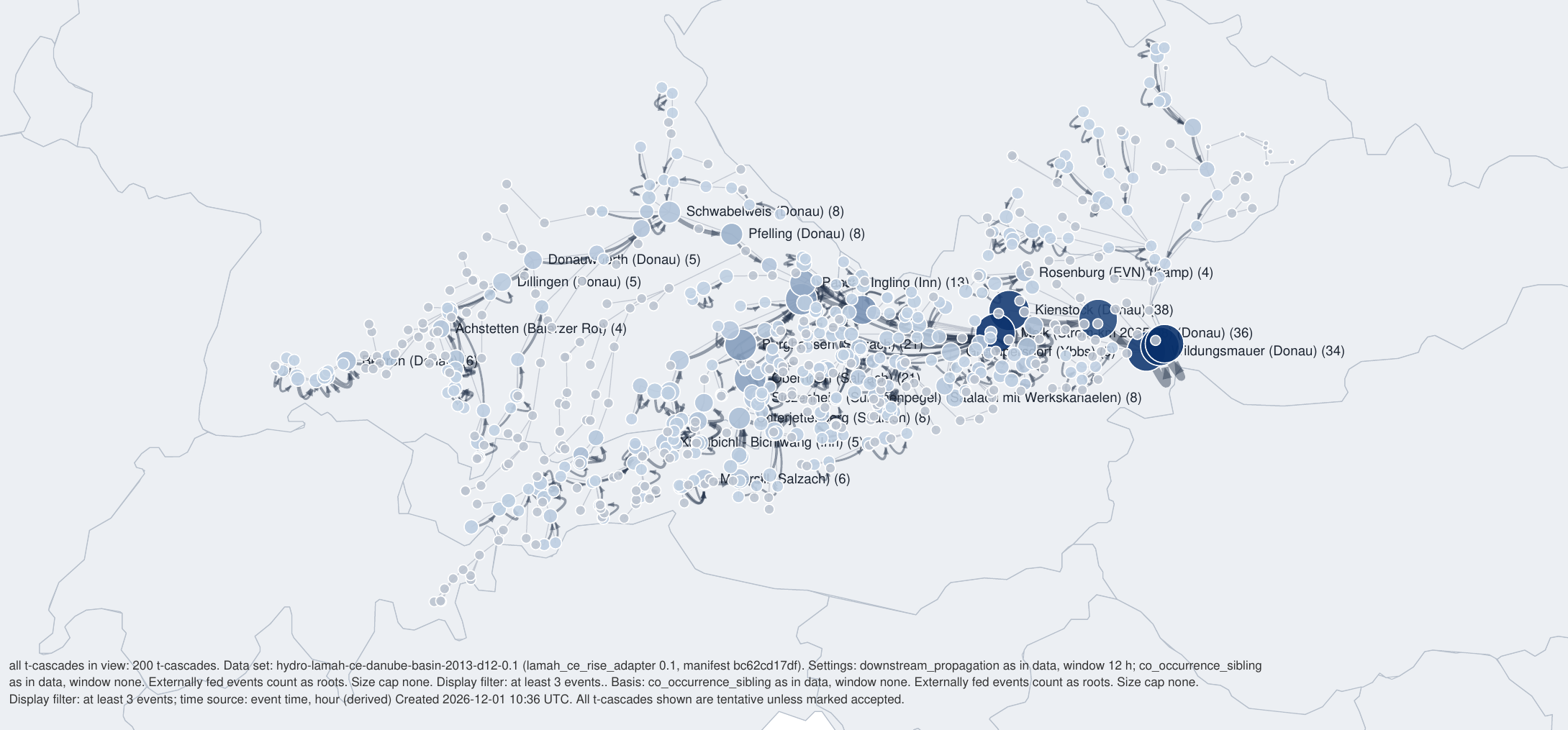}
  \caption{Enlarged geographic entity map in \textit{Explore} for the 200 t-cascades detected during the late-May to early-June 2013 flood period (24 May--8 June 2013; 12-hour \textit{downstream\_propagation} lag window; symbol size encodes the number of t-cascades involving each gauge). Tributary cascades across Bavaria and Austria converge onto the Danube mainstem, peaking at \textit{Kienstock (Donau)} (38 t-cascades), \textit{Melk (Donau)} (36), and \textit{Wildungsmauer (Donau)} (34), alongside major Alpine tributaries such as \textit{Oberndorf} and \textit{Burghausen} on the Salzach (21 each) and \textit{Passau Ingling} on the Inn (13).}
  \label{fig:flood_map}
\end{figure*}

Working through the initial \datalayer{} (\cref{sec:framework}): in \textit{Detect}, setting the lag window for \textit{downstream\_propagation} determines whether flood waves stay connected along the river.
Smaller lag windows break the Danube mainstem into short disconnected pieces, whereas a 12-hour lag window keeps the river structure connected across gauges.
We therefore set \textit{downstream\_propagation} to 12~hours (keeping externally fed events as roots, no size cap, and the display filter at $\ge 3$ events).
Running detection yields 2,361 t-cascades covering 25.4\% of all discharge-rise events (6,040 of 23,820), with a median size of 3 events and a maximum of 12 events.

\begin{figure*}[!]
  \centering
  \includegraphics[width=\linewidth, height=0.80\textheight, keepaspectratio, trim=0 48 0 0, clip]{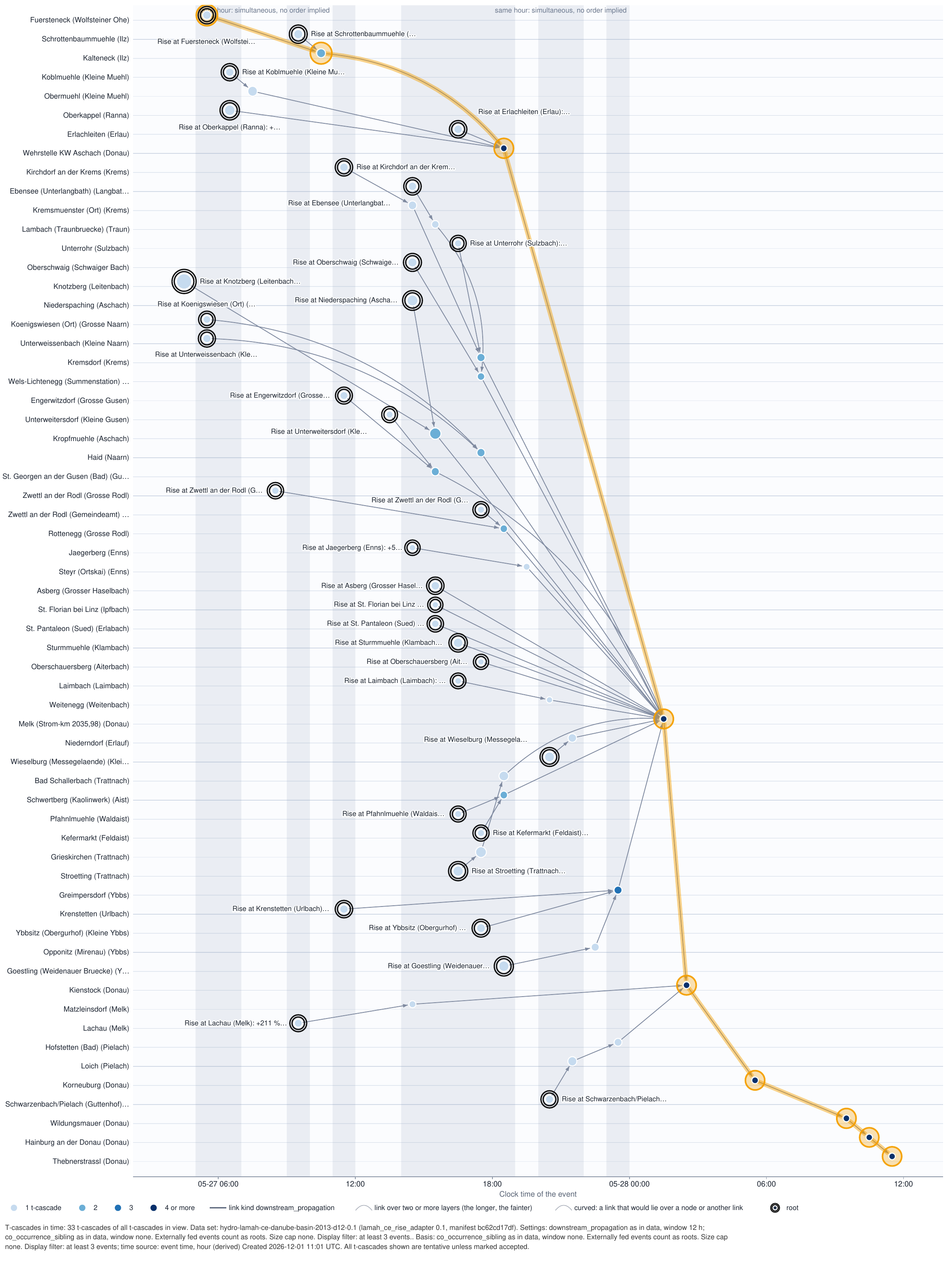}
  \caption{The largest episode of the 2012/13 hydrological year (33 overlapping t-cascades, 61 discharge-rise events, 27--28 May 2013), shown over \textit{clock time} in \textit{Explore}'s \textit{Layers view} with all 33 t-cascades drawn, lanes ordered by connection strength (1D projection), and nodes colored by the number of t-cascades sharing each event. One 9-gauge chain rooted at \textit{Fuersteneck (Wolfsteiner Ohe)} is highlighted in orange (\textit{Fuersteneck} $\rightarrow$ \textit{Kalteneck} $\rightarrow$ \textit{Wehrstelle KW Aschach} $\rightarrow$ \textit{Melk} $\rightarrow$ \textit{Kienstock} $\rightarrow$ \textit{Korneuburg} $\rightarrow$ \textit{Wildungsmauer} $\rightarrow$ \textit{Hainburg} $\rightarrow$ \textit{Thebnerstrassl}), showing how 31 tributary chains converge at \textit{Melk} (28 May 01:00) and all 33 unite at \textit{Kienstock} (02:00).}
  \label{fig:flood_episode}
\end{figure*}

Moving forward to the \cascadelayer{} (\cref{sec:approach-large}):
the \textit{Motif atlas} in \textit{Explore} shows that all 2,361 t-cascades (100\%) are pure chains, with zero forks, fans, or merges.
Because water flows strictly downstream along a river tree, each gauge has at most one downstream successor.
A single-root t-cascade therefore cannot branch, and without branching first it cannot merge back into itself.
Convergence from multiple tributaries instead appears as \textit{overlapping t-cascades} that meet at the same mainstem gauges within one \textit{episode}.
Accordingly, the analysis below works on episodes rather than singular t-cascades~(\cref{sec:fw-groups}).

Inspecting event activity over time in \textit{Data} (\textit{Activity}) and the time bar in \textit{Explore} shows a dense burst of discharge rises at the end of May and beginning of June 2013.
This period corresponds to the 2013 Central European floods: after a wet May saturated the soils, heavy rainfall from 30 May to 2 June (up to 365~mm in Niederndorferberg) caused 100- to 300-year flood peaks (HQ100--HQ300) along the Inn, Traun, Steyr, and Danube rivers, with roughly 866~million~EUR in damage in Austria.
Filtering \textit{Explore} via the \textit{Period} filter to 24 May--8 June 2013 retains 200 t-cascades.
On the enlarged geographic \textit{Entity map} (\cref{fig:flood_map}), setting \textit{Symbol size} to ``involve this entity at all'' highlights the main confluence gauges along the Austrian Danube: \textit{Kienstock (Donau)} (38 t-cascades), \textit{Melk (Donau)} (36), and \textit{Wildungsmauer (Donau)} (34), fed by Alpine tributaries such as the Salzach (\textit{Oberndorf} and \textit{Burghausen}, 21 each) and the Inn (\textit{Passau Ingling}, 13).

To see how separate tributary rises combine into one Danube flood wave, we filter \textit{Explore} via the \textit{Episode} filter to the largest episode of the hydrological year (61 discharge-rise events, 33 overlapping t-cascades, from 27 May 04:00 to 28 May 11:00 UTC as late-May rains saturated the catchment).
Opening its episode in \textit{Layers view} with \textit{Draw} set to \textit{all 33}, the horizontal axis switched to \textit{clock time}, lanes ordered by \textit{connection strength (1D projection)}, and events colored by the number of t-cascades produces \cref{fig:flood_episode}.
Clicking the root \textit{Fuersteneck (Wolfsteiner Ohe)} highlights one complete 9-gauge chain in orange from Bavaria to the Slovak border:
starting at \textit{Fuersteneck} on 27 May at 05:00 UTC, the wave passes \textit{Kalteneck (Ilz)} (10:00) and enters the Danube at \textit{Wehrstelle KW Aschach} (18:00).
Seven hours later, at \textit{Melk (Strom-km 2035,98) (Donau)} (28 May 01:00), 31 of the 33 tributary chains (including the Ilz, Kleine M{\"u}hl, Rodl, Aschach, Trattnach, Traun, Krems, Gusen, Aist, Naarn, Enns, Erlauf, and Ybbs) converge onto this same mainstem event.
One hour downstream at \textit{Kienstock (Donau)} (02:00), the Melk and Pielach tributaries join in, so all 33 t-cascades travel together as one shared Danube wave through \textit{Korneuburg} (05:00), \textit{Wildungsmauer} (09:00), \textit{Hainburg an der Donau} (10:00), and \textit{Thebnerstrassl} (11:00).
Enabling \textit{with map and time cursor} alongside the clock-time view lets us step through this 31-hour convergence side by side on the timeline and the map.

Moving to the \reasoninglayer{} (\cref{sec:toolFindings}), these episode findings match official Austrian flood reports for June 2013:
the Wachau section around \textit{Melk} and \textit{Kienstock} (peaking on 4 June) suffered severe flooding, whereas further downstream around \textit{Korneuburg} and Vienna, post-2002 flood defenses (the Neue Donau relief channel and Nu{\ss}dorfer Wehr, carrying 10,100~m$^3$/s on 4 June) handled the combined Danube wave and protected the city.

To summarize, the Danube flood use case shows that the structure of the entity network shapes what level of analysis is most useful.
Because water flows downstream along a river tree, single-root t-cascades cannot branch and always appear as linear chains (100\% of all 2,361 t-cascades).
To see how tributaries combine at confluences such as \textit{Melk} and \textit{Kienstock}, the analyst therefore examines \textit{episodes} of overlapping t-cascades rather than isolated cascades, combining geographic maps with connection-ordered layer views.

% Appendix section A.6 (drop into the appendix after A.5).
% Needs: array. No figures.
% Cross-references to adapt: Sections 3.2, 4.1, 4.2 and 6, Tables A.1 (rail groups, label tab:A-rail-groups) and Fig. A.7.
% Citation keys to adapt: KK17, BS26, UA24, LKB14, WB19, Gov22, vDBF15, DHB15.
% In the matrix, an em dash means that the aspect was not used in the analysis reported in this appendix.

\subsection{Assessing the Aspects}
\label{app:aspects}

\Cref{sec:fw-describe} describes t-cascades along six aspects: Size, Time, Entity space, Links, Content and impact, and Structure. By analogy with Kerracher and Kennedy's methodology for constructing and evaluating typologies~\cite{kerracher2017constructing}, we assess the aspects for three properties: descriptive power, syncretism and real-world basis. The assessment checks whether the aspects can describe the cascades of the five use cases and what they are based on. It does not show that the six aspects are complete or that they are better than another set.

\textbf{Descriptive power.}
Descriptive power asks whether a common language describes the full range of known cases in a consistent way. \Cref{tab:A-matrix} lists, for each aspect and each use case, what the descriptors showed in the analyses of \cref{sec:applications} and \cref{app:rail,sec:uc_scagnostics_app,sec:uc_npm,sec:uc_us_trade,sec:uc_floods}.
Size, Time, Entity space, Links and Structure appear in all five use cases. In the scagnostics data, the anchor entities are 12 topic regions of the papers, so the entity descriptors report where the roots of a group lie. Content and impact appears in two: the rail delay minutes are the only event weights used in any analysis, and they feed the impact profile and the amplification of Appendix~\ref{app:rail}, while the tariff analysis contributes only the mix of issuing agencies. No use case reports an entropy value for the event kinds, but two report their mix: the shares of delay mechanisms in the rail data and the mix of issuing agencies in the tariff data. This is the least tested aspect.

The same descriptors characterised cascades that are known in their own domains: the 2013 Central European floods in the Danube basin, the Proclamation 10895 on aluminum imports of February 10 and its follow-up documents, the software release trains of Rollup, SWC, Vitest and Nuxt in npm, and the classical scagnostics paper with its two largest t-cascades. None of the analyses introduced a descriptor outside the six aspects. Whether the descriptors describe them well, in the sense of being accurate or robust, is not tested here (\cref{sec:discussion}, Limitations).

\begin{table}[t]
  \centering
  \footnotesize
  \setlength{\tabcolsep}{3pt}
  \caption{Mapping of notions of earlier work to the aspects. Coverage: full, partial or none.}
  \label{tab:A-syncretism}
  \begin{tabular}{>{\raggedright\arraybackslash}p{0.35\columnwidth}
                  >{\raggedright\arraybackslash}p{0.2\columnwidth}
                  >{\raggedright\arraybackslash}p{0.37\columnwidth}}
    \hline
    Notion (source) & Aspect & Coverage \\
    \hline
    Extent of spread without time~\cite{vonlandesberger2015VisualAnalysisContagion,wunderlich2019visual} & Size & Full: events, links, reach depth, longest chain \\
    Speed and duration of spread~\cite{vonlandesberger2015VisualAnalysisContagion,wunderlich2019visual} & Time & Full: duration, link lags, temporal profile \\
    Recurring local patterns in collections of graphs~\cite{lenz2014visual} & Structure & Partial: motif and n-gram profiles; no pattern mining \\
    Interpretable structural graph features~\cite{gove2022gragnostics} & Structure, Size & Partial: motif and symbol profiles \\
    Where in the medium network a cascade runs~\cite{diffusion_survey} & Entity space & Partial: anchor entities and locality; the network itself is the optional entity structure (\cref{sec:fw-data}) \\
    Basis and uncertainty of a transmission~\cite{diffusion_survey,desmarais2015} & Links & Partial: link kinds and boundary context links \\
    Event weights, where meaningful weights exist (our data model, \cref{sec:fw-data}) & Content and impact & Full by construction: magnitudes of events, total impact, amplification and entropy of event kinds \\
    Mechanism or model of transmission~\cite{diffusion_survey,Usul2024PeekingAV} & none & None: t-cascades describe reachability \\
    Overlap of cascades & None & None among the aspects: handled by episode views and overlap tables \\
    \hline
  \end{tabular}
\end{table}

\begin{table*}[t]
  \centering
  \footnotesize
  \setlength{\tabcolsep}{3pt}
  \renewcommand{\arraystretch}{1.1}
  \caption{What each aspect showed in the five use cases. An em dash means that the aspect was not used in the analysis reported. Numbers are taken from the use cases of \cref{sec:applications} and \cref{app:rail,sec:uc_scagnostics_app,sec:uc_npm,sec:uc_us_trade,sec:uc_floods}.}
  \label{tab:A-matrix}
  \begin{tabular}{>{\raggedright\arraybackslash}p{0.095\textwidth}
                  >{\raggedright\arraybackslash}p{0.165\textwidth}
                  >{\raggedright\arraybackslash}p{0.165\textwidth}
                  >{\raggedright\arraybackslash}p{0.165\textwidth}
                  >{\raggedright\arraybackslash}p{0.165\textwidth}
                  >{\raggedright\arraybackslash}p{0.165\textwidth}}
    \hline
    Aspect & Rail delays & Scagnostics citations & npm releases & Tariff documents & Danube floods \\
    \hline
    Size
      & 4,474 t-cascades; 52.9\% are chains of three events
      & 7 t-cascades in both runs; largest t-cascade grows from 25 to 81 papers when \texttt{applies} links are added; median 5 events in the \texttt{develops} group against 8
      & 66.6\% of 6,653 t-cascades have 3 or 4 releases; largest episode has 189 releases
      & 21 t-cascades, nine with 17 or more documents; largest has 55
      & Largest episode: 33 t-cascades and 61 events; a chain of 9 gauges from Bavaria to Thebnerstrassl \\
    Time
      & Median duration 0.06 to 0.17 days per group (\cref{tab:A-rail-groups}); 51 starts on 26 January 2026
      & Largest t-cascade spans 22 years (2005--2026); median duration 7 years against 13 when \texttt{applies} links are added; year precision
      & \texttt{hand\_off} lags of 1 second to 4 minutes, \texttt{dependency} lags of hours to days (\cref{fig:npm_sweep})
      & Lags between a proclamation and its amendments from two weeks to 2.5 years, so lag window is unbounded
      & 12-hour lag window; the largest episode lasts 31 hours (27 to 28 May 2013) \\
    Entity space
      & Roots by station: most at Hannover in Families 1 and 2, at Frankfurt in Subgroup 3
      & 12 topic regions as anchors; the roots of the \texttt{develops} group lie mostly in ``pattern $\cdot$ scagnostics $\cdot$ dimensionality'' (2 of 7)
      & Package lanes against package groups; 1,079 of 1,089 links of the workerd group stay in one region
      & Five topic regions; 11 of the 21 t-cascades start in the region of reciprocal tariffs
      & 608 gauges; Kienstock lies on 38 t-cascades, Melk on 36 \\
    Links
      & \texttt{adjacency} share 75\% in Family 1; \texttt{hand\_off} share 49\% against 92\% in Subgroups 1 and 2
      & 51 links classified as \texttt{develops} against 151 \texttt{develops} and \texttt{applies} links
      & \texttt{hand\_off} (41,918 links) and \texttt{dependency} (7,643); 43\% dependency links in the largest episode against 12\% in the full run
      & 1,668 active amendment links among 2,589 citations; the others stay as context
      & 9,239 \texttt{downstream\_\allowbreak propagation} links; 8,713 \texttt{co\_occurrence\_\allowbreak sibling} links stay as context \\
    Content and impact
      & Delay minutes as event weights: root delay 26 to 28 minutes, 112 to 117 per t-cascade (97 in the run); impact near that of the root at depth 1 and 2 in three weeks; mix of delay mechanisms (47 to 55\% transit)
      & ---
      & ---
      & Mix of issuing agencies per topic region
      & --- \\
    Structure
      & 12 families by motif profile
      & Wide and shallow: most papers on level 1; multi-parent merges, wide direct-follower fans, and conference-to-journal chains
      & Motif atlas: merges in 46.2\%; 2,372 pure chains, 1,053 chain-fork-merges, 704 pure forks
      & Documents with several incoming links (merges); Executive Order 14257 is the main hub
      & every t-cascade is a pure chain; within the episode, 31 of 33 chains converge at Melk, all 33 at Kienstock \\
    \hline
  \end{tabular}
\end{table*}

\textbf{Syncretism.}
Syncretism asks whether categories of earlier work can be subsumed under the new system. We list the descriptors and measures that the related work uses for cascades and for collections of cascades and graphs, and map each to an aspect (\cref{tab:A-syncretism}). The aspects follow the sources of \cref{sec:fw-describe}, so the mapping of the first rows is by construction. The last rows show what the aspects do not cover. The framework describes the reachability of events under selected links, not the mechanism that makes events follow each other, and it does not describe overlap between t-cascades. Overlap is handled outside the aspects, with episodes and overlap tables: in the scagnostics data the two largest t-cascades share 28 of their 81 and 39 papers, and in the tariff data the aluminum and steel t-cascades share 52 of their 55 documents. The evidence-level model for inferred links~\cite{desmarais2015} is covered only in part, since no adapter uses it yet (\cref{sec:discussion}, Limitations).

\textbf{Real-world basis.}
Kerracher and Kennedy warn that categories derived from a formal model can be mere constructs of the model, and ask for a concrete example of each. Each aspect of our framework had at least one example in which it changed what an analyst saw or decided:
\begin{itemize}
  \item \emph{Size.} In the scagnostics data, adding \texttt{applies} links to \texttt{develops} links more than triples the largest t-cascade, from 25 to 81 papers (Appendix~A.2).
  \item \emph{Time.} The lag distributions of the npm link kinds differ by orders of magnitude. This led to a window of 1 day for \texttt{hand\_off} and 7 days for \texttt{dependency}; at 28 days the largest episode jumps to 4,000 releases (Fig.~A.7).
  \item \emph{Entity space.} In the rail data, Berlin Hauptbahnhof starts 42 t-cascades in the summer group and none on 26 January 2026 (Appendix~A.1). In the npm data, per-package anchors fill 18 of 85 lanes with binaries of a single project, and anchoring at package groups collapses them (Appendix~\ref{sec:uc_npm}).
  \item \emph{Links.} The share of \texttt{dependency} links in the largest npm episode is 43\% against 12\% in the full run, which exposed shared utility packages that join otherwise separate projects (Appendix~\ref{sec:uc_npm}).
  \item \emph{Content and impact.} The delay minutes of the rail events are the event weights, such as the 27 minutes of the origin event of train 504 at N\"urnberg (\cref{sec:fw-data}), and the event kinds give the mix of delay mechanisms. Both were used in the rail comparisons: the root events of the two extreme periods have median delays of 26 and 28 minutes (27 in the run), and in three selected weeks the median impact of the events stays close to the impact of the root for the first two levels (Appendix~\ref{app:rail}). These examples come from one domain only.
  \item \emph{Structure.} Rail Families 1 and 2 both have a median of three events, so size does not separate them, but the motif profiles do. Within Family 2, the structural subgroups differ in the share of \texttt{hand\_off} links, 49\% against 92\% (\cref{tab:A-rail-groups}).
\end{itemize}

\textbf{Overlap between aspects.}
The aspects are complementary, but they are not independent. Size limits Structure, since a t-cascade of three events is either a chain or a fork. Links and Entity space overlap where a link kind is defined by an entity relation: in the npm data, \texttt{hand\_off} links join releases of the same repository, and in the Danube data, \texttt{downstream\_propagation} links follow the river. The function of an entity, listed under Entity space, depends on the direction of links. We keep the aspects separate because analysts ask about them separately, but a descriptor that changes with one aspect often changes with another.

\textbf{Limits of the assessment.}
The same authors defined the aspects and carried out the analyses, so the assessment says nothing about whether others find the aspects usable. The five domains were selected to differ in link kinds, time precision and weights, not to be a representative sample of cascade data. The descriptors have not been tested for robustness and no user evaluation was performed (\cref{sec:discussion}).

To summarize, the aspects describe cascades in all five use cases, five of them in every one, and they subsume the descriptors of the related work that \cref{sec:fw-describe} draws on. Their basis in real cases is solid for Size, Time, Entity space, Links and Structure and thin for Content and impact. Mechanism and overlap lie outside the aspects, by design.

\end{appendices}

% \input{sections/supplementary}

% biblatex with biber
% \printbibliography                

\end{document}